%% file: main.tex
\pdfoutput=1
\documentclass[11pt,letterpaper]{article}
\input{preamble}

\title{\bfseries The Round Complexity of Exact Sampling with Interval Weights}
\author{Jinyuan Zhang\\
Hubei University\\
\texttt{jinyuanzhang@stu.hubu.edu.cn}}
\date{}

\begin{document}
\maketitle

\input{sections/00-abstract}
\input{sections/01-introduction}
\input{sections/02-model}
\input{sections/03-rounds}
\input{sections/04-two-batches}
\input{sections/05-retrieval}
\input{sections/06-related-work}
\input{sections/07-scope}

\input{references}

\clearpage
\appendix
\input{appendices/a-cost-condition}
\input{appendices/b-lower-bounds}
\input{appendices/c-finite-ranges}
\input{appendices/d-scalar-game}
\input{appendices/e-many-draws}
\input{appendices/f-few-draws}
\input{appendices/g-large-range}
\input{appendices/h-restarts}
\input{appendices/i-proposals}
\input{appendices/j-predictions}
\input{appendices/k-softmax}
\input{appendices/l-retrieval}

\end{document}

%% file: preamble.tex
\usepackage[T1]{fontenc}
\usepackage{lmodern}
\usepackage[margin=1in]{geometry}
\usepackage{amsmath,amssymb,amsthm,booktabs,graphicx,xcolor,microtype}
\usepackage[round,authoryear]{natbib}
\usepackage{tikz,adjustbox,placeins}
\usepackage[font=small,labelfont=bf]{caption}
\definecolor{navy}{HTML}{15384E}
\definecolor{sea}{HTML}{006C71}
\definecolor{rust}{HTML}{AA4519}
\definecolor{linegrey}{HTML}{BACBD1}

\usepackage[colorlinks=true,linkcolor=blue!45!black,citecolor=blue!45!black,urlcolor=blue!45!black,bookmarksnumbered=true]{hyperref}
\hypersetup{
  pdftitle={The Round Complexity of Exact Sampling with Interval Weights},
  pdfauthor={Jinyuan Zhang},
  pdfsubject={Randomized algorithms and adaptive queries},
  pdfkeywords={exact sampling, interval uncertainty, round complexity, query complexity, rejection sampling}
}

\newtheorem{theorem}{Theorem}
\newtheorem{lemma}[theorem]{Lemma}
\newtheorem{corollary}[theorem]{Corollary}
\theoremstyle{remark}
\newtheorem{remark}{Remark}

\newcommand{\OPT}{\mathrm{OPT}_m}
\newcommand{\E}{\mathbb{E}}
\newcommand{\ind}{\mathbf{1}}

%% file: sections/00-abstract.tex
\begin{abstract}
An algorithm knows positive intervals $[L_i, U_i]$ for $n$ weights $w_1,\dots,w_n$. It must return $m$ independent samples from $w/w(N)$ and acquire every returned item, paying $C(S)$ for distinct items queried. Exactness constrains only the output law on each $w$, leaving cross-input coupling and cross-outcome compensation free. We show how this distributional freedom governs query and round complexity under at most $r$ batches.

With unlimited rounds, cached rejection sampling simultaneously minimizes every group touch probability over all exact samplers. Expanding $C(S) = \sum_{\varnothing \ne B \subseteq N} c_B \ind\{S \cap B \ne \varnothing\}$, an implementable joint-law perturbation proves that $c_B \ge 0$ on all nonempty proper $B$ characterizes pointwise optimality.

For nonnegative group charges with endpoint ratio $R = \OPT(L)/\OPT(U) \le D$, the minimax $r$-batch overhead is $\Theta(D^{1/r}/\max\{1,\min(r,(\log D)/r)\})$. A randomly shifted schedule achieves this rate, while predetermined read counts force $\Theta(D^{1/r})$---a $\Theta(\sqrt{\log D})$ gap at $r \asymp \sqrt{\log D}$. The lower bound holds at unit costs against all exact samplers. Under $1 \le C(S) \le D$, reduction to $r$-bid winning-price bidding yields the exact root $c \ge 1$ of $D\,\E[c^{-T}] = 1$.

For two batches at unit cost, we characterize the joint rate in $n$, $m$, and range $\rho$. Enforcing a conditionally exact restart costs an extra $\Theta(\sqrt{\log n})$ factor at $\rho = n$ and $1+\log n \le m \le \sqrt{n}$, removed by a Poisson-pilot correction. We also prove the trade-off $\Theta(\max\{\sqrt{D}, D/\gamma\})$ for predicted weights. On quantized indices up to ten million items, experiments separate ranking recall from sampling cost and confirm 7--12\% read savings from midpoint prediction over geometric prefixes at six bits.
\end{abstract}

%% file: sections/01-introduction.tex
\section{Introduction}\label{sec:intro}

In large-scale learning and retrieval systems, approximate item summaries are cheap to scan locally while exact evaluations and full payloads are expensive to fetch. A quantized index stored in fast memory can bracket every candidate's inner product or log-weight within a tight interval $[L_i, U_i]$, whereas exact scores and full vectors reside in remote storage or require costly model evaluations; fetching an item may also incur a first-access charge for the storage shard or memory page containing it. When the goal is to draw exact random samples proportional to the unknown weights $w_1,\dots,w_n$ and return their payloads, communication latency imposes a hard limit $r$ on the number of sequential round trips. Every batch of requests must be issued before any of its answers arrive, and every returned item must actually be acquired.

Large-scale softmax training illustrates why this problem is fundamentally different from top-$k$ retrieval. Given a query $q$, document vectors $d_1,\dots,d_n$, a positive item $y$ with available vector $d_y$, and temperature $\tau>0$, the softmax distribution $p_i \propto \exp(q^\top d_i/\tau)$ has gradient
\[
 \nabla_q(-\log p_y)
 = \frac{1}{\tau}\bigl(\E_{I\sim p}[d_I] - d_y\bigr).
\]
An exact draw $I \sim p$ paired with its full vector $d_I$ supplies an unbiased gradient estimate \citep{lindgren}; averaging $m$ independent draws reduces gradient variance, and any full vector acquired once can be reused across all $m$ output positions at zero extra transfer cost. Approximate nearest-neighbor search cannot substitute for these draws: on the SIFT queries studied in Section~\ref{sec:measure}, a search attaining $100\%$ measured recall@10 captures only $44.25\%$ of the softmax probability mass on average. Any unbiased sampler must keep the remaining tail active; indeed, on any nondegenerate interval box, every exact sampler must read the entire collection with positive probability on some completion (Section~\ref{sec:softmax-prior}).

Even with two items, restricting communication to a single round creates an unavoidable cost gap. Suppose two items both have weights in $[1, b]$. Because either item could realize weight $b$ while the other realizes $1$, any exact single-batch sampler must include each item with probability at least $b/(1+b)$ before seeing any weight, incurring expected cost at least $2b/(1+b)$. When the true weights are $(b, b)$, however, an adaptive cached rejection sampler accepts its very first proposal with probability one, reading only a single item while remaining exact throughout $[1,b]^2$. The single-batch algorithm pays for hedging against realizations that never occur.

\paragraph{Distributional exactness versus deterministic certification.}
A tempting instinct is to reduce exact sampling to optimization under explorable uncertainty by attaching independent exponential clocks $E_i \sim \mathrm{Exp}(1)$ and asking for the minimum arrival time $T_i = E_i / w_i \in [E_i/U_i, E_i/L_i]$. That reduction is strictly stronger than what exact sampling requires. Certifying the winner of a fixed exponential race freezes the coupling across inputs: on every random seed, the algorithm must identify the winner prescribed by that seed. Exact sampling imposes a weaker, purely distributional requirement: for each fixed completion $w \in [L, U]$, the output tuple must follow the product law $(w/w(N))^{\otimes m}$ after averaging over the sampler's internal randomness. Different completions may be coupled arbitrarily, and different first-batch outcomes may compensate for one another's conditional bias so long as the unconditional output law remains exact.

The central finding of this paper is that \emph{this distributional freedom converts into sharp, provable complexity gains, while still obeying tight information-theoretic lower bounds that hold over all exact samplers.}

\subsection{Three core questions and main results}

We formalize the problem on $N = [n]$ with known bounds $0 < L_i \le w_i \le U_i < \infty$, output multiplicity $m \ge 1$, hard batch cap $r \ge 1$, and a set cost $C(S)$ charged on the distinct acquired items $S \subseteq N$ (Section~\ref{sec:model}). Our benchmark $\OPT(w)$ is the infimum expected cost at $w$ over all round-unrestricted algorithms that are exact throughout the interval box. Note that $\OPT(w)$ does not assume omniscience about $w$, nor does it restrict attention to a fixed clock coupling. Three questions organize the theory.

\paragraph{Question 1: Which cost structures admit a single pointwise-optimal exact sampler?}
For any nonempty group $B \subseteq N$, raising every weight inside $B$ to its upper bound $U_i$ leaves transcripts identical until the algorithm first queries $B$, forcing any exact sampler to touch $B$ with probability at least
\[
 g_m(p_B(w)) = 1 - \left(1 - \frac{U(B)}{U(B) + w(N \setminus B)}\right)^m
\]
(Lemma~\ref{lem:groups}). A single cached rejection sampler simultaneously attains equality on \emph{every} subset $B \subseteq N$, and its single-batch counterpart attains equality on every $B$ at the lower corner $w = L$. Expanding any set cost with $C(\varnothing)=0$ uniquely in the coverage basis $C(S) = \sum_{\varnothing \ne B \subseteq N} c_B \ind\{S \cap B \ne \varnothing\}$, Theorem~\ref{thm:cone} proves that on any strictly nondegenerate box ($0 < L_i < U_i$), nonnegativity of $c_B$ for every nonempty proper subset $B \subsetneq N$ is \emph{necessary and sufficient} for cached rejection sampling to be pointwise optimal at every $w$ (and for its single-batch counterpart to minimize both single-batch cost and worst-case expected cost across all exact samplers). While sufficiency follows from simultaneous attainment, necessity goes beyond algebraic characterizations of coverage functions \citep{chakrabarty}: Appendix~\ref{app:necessity} constructs an \emph{implementable} perturbation of the joint distribution of queries and outputs that perturbs the touch probability of a single proper group $B$ while preserving all other group touch probabilities and exactness at every $w \in [L, U]$ using only queried weights. Even monotone submodular costs such as $C(S) = \min\{|S|, 3\}$ on four items fail pointwise optimality.

\paragraph{Question 2: How much extra cost does a hard cap of $r$ batches force?}
Under nonnegative group charges (including $c_N$, with at least one positive), the sequential optimum is computable at both corners of the box: $c_0 = \OPT(U)$ and $c_1 = \OPT(L)$, with endpoint ratio $R = c_1/c_0$. In one batch, the exact worst-case competitive ratio on every instance is $R$. For any $m, r \ge 1$ and $D \ge 1$, Theorem~\ref{thm:rounds} determines the sharp minimax ratio over all boxes with $R \le D$:
\[
 \sup_{\mathcal{I}:\, R \le D}
 \ \inf_{\mathcal{A} \in \mathcal{A}_r(\mathcal{I})}
 \ \sup_{w \in [L, U]}
 \frac{\E C(S_{\mathcal{A}}(w))}{\OPT(w)}
 = \Theta\!\left(\frac{D^{1/r}}{\max\{1, \min(r, (\log D)/r)\}}\right).
\]
This rate interpolates smoothly across three regimes: for $r \le \sqrt{\log D}$ it improves over the geometric factor $D^{1/r}$ by $\Theta(r)$; for $\sqrt{\log D} \le r \le \log D$ it improves by $\Theta((\log D)/r)$; and $r = \Omega(\log D)$ batches are necessary and sufficient for constant overhead.

Three structural results sharpen Theorem~\ref{thm:rounds}:
\begin{itemize}
\item \emph{Lower bounds without fixing a coupling.} Unlike deterministic certificate lower bounds \citep{meissner}, our lower bound holds at unit costs against \emph{arbitrary} exact samplers regardless of how they couple different inputs. Placing $s = r + \lfloor r/a \rfloor$ hidden weight scales (where $a = (\log D)/r$) forces multiple adjacent scale transitions to share a batch; hiding a single elevated item (or subset for $m=1$) in the unqueried coordinates before the crossing round couples the executions up to the first query of the hidden set (Section~\ref{sec:rounds} and Appendices~\ref{sec:lower}--\ref{app:finite}).
\item \emph{The value of randomized schedules.} On the upper-bound side, because $c_0$ and $c_1$ bound \emph{expected} rather than realized sequential costs, we combine a stopping-time residual bound (Lemma~\ref{lem:tail}) with a single random shift on the partially shifted geometric grid \citep{simon,degryse}. Fixing cumulative read counts before randomization (allowing adaptive item identities and early termination) pushes the minimax rate up to $\Theta(D^{1/r})$ (Corollary~\ref{cor:fixed}), yielding an exact separation factor of $\Theta(\max\{1, \min(r, (\log D)/r)\})$ that peaks at $\Theta(\sqrt{\log D})$ when $r \asymp \sqrt{\log D}$.
\item \emph{Exact constants via finite-horizon online bidding.} When every nonempty read set satisfies the stronger realized-cost bound $1 \le C(S) \le D$, Theorem~\ref{thm:exact-factor} (and Theorem~\ref{thm:scalar}) determines the \emph{exact} minimax constant $\gamma_r([1, D])$ via a two-way reduction to crossing an unknown threshold in at most $r$ bids while paying only the winning bid. The exact optimum is the unique root $c \ge 1$ of the renewal equation $D\,\E[c^{-T}] = 1$ with $T = \min\{j : \sum_{i=1}^j V_i > r-1\}$ and $V_i \stackrel{\text{i.i.d.}}{\sim} \mathrm{Unif}[0,1]$, giving $c \sim (D/r!)^{1/r}$ for fixed $r$ and $D \to \infty$, alongside the exact sandwich $\gamma_r([1, D]) \le M_r(D) \le 1 + 2\gamma_r([1, D])$ explaining why the expectation-ratio and realized-cost games share the same asymptotic order (Appendix~\ref{app:scalar}).
\end{itemize}

\paragraph{Question 3: Even for independent outputs in two batches, does conditional exactness carry a complexity penalty?}
When $m$ independent draws share cached reads across two batches at unit cost, imposing a weight-range cap $U(N)/L(N) \le \rho$ (or coordinatewise $U_i/L_i \le \rho$) reveals a rich interaction among index size $n$, sample count $m$, and range $\rho$. Theorem~\ref{thm:two} maps the complete joint minimax rate $D_2(n, m, \rho)$ across all regimes, together with the rate $D_2^{\mathrm{res}}(n, m, \rho)$ of \emph{conditional-restart} samplers---algorithms that may commit any subset of output positions after batch one, provided the remaining draws remain conditionally i.i.d.\ from $w/w(N)$ given the first-batch transcript and commitments for every completion.

Both classes produce the \emph{exact same} independent product distribution $(w/w(N))^{\otimes m}$. Yet enforcing conditional exactness incurs an asymptotic penalty: when $\rho = n$ and $1 + \log n \le m \le \sqrt{n}$, unrestricted two-batch exact sampling achieves
\[
 D_2(n, m, n) = \Theta\!\left(\sqrt{\frac{n}{1 + \log n}}\right),
 \qquad\text{whereas}\qquad
 D_2^{\mathrm{res}}(n, m, n) = \Theta(\sqrt{n}),
\]
a separation factor of $\Theta(\sqrt{\log n})$ that vanishes for a single draw ($m=1$) and again for $m \ge n$ (Corollary~\ref{cor:restart-gap}). The algorithm achieving the sharper rate runs a Poisson pilot in batch one and uses a priority cutoff in batch two; whenever a positive pilot count triggers an incomplete prefix, it forces a known optional count using pilot successes, and on the complementary zero-pilot event---where the full reference list is observed---it applies an exact closed-form binomial correction that restores the global product law (Section~\ref{sec:pilot-correction}). Conditioning on every first-batch transcript forbids this cross-outcome compensation and forces linear reads on hidden-tail instances.

\begin{table}[htbp]
\centering
\caption{Overview of the main theoretical results. Here $R = \OPT(L)/\OPT(U)$, $P = \min\{n,\rho\}$, $\ell = 1+\log P$, and $f_r(D) = D^{1/r}/\max\{1,\min(r,(\log D)/r)\}$.}
\label{tab:overview}
\small
\renewcommand{\arraystretch}{1.18}
\begin{adjustbox}{max width=\linewidth}
\begin{tabular}{@{}llll@{}}
\toprule
Result & Setting & Sharp Bound / Characterization & Key Mechanism \\
\midrule
Lemma~\ref{lem:groups}, Thm.~\ref{thm:cone} & Unlimited / 1 batch, general $C(S)$ & Pointwise opt.\ $\iff c_B \ge 0$ ($\varnothing \ne B \subsetneq N$) & Simultaneous group dominance; joint-law perturbation \\
Thm.~\ref{thm:rounds} & $r$ batches, $R \le D$, $c_B \ge 0$ & $\Theta\bigl(f_r(D)\bigr)$ (unit-cost lower bound) & Shifted grid + Lemma~\ref{lem:tail}; multi-scale hiding \\
Cor.~\ref{cor:fixed} & $r$ batches, predetermined counts & $\Theta(D^{1/r})$; gap $\Theta(\max\{1,\min(r,\frac{\log D}{r})\})$ & Fixed crossing pair vs.\ uniform log-shift \\
Thm.~\ref{thm:exact-factor}, Thm.~\ref{thm:scalar} & $r$ batches, $1 \le C(S) \le D$ & Exact root $c$ of $D\,\E[c^{-T}]=1$ & Bidirectional reduction to $r$-bid winning-price game \\
Thm.~\ref{thm:two}, Cor.~\ref{cor:restart-gap} & 2 batches, unit cost, $(n, m, \rho)$ & Complete $\Phi(h_\star)$ vs.\ $\Phi(\sqrt{P})$; $\Theta(\sqrt{\log n})$ gap & Cross-outcome Poisson-pilot binomial correction \\
Thm.~\ref{thm:mid} & 2 batches, $m=1$, midpoint $\widehat{w}$ & $\Theta\bigl(\max\{\sqrt{D}, D/\gamma\}\bigr)$ at consistency $\gamma$ & Noise-coupled midpoint winner + guard prefix \\
\bottomrule
\end{tabular}
\end{adjustbox}
\end{table}

\paragraph{From worst-case bounds to predicted scores and quantized indices.}
Connecting the worst-case theory to practical quantized indices, Section~\ref{sec:measure} opens with Theorem~\ref{thm:mid}, which establishes the sharp consistency--robustness frontier for one draw in two batches under geometric-midpoint predictions $\widehat{w}_i = \sqrt{L_i U_i}$: guaranteeing expected reads at most $\gamma\,\mathrm{OPT}_1(\widehat{w})$ when predictions are exact entails optimal worst-case ratio $\Theta(\max\{\sqrt{D}, D/\gamma\})$, attained by coupling the predicted exponential-race winner with a guarded prefix. We then evaluate our algorithms on quantized BEIR text embeddings (SciFact and FiQA with E5-small-v2 and SPARSEUP-v2) and million-to-ten-million-vector ANN-Benchmarks collections (SIFT, GloVe, and Deep Image), strictly separating exact sampling, certified top-ten retrieval, and native approximate retrieval. On six-bit full FiQA, adding a second and third batch cuts single-batch expected reads from $269.01$ to $85.91$ and $41.36$. Across SIFT, GloVe, and Deep Image at six bits, noise-coupled midpoint prediction saves $7.14\%$--$11.77\%$ of full-vector reads relative to geometric interval prefixes (and $5.54\%$ $[3.18, 8.20]$ over tuned prefixes on GloVe, where both issue a single batch-one read), while removing the exponential noise from the first choice raises SIFT reads nearly fourfold from $7.46$ to $29.71$. At coarser five-bit intervals, adding a guard prefix lowers Deep Image reads from $61.15$ to $55.99$, mirroring Theorem~\ref{thm:mid}. Finally, even free candidate lists from high-recall ScaNN ($100\%$ recall@10) or high-nDCG SPARSEUP-v2 cost substantially more reads than global midpoint sampling when targeting a fixed softmax distribution, confirming that ranking accuracy and exact sampling cost measure distinct properties. Code reproducing all experiments is publicly available at \url{https://github.com/ModeLiberaL/exact-interval-sampling}.

\paragraph{Paper organization.}
Sections~\ref{sec:model}--\ref{sec:dense} develop the worst-case theory: Section~\ref{sec:model} defines the access model and proves the coverage-cone characterization of pointwise optimality; Section~\ref{sec:rounds} establishes the $r$-batch round complexity, the randomization separation, and the exact finite-horizon bidding constant; Section~\ref{sec:dense} derives the two-batch multi-draw phase diagram and the conditional-restart separation. Section~\ref{sec:measure} bridges worst-case bounds to predicted weights (Theorem~\ref{thm:mid}) and presents the quantized dense and sparse index experiments. Section~\ref{sec:related} situates our results alongside explorable uncertainty, rejection and parallel sampling, speculative decoding, online bidding, and unbiased softmax estimation. Section~\ref{sec:limits} summarizes model boundaries and open questions. Complete proofs and detailed experimental protocols appear in Appendices~\ref{app:necessity}--\ref{app:legacy}.

%% file: sections/02-model.tex
\section{Model and the sequential optimum}\label{sec:model}

Let $N = [n]$ be a collection of $n$ items. The algorithm is given positive endpoints $0 < L_i \le U_i < \infty$ for every $i \in N$, defining the interval box $[L, U] = \prod_{i=1}^n [L_i, U_i]$. For any vector $v \in \mathbb{R}^n$ and subset $B \subseteq N$, write $v(B) = \sum_{i \in B} v_i$. An unknown completion $w \in [L, U]$ assigns true weights to the items. Querying an item $i$ reveals $w_i$ and acquires its payload. All coordinate combinations in $[L, U]$ are feasible completions.

Fix an integer sample count $m \ge 1$. On \emph{every} completion $w \in [L, U]$, the algorithm must output an ordered tuple $(Y_1, \dots, Y_m) \in N^m$ distributed according to the product law $(w/w(N))^{\otimes m}$---that is, $m$ independent draws with replacement proportional to $w$. Two operational rules govern queries and costs:
\begin{itemize}
\item \emph{Mandatory payload acquisition.} Every item returned in $(Y_1, \dots, Y_m)$ must belong to the set $S \subseteq N$ of items queried during execution, even if its weight was already known in advance ($L_i = U_i$).
\item \emph{Batched interaction and set cost.} Queries are issued in rounds (batches). Each batch is determined entirely from the public box $[L, U]$, the algorithm's private randomness, and the weights revealed in strictly earlier batches, before any answer from the current batch arrives. An item acquired once may be reused across all $m$ output positions at zero extra charge. The algorithm pays $C(S)$, a function of the set $S$ of distinct acquired items with $C(\varnothing) = 0$. Local computation on known data is free. In the motivating softmax application, the policy inspects only the revealed scalar $w_i$ to schedule further batches and returns the acquired payloads $d_{Y_1}, \dots, d_{Y_m}$.
\end{itemize}

Define $\OPT(w)$ as the infimum expected cost $\E[C(S_{\mathcal{A}}(w))]$ at completion $w$ over all randomized algorithms $\mathcal{A}$ that are exact throughout $[L, U]$ with no limit on the number of rounds. The infimum allows the minimizing algorithm to vary with $w$. Table~\ref{tab:notation} collects the recurring symbols used across Sections~\ref{sec:model}--\ref{sec:measure}. We now show that for a natural, explicitly characterized cone of cost functions, a single cached rejection sampler achieves $\OPT(w)$ at every completion simultaneously.

\begin{table}[htbp]
\centering
\caption{Summary of recurring notation.}
\label{tab:notation}
\small
\renewcommand{\arraystretch}{1.15}
\begin{adjustbox}{max width=\linewidth}
\begin{tabular}{@{}ll@{}}
\toprule
Symbol & Meaning \\
\midrule
$N=[n]$, $m$, $r$ & Index set, number of independent draws, maximum number of batches.\\
$L,w,U$ & Lower bounds, realized weights, and upper bounds; $v(B)=\sum_{i\in B}v_i$.\\
$C(S)$, $c_B$ & Cost of distinct reads $S$, and charge paid on first access to group $B$.\\
$\OPT(w)$ & Least expected cost at $w$ among round-unrestricted samplers exact on $[L,U]$.\\
$c_0,c_1,R$ & Endpoint costs $\OPT(U)$, $\OPT(L)$, and ratio $R=c_1/c_0$.\\
$D$, $\rho$ & Bound on $R$ (or realized costs in Theorem~\ref{thm:exact-factor}), and bound on weight range.\\
$K,M$ & Positions of the $m$th true and $m$th guaranteed acceptances in the proposal stream.\\
\bottomrule
\end{tabular}
\end{adjustbox}
\end{table}

\subsection{Group touch bounds and simultaneous attainment}

Because exactness constrains only the marginal distribution of $(Y_1, \dots, Y_m)$ on each fixed $w$, an exact sampler is never obligated to identify $w$ or to match the winner of an external random clock realization. Two valid samplers sharing the same random seed may output different tuples on the same input; correctness requires only that their output distributions coincide after averaging over the seed.

To obtain lower bounds that hold across \emph{all} couplings, we track the event that the algorithm \emph{ever queries an item in a group $B \subseteq N$}. Until the algorithm issues its first query inside $B$, its observed transcript is identical on any two completions that agree outside $B$. Raising all weights in $B$ to their upper bounds $U_i$ maximizes the probability that an exact sample must fall in $B$, forcing a universal lower bound on touching $B$. One cached rejection sampler matches this bound for every group at once.

\begin{lemma}[Group lower bound]\label{lem:groups}
For every nonempty $B \subseteq N$, define
\[
 p_B(w) = \frac{U(B)}{U(B) + w(N \setminus B)},
 \qquad q_B = p_B(L),
\]
and let $g_m(p) = 1 - (1 - p)^m$.
Any exact sampler touches $B$ with probability at least $g_m(p_B(w))$ on completion $w$. Any exact single-batch sampler touches $B$ with probability at least $g_m(q_B)$ on every completion. Both families of bounds are attainable simultaneously over all nonempty $B \subseteq N$ in their respective models.
\end{lemma}
\begin{proof}
Fix a nonempty subset $B \subseteq N$ and a completion $w \in [L, U]$. Let $w'$ agree with $w$ on $N \setminus B$ and equal $U_i$ for every $i \in B$. Coupling the executions on $w$ and $w'$ via the same random tape, the two runs receive identical answers until the first batch that intersects $B$, so they touch $B$ with the same probability. On $w'$, at least one of the $m$ independent outputs falls in $B$ with probability
\[
 1 - \left(1 - \frac{U(B)}{U(B) + w(N \setminus B)}\right)^m = g_m(p_B(w)).
\]
Since every returned item must be acquired, the event of returning an item in $B$ implies touching $B$, yielding $\Pr_w(S \cap B \ne \varnothing) = \Pr_{w'}(S \cap B \ne \varnothing) \ge g_m(p_B(w))$. For a single-batch sampler, the query set $S$ is independent of the unknown weights, so applying this bound at $w = L$ yields $\Pr_w(S \cap B \ne \varnothing) = \Pr_L(S \cap B \ne \varnothing) \ge g_m(q_B)$.

For simultaneous attainment, generate an infinite stream of independent proposals: at each step, draw an index $I_t \in N$ with probability $U_i / U(N)$ and an independent uniform mark $Z_t \in [0, U_{I_t}]$. Call step $t$ \emph{accepted} if $Z_t \le w_{I_t}$, and \emph{guaranteed} if $Z_t \le L_{I_t}$. Let $K$ and $M$ denote the positions of the $m$th acceptance and the $m$th guarantee, respectively, and let $S_t = \{I_1, \dots, I_t\}$ be the set of distinct indices proposed through position $t$. Conditional on acceptance at step $t$, index $i$ occurs with probability $w_i / w(N)$, so the first $m$ accepted indices have joint law $(w/w(N))^{\otimes m}$. The sequential algorithm processes the stream step by step, querying each newly proposed index once and caching its weight, stopping at $K$ with read set $S_K$. Because $K \le M$ and guarantees depend only on $[L, U]$, a single-batch sampler can issue $S_M$ upfront and simulate the stream through $K$ locally.

To compute $\Pr_w(S_K \cap B \ne \varnothing)$, partition the stream into $m$ independent segments ending at consecutive acceptances. Within a segment, the event of proposing any index in $B$ (probability $U(B)/U(N)$ per step) competes against accepting an index outside $B$ (probability $w(N \setminus B)/U(N)$ per step). The former occurs first with probability $p_B(w)$, so the union over $m$ independent segments touches $B$ with probability $g_m(p_B(w))$. Evaluating at $w = L$ gives $K = M$ and hence $\Pr(S_M \cap B \ne \varnothing) = g_m(q_B)$ for every $B$.
\end{proof}

\paragraph{A shared-read example.}
Let $L = (1, 1, 1)$, $U = (3, 2, 1)$, $w = (2, 1, 1)$, and $m = 2$, and suppose items $1$ and $2$ reside on a shared storage shard $B = \{1, 2\}$. By Lemma~\ref{lem:groups}, the sequential probability of opening shard $B$ is $g_2(5/6) = 35/36$. The individual item touch probabilities are $g_2(3/5) = 21/25$ for item $1$, $g_2(2/5) = 16/25$ for item $2$, and $g_2(1/4) = 7/16$ for item $3$---which must still be fetched when returned even though its weight $1$ is known upfront. Charging one unit per distinct item plus a surcharge $s \ge 0$ for opening shard $B$, the optimal sequential expected cost at $w$ is
\[
 \frac{21}{25} + \frac{16}{25} + \frac{7}{16} + s\,\frac{35}{36}.
\]
Under a single batch, the touch probabilities of item $1$ and shard $B$ are unchanged here, whereas those of items $2$ and $3$ rise to $3/4$ and $5/9$, respectively, because the sampler cannot leverage the revealed weight $w_1 = 2$ to terminate early. This small instance separates three distinct quantities: output multiplicity ($m = 2$), distinct item reads, and opened storage groups.

\subsection{The coverage cone: necessary and sufficient conditions for optimality}

Shared access costs---such as a per-item fetch fee combined with first-access charges for storage shards, disk pages, or feature groups---are naturally expressed through group indicators. Every set function $C: 2^N \to \mathbb{R}$ with $C(\varnothing) = 0$ admits a unique linear expansion
\[
 C(S) = \sum_{\varnothing \ne B \subseteq N} c_B\,\ind\{S \cap B \ne \varnothing\}.
\]
Indeed, for every $A \subseteq N$,
\[
 C(N) - C(N \setminus A) = \sum_{\varnothing \ne B \subseteq A} c_B,
\]
which uniquely determines every coefficient $c_B$ by M\"obius inversion (inclusion--exclusion). Because every valid exact sampler must acquire at least one item ($S \ne \varnothing$), the full-set coefficient $c_N$ adds a constant offset to all feasible query sets. The signs of the remaining coefficients $c_B$ for proper groups $B \subsetneq N$ precisely govern when cached rejection sampling is optimal.

\begin{theorem}[Cost characterization]\label{thm:cone}
Fix $m \ge 1$ and an interval box $[L, U]$ with $0 < L_i < U_i < \infty$ for every $i \in N$. The following four statements are equivalent:
\begin{enumerate}
\setlength\itemsep{1pt}
\item Every nonempty proper group $B \subsetneq N$ satisfies $c_B \ge 0$.
\item Reading $S_K$ is pointwise optimal: it achieves $\OPT(w)$ at every $w \in [L, U]$ among all exact samplers.
\item Reading $S_M$ minimizes expected cost among all exact single-batch samplers on every completion.
\item Reading $S_M$ minimizes worst-case expected cost $\sup_{w \in [L, U]} \E C(S(w))$ among all exact samplers.
\end{enumerate}
\end{theorem}
\begin{proof}
Suppose condition~(1) holds. By linearity of expectation and Lemma~\ref{lem:groups}, any exact sampler satisfies $\E C(S(w)) \ge \sum_{\varnothing \ne B \subseteq N} c_B g_m(p_B(w))$, with equality attained at every $w \in [L, U]$ by $S_K$. Thus
\[
 \OPT(w) = \sum_{\varnothing \ne B \subseteq N} c_B\, g_m(p_B(w)),
\]
proving (2). Moreover, each $g_m(p_B(w))$ is nonincreasing in every coordinate of $w$ and attains its maximum $g_m(q_B)$ at $w = L$, which matches the constant expected cost of $S_M$. By Lemma~\ref{lem:groups}, no single-batch sampler can have lower expected cost at any $w$, and no exact sampler (even adaptive) can have lower expected cost at $w = L$, proving (3) and (4).

For necessity, suppose $c_B < 0$ for some nonempty proper group $B \subsetneq N$. Because every exact sampler must preserve the exact product law $(w/w(N))^{\otimes m}$ on all completions using only observed weights, algebraic negativity of $c_B$ does not automatically produce a cheaper valid algorithm. Appendix~\ref{app:necessity} constructs an explicit, implementable one-batch exact sampler whose group touch probabilities match $g_m(q_H)$ for every $H \ne B$ while strictly increasing the touch probability of $B$ by $\delta_B > 0$. The construction perturbs the joint masses of $(S, Y)$ by alternating signed increments across sets of the form $(N \setminus B) \cup T$ ($T \subseteq B$), paired with an exact balancing correction on $N$ that preserves both nonnegativity and the marginal output law $w/w(N)$ using only weights inside $S$. Since $c_B < 0$, this perturbed single-batch sampler strictly reduces expected cost by $|c_B|\delta_B > 0$ uniformly across $[L, U]$, contradicting (3) and (4); evaluating at $w = L$, where $S_K$ and $S_M$ share the same law, contradicts (2) as well.
\end{proof}

For unit costs ($c_{\{i\}} = 1$ and $c_B = 0$ for $|B| \ge 2$) and a single draw ($m = 1$), Theorem~\ref{thm:cone} gives the closed-form benchmark
\[
 \mathrm{OPT}_1(w) = \sum_{i \in N} \frac{U_i}{U_i + w(N) - w_i}.
\]
Note that monotone submodularity of $C$ is strictly weaker than condition~(1) and does not suffice for pointwise optimality of $S_K$. Already for $n = 4$, the monotone submodular capped cost $C(S) = \min\{|S|, 3\}$ has coverage coefficients $0, 1, -1, 1$ on groups of sizes $1, 2, 3, 4$, respectively; Appendix~\ref{app:necessity} shows that perturbing any triple $B$ leaves the expected number of distinct queries unchanged while strictly lowering $\E[\min\{|S|, 3\}]$.

%% file: sections/03-rounds.tex
\section{The price of a round limit}\label{sec:rounds}

We now determine how much extra acquisition cost is forced when an exact sampler may issue at most $r$ batches. Throughout this section, assume nonnegative group coefficients $c_B \ge 0$ for all nonempty $B \subseteq N$ (including $c_N$), with at least one coefficient strictly positive. For an instance $\mathcal{I}$ comprising a box $[L, U]$ and cost function $C$, define the corner sequential costs and their ratio:
\[
 c_0 = \OPT(U), \qquad c_1 = \OPT(L), \qquad R = \frac{c_1}{c_0},
\]
and for $x \ge 1$ and $r \ge 1$, define the rate function
\[
 f_r(x) = \frac{x^{1/r}}{\max\{1, \min(r, (\log x)/r)\}}.
\]
Both $c_0$ and $c_1$ are directly computable from $[L, U]$ and the group charges via Theorem~\ref{thm:cone}. Because every positively charged group has positive probability of being sampled at $U$, we have $c_0 > 0$. Lemma~\ref{lem:groups} also yields the general upper bound
\[
 R \le \min\left\{\frac{C(N)}{\min_{i \in N} C(\{i\})},\ \frac{U(N)}{L(N)}\right\},
\]
interpreting the first quotient as $\infty$ if $\min_i C(\{i\}) = 0$. The second bound follows from $p_B(L)/p_B(U) = U(N)/(U(B) + L(N \setminus B)) \le U(N)/L(N)$ and concavity of $g_m$ with $g_m(0) = 0$. For a single draw ($m = 1$) at unit costs, $c_0 = 1$ and $R = c_1$ equals the exact expected size of the optimal single batch.

\begin{theorem}[Round complexity]\label{thm:rounds}
Fix any integers $m, r \ge 1$. Let $\mathcal{A}_r(\mathcal{I})$ denote the class of all samplers that are exact throughout the box of $\mathcal{I}$ and issue at most $r$ batches. For every real $D \ge 1$,
\[
 \sup_{\mathcal{I}:\, R \le D}
 \ \inf_{\mathcal{A} \in \mathcal{A}_r(\mathcal{I})}
 \ \sup_{w \in [L, U]}
 \frac{\E C(S_{\mathcal{A}}(w))}{\OPT(w)}
 = \Theta\bigl(f_r(D)\bigr),
\]
with universal hidden constants independent of $n$, $m$, $r$, and $D$. On every individual instance $\mathcal{I}$, the exact optimal single-batch ($r = 1$) worst-case ratio is $R$. Unit acquisition costs suffice for the lower bound.
\end{theorem}

Setting $a = (\log D)/r$ for $D > 1$ clarifies the three regimes of $f_r(D)$:
\begin{itemize}
\item \emph{Few rounds ($r \le \sqrt{\log D}$, i.e., $r \le a$):} the rate is $\Theta(D^{1/r}/r)$, saving a factor $\Theta(r)$ over the geometric baseline $D^{1/r}$.
\item \emph{Moderate rounds ($\sqrt{\log D} \le r \le \log D$, i.e., $1 \le a \le r$):} the rate is $\Theta(D^{1/r}/a)$, saving a factor $\Theta((\log D)/r)$ and peaking at a $\Theta(\sqrt{\log D})$ improvement when $r \asymp \sqrt{\log D}$.
\item \emph{Many rounds ($r \ge \log D$, i.e., $a \le 1$):} constant worst-case overhead is achievable; conversely, achieving constant overhead as $D \to \infty$ requires $r = \Omega(\log D)$ rounds.
\end{itemize}
Notice that Theorem~\ref{thm:rounds} characterizes the minimax overhead across the class of boxes with $R \le D$; individual boxes within the class can admit smaller ratios.

\subsection{Upper bound from two expected costs}

For a single batch ($r = 1$), Lemma~\ref{lem:groups} forces expected cost at least $c_1$ at $w = L$. Since the single-batch read set does not depend on $w$, the expected cost at $w = U$ is also at least $c_1$, yielding worst-case ratio at least $c_1/c_0 = R$. Conversely, reading $S_M$ has expected cost $c_1 \le R\,\OPT(w)$ for every $w \in [L, U]$, establishing the exact single-batch ratio $R$ on every instance.

For $r \ge 2$, we issue prefixes of the same single-batch set $S_M$ in stages, stopping as soon as $m$ acceptances are confirmed.

\paragraph{Prefix scheduling on a single proposal stream.}
Generate the marked proposal stream of Lemma~\ref{lem:groups} through the $m$th guarantee $M$. Record the first appearance of each distinct index in $S_M$, ordering them by first appearance as $i_1, \dots, i_s$. Let $H_j = C(\{i_1, \dots, i_j\})$ for $1 \le j \le s$, with $H_0 = 0$; these prefix costs depend only on the public box and the proposal stream, using no hidden weights. Given a cumulative budget $\tau$, a batch requests all previously unread items in the maximal prefix $\{i_1, \dots, i_{j(\tau)}\}$ with $H_{j(\tau)} \le \tau$. With the revealed weights, the algorithm evaluates every proposal strictly before the first appearance of $i_{j(\tau)+1}$, recording acceptances in exact proposal order (including repeats). As soon as this prefix contains $m$ acceptances, the sampler returns them and halts, matching the sequential output of $S_K$. Empty batches are skipped, and the final round acquires any remaining unread items of $S_M$. Repeated proposals of an already acquired item incur no additional cost.

To see why stopping at the next unseen index is essential, take $m = 2$ and suppose the proposal indices begin $i, j, i, k, j$. If batch one funds the first two distinct items $\{i, j\}$, the algorithm can test the first three proposals. Even if one of the first three accepts and the fifth mark (at $j$) is guaranteed to accept, returning the fifth proposal before inspecting $k$ could skip an earlier acceptance at position four. Evaluating strictly through the contiguous verified prefix prevents any ordering bias. Appendix~\ref{app:poisson} shows how to simulate this stream directly in $O(n)$ variates without enumerating long runs of rejections.

\paragraph{Bridging expected endpoints to realized costs.}
Unlike bounded-domain bidding, $c_0$ and $c_1$ bound only the \emph{expected} sequential costs at the corners; on an individual realization, the sequential cost $H = C(S_K)$ can fall below $c_0$ or exceed $c_1$. The next stopping-time lemma controls the expected cost of finishing in the final batch conditional on $\mathcal{F}_K$.

\begin{lemma}[Cost of the remaining proposals]\label{lem:tail}
For any fixed completion $w \in [L, U]$, let $\mathcal{F}_K$ be the $\sigma$-algebra generated by the proposal stream through the $m$th true acceptance $K$, and set $H = C(S_K)$. Then
\[
 \E\bigl[C(S_M) \mid \mathcal{F}_K\bigr] \le H + c_1.
\]
\end{lemma}
\begin{proof}
Because $K$ is a stopping time for the marked proposal stream, the suffix after position $K$ is an independent fresh copy of the same stream. If $b \le m$ guarantees have occurred by position $K$, then at most $m - b \le m$ additional guarantees are needed to reach $M$. Thus every item in $S_M \setminus S_K$ appears within the prefix of the fresh suffix through its first $m$ guarantees, whose expected cost is $\OPT(L) = c_1$. Subadditivity of nonnegative group costs ($C(S_M) \le C(S_K) + C(S_M \setminus S_K)$) yields the bound.
\end{proof}

Lemma~\ref{lem:tail} relies on the Markovian structure of the marked proposal stream; marginal equality of endpoint costs under an arbitrary coupling would not yield this conditional bound.

Now choose cumulative budgets $\tau_1 \le \cdots \le \tau_{r-1}$ independently of the proposal stream. By definition of the prefix rule, the prefix funded by $\tau_j$ covers $S_K$ precisely when $H \le \tau_j$, including at jump points of $H_j$. Letting $Q$ denote the algorithm's realized total cost, Lemma~\ref{lem:tail} gives
\begin{equation}\label{eq:decomp}
 \E\bigl[Q \mid \mathcal{F}_K, \tau_1, \dots, \tau_{r-1}\bigr]
 \le \tau_1
   + \sum_{j=2}^{r-1} \tau_j\,\ind\{\tau_{j-1} < H \le \tau_j\}
   + (H + c_1)\,\ind\{H > \tau_{r-1}\}.
\end{equation}
The first term $\tau_1$ is kept separate because $H$ may realize below $c_0$.

Write $a = (\log R)/r$ and $A = e^a = R^{1/r}$. When $r = 2$ or $a < 1$, take the deterministic geometric budgets $\tau_j = c_0 A^j$ ($1 \le j < r$). Every interior term satisfies $\tau_j \le A H$, and on reaching the last batch $c_1 = A \tau_{r-1} < A H$. Since $c_0 \le \E H = \OPT(w)$, averaging~\eqref{eq:decomp} yields $\E Q = O(A)\,\E H$, where $A \le 2 f_r(R)$ in this regime.

When $r \ge 3$ and $a \ge 1$, set $\beta = \min(a, r-2)$ and $d = \beta/(r-2) \le 1$, draw a single uniform shift $X \sim \mathrm{Unif}[0, \beta]$, and set
\[
 \boxed{\ \tau_j = c_0 \exp\bigl(j a + (j-1)d - X\bigr), \qquad 1 \le j < r.\ }
\]
This budget sequence is a rescaling of the partially shifted geometric grid of \citet{simon} and \citet{degryse}, with shift width $\beta$ and extra spacing $d$ pinned by the round cap $r$ so that the final interior budget stays within a factor $A$ of $c_1$ while spreading threshold crossings across rounds. Taking expectation over $X$ in~\eqref{eq:decomp} with $\mathcal{F}_K$ fixed:
\begin{itemize}
\item The first term averages to $c_0 e^a (1 - e^{-\beta})/\beta \le A c_0 / \beta$.
\item For each $j \in \{2, \dots, r-1\}$, write $s = \tau_{j-1}$. The supports of $\log s$ have length $\beta \le a$ and spacing $a + d$, so they are disjoint up to endpoints. Since $\tau_j = e^{a+d} s \le e A s$ and $\log s$ has density $1/\beta$ on its support, dropping the upper indicator $H \le \tau_j$ bounds the sum of all interior expectations by
\[
 \frac{e A}{\beta}\int_0^H s\,\frac{ds}{s} = \frac{e A}{\beta}\,H.
\]
\item For the last-batch term, $s = \tau_{r-1}$ has density $1/(\beta s)$ on $[c_1/A,\, c_1 e^\beta/A]$. Throughout this support $c_1 \le A s$, so $\E_X[c_1\,\ind\{s < H\}] \le (A/\beta)\int_0^H ds = A H/\beta$, while the remaining term is at most $H$.
\end{itemize}
Since $A/\beta \ge 1$, $c_0 \le \E H$, and $\beta \ge \min(a, r)/3$, averaging over $\mathcal{F}_K$ yields $\E Q = O(f_r(R))\,\OPT(w) = O(f_r(D))\,\OPT(w)$ by monotonicity of $f_r$.

\subsection{Arbitrary-coupling lower bound and the gain from randomization}

The lower bound in Theorem~\ref{thm:rounds} cannot rely on freezing an exponential race, because an exact sampler may correlate different completions arbitrarily. We construct hard unit-cost boxes on $n = \lfloor D \rfloor$ items that defeat \emph{every} exact $r$-batch sampler.

Write $a = (\log n)/r$ and assume $a \ge 3$ (otherwise a constant lower bound suffices). Introduce slightly more geometric cost scales than available rounds:
\[
 s = r + \lfloor r/a \rfloor, \qquad q = n^{1/s}, \qquad \theta_j = q^j/8 \quad (0 \le j \le s).
\]
Adding $\lfloor r/a \rfloor$ scales preserves spacing up to a universal constant ($q \ge n^{1/r}/e$), yet by the pigeonhole principle forces \emph{multiple} adjacent scale transitions to share a single batch. Specifically, construct a box whose sequential optimum at $L$ is at least $n/2$. Any exact sampler on $L$ must reach at least $n/4$ distinct reads with probability at least $1/3$. On every such run, all $s+1$ thresholds $\theta_0, \dots, \theta_s$ are crossed in at most $r$ batches, so at least $s + 1 - r$ adjacent pairs $(\theta_{j-1}, \theta_j)$ are first crossed within the same batch. Averaging over tapes selects a fixed index $j \in \{1, \dots, s\}$ crossed jointly with probability at least
\[
 \frac{s + 1 - r}{3s} \ge \frac{1}{4\min\{r, a\}}.
\]
For $m \ge 2$, partition $N$ into blocks $B_0, \dots, B_s$ of sizes roughly $q^k$ with upper weight $(m q)^{s-k}$ per item and lower weights scaled down uniformly by $\rho = 2n m^{s-1}$. Raising a single item $h \in B_{j-1}$ to its upper weight slashes the sequential optimum to $O(q^{j-1})$. Choosing $h \in B_{j-1}$ uniformly at random, before the crossing batch the sampler has queried fewer than $q^{j-1}/8$ items and therefore misses $h$ with conditional probability at least $3/4$. On a miss, coupling the runs on $L$ and on the raised input via the same random tape produces identical transcripts before the crossing batch; the sampler must therefore issue the entire crossing batch, paying at least $q^j/8$ against an optimum of $O(q^{j-1})$. Averaging over $h$ produces a deterministic completion with competitive ratio $\Omega(q/\min\{r, a\}) = \Omega(f_r(n))$. The required weight ratio $2n m^{s-1}$ remains polynomial in $n$ whenever $m^r$ is polynomial in $n$ (for example, $r = \lfloor\sqrt{\log n}\rfloor$ and $m = \lfloor n^{1/r}\rfloor$ require weight ratio at most $2n^3$). For $m = 1$, Appendix~\ref{app:finite} proves the same bound on the homogeneous box $[1, n]^n$ by hiding a uniform subset of high-weight items.

This crossing argument isolates the exact source of the speedup from randomized scheduling. If the algorithm commits to its cumulative read counts before drawing random bits---even while retaining full freedom to randomize or adapt which items are queried and to shorten its terminating batch---then on every expensive run one fixed adjacent pair among $r+1$ scales must cross together, raising the minimax cost to $\Theta(D^{1/r})$.

\begin{corollary}[Predetermined acquisition counts]\label{cor:fixed}
With unit costs, suppose an $r$-batch exact sampler fixes its cumulative counts of distinct queries before drawing any random bits, while retaining arbitrary randomized or adaptive selection of item identities and the ability to shorten its terminating batch. For every $m \ge 1$, its optimal worst-case ratio over instances with $R \le D$ is $\Theta(D^{1/r})$.
\end{corollary}

Comparing Corollary~\ref{cor:fixed} with Theorem~\ref{thm:rounds} establishes a sharp separation factor of
\[
 \Theta\bigl(\max\{1, \min(r, (\log D)/r)\}\bigr)
\]
between predetermined read counts and a single uniform log-shift. The gain reaches $\Theta(\sqrt{\log D})$ when $r \asymp \sqrt{\log D}$ and reduces to a constant factor for fixed $r$. Note that Corollary~\ref{cor:fixed} does not rule out deterministic policies that adapt batch sizes dynamically based on revealed weights (for instance, choosing budgets from the realized proposal stream). Appendix~\ref{sec:lower} completes the proofs of Theorem~\ref{thm:rounds} and Corollary~\ref{cor:fixed}, and also gives a cost-oblivious proposal-count schedule achieving the simultaneous factor $O(f_r(\rho))$ for every group without knowing the group charges $c_B$.

\subsection{Exact minimax factor under a bounded cost range}

Theorem~\ref{thm:rounds} constrains only the ratio $R = c_1/c_0$ of two \emph{expected} costs. When every nonempty acquisition set satisfies the stronger realized-cost bound $1 \le C(S) \le D$ (equivalently, after rescaling nonnegative group charges, $C(N)/\min_i C(\{i\}) \le D$), the minimax ratio can be pinned down to its exact constant.

\begin{theorem}[Exact factor]\label{thm:exact-factor}
If the supremum in Theorem~\ref{thm:rounds} is restricted to instances with nonnegative group charges satisfying $1 \le C(S) \le D$ for every nonempty $S \subseteq N$, the minimax ratio equals $\gamma_r([1, D])$, the unique root $c \ge 1$ of
\[
 D\,\E\bigl[c^{-T}\bigr] = 1,
 \qquad T = \min\Bigl\{j \ge 0 : \sum_{i=1}^j V_i > r - 1\Bigr\},
\]
where $V_1, V_2, \dots$ are independent $\mathrm{Unif}[0, 1]$ random variables. For fixed $r \ge 1$, this gives $c \sim (D/r!)^{1/r}$ as $D \to \infty$.
\end{theorem}

The heart of Theorem~\ref{thm:exact-factor} is an exact bidirectional reduction to a finite-horizon online bidding game: crossing an unknown threshold $x \in [1, D]$ using at most $r$ increasing bids ending at $D$, where the bidder pays \emph{only the first successful bid} $Z_x$ (not the sum of earlier failed bids). In the forward direction, running any valid randomized bid sequence as cumulative cost budgets on the proposal stream immediately certifies $\E Q \le \E[Z_H] \le \gamma_r([1, D])\,\OPT(w)$ since $H \in [1, D]$ almost surely. In the reverse direction, assigning nested suffix group charges $x_j - x_{j-1}$ to $\{j, \dots, n\}$ realizes $C(S) = \max_{i \in S} x_i$; setting rapidly decaying upper bounds $U_i = \varepsilon^{i-1}$ and $L_i = \varepsilon^{2n}$ forces any exact sampler to read all items with probability $1 - o(1)$ at $L$, turning its cumulative cost jumps into a valid $r$-bid sequence that must pay at least $Z_{x_k}$ when item $k$ alone is elevated (where $\OPT(w^{(k)}) \to x_k$). No alternative coupling across completions can bypass this bidding lower bound.

To solve the continuous bidding game, pad every bid sequence to length $r$ with copies of $D$ and let $b: [0, r) \to [1, D]$ be the quantile function of its expected counting measure $\mu$, with $b \equiv D$ on $(r-1, r)$. By the stopping-bid tail bounds of \citet{degryse} and \citet{biddingprofile}, $\Pr(Z_x > y) \ge (1 - \mu([x, y]))_+$, and a single uniform shift $b(i + V_1)$ ($0 \le i < r$) attains equality simultaneously across all $x$ and $y$. Maintaining competitive ratio $c$ therefore forces the sliding integral inequality
\[
 \int_t^{t+1} b(s)\,ds \le c\,b(t), \qquad 0 \le t < r - 1.
\]
Propagating equality backward from the boundary $b \equiv D$ on $(r-1, r)$ yields $b(t) = D\,\E[c^{-T_{r-1-t}}]$ and the root equation $D\,\E[c^{-T_{r-1}}] = 1$. For $r = 2$, this gives the explicit equation
\[
 D\bigl[1 - (1 - 1/c)e^{1/c}\bigr] = 1.
\]
Appendix~\ref{app:scalar} proves the full theorem (Theorem~\ref{thm:scalar}), solves the discrete finite-price recursion, derives the growing-$r$ asymptotic constant transitions, and establishes two further connections: (i) the direct sandwich
\[
 \gamma_r([1, D]) \le M_r(D) \le 1 + 2\gamma_r([1, D])
\]
linking the expectation-ratio minimax value $M_r(D)$ of Theorem~\ref{thm:rounds} to $\gamma_r([1, D])$ via Lemma~\ref{lem:tail}, explaining why both share the exact order $\Theta(f_r(D))$ (Remark~\ref{rem:sandwich}); and (ii) the precise relationship of the renewal equation to both the delay differential equation of \citet{biddingprofile} (with a distinct finite-horizon boundary jump) and the stationary waiting-time tail of an $M/D/1$ queue \citep{vanleeuwaarden} (Remark~\ref{rem:dde-md1}).

With the $r$-round cost of a single stream and its exact constant established, we next ask whether sharing reads across $m$ independent draws in two batches unlocks a strictly new distributional gain beyond proposal-stream prefixing.

\FloatBarrier

%% file: sections/04-two-batches.tex
\section{Two batches and multiple draws: the price of conditional restarts}\label{sec:dense}

When an algorithm must return $m$ independent draws in two batches at unit cost, every item acquired in batch one can be reused freely across all $m$ output positions. How does this shared reuse interact with the index size $n$ and a cap $\rho$ on the weight range $U(N)/L(N) \le \rho$? More fundamentally, suppose an algorithm treats batch one as a preliminary exploration step: after observing the first read set $Q_1$ and its revealed weights $w_{Q_1}$, it may commit any subset of the $m$ output positions using acquired items, and then draw the remaining positions in batch two as independent samples from $w/w(N)$ \emph{conditional on the first-batch transcript $(Q_1, w_{Q_1})$ and the commitment} for every feasible completion. We call this the \emph{conditional-restart} restriction.

Both unrestricted two-batch exact samplers and conditional-restart samplers must output the exact same independent product distribution $(w/w(N))^{\otimes m}$ on every completion. Yet conditional restarts forbid a powerful use of distributional freedom: allowing different first-batch outcomes to carry small, compensating conditional biases that cancel exactly in expectation. We now prove that eliminating this cross-outcome compensation carries a strict asymptotic cost---and map the complete joint phase diagram in $(n, m, \rho)$.

\subsection{The complete two-batch phase diagram}

Fix unit acquisition costs ($C(S) = |S|$). Let $D_2(n, m, \rho)$ denote the minimax two-batch competitive ratio over all $n$-item boxes satisfying $U(N)/L(N) \le \rho$, and let $D_2^{\mathrm{res}}(n, m, \rho)$ denote the corresponding minimax ratio under the conditional-restart restriction (where the choice of committed positions, any dependence among committed labels, and the one-batch implementation of the residual draws remain unrestricted, and all batch-one reads are reused at zero cost).

The headline phenomenon appears most transparently at $\rho = n$ and intermediate sample counts $1 + \log n \le m \le \sqrt{n}$: here unrestricted two-batch exact sampling attains $\Theta(\sqrt{n/(1+\log n)})$, whereas every conditional-restart algorithm must pay $\Theta(\sqrt{n})$, an asymptotic separation of $\Theta(\sqrt{\log n})$ that disappears at $m = 1$ and again for $m \ge n$.

To state the full joint characterization cleanly across all $(n, m, \rho)$, put $P = \min\{n, \rho\}$ and $\ell = 1 + \log P$. Four competing regimes govern the overhead (with symbols $z, b, a$ local to this section):
\begin{itemize}
\setlength\itemsep{1pt}
\item $z = n/m$: index items per draw, controlling dense reuse once $m$ grows large;
\item $b = \sqrt{\rho/m}$: overhead forced by a single hidden heavy item;
\item $a = \min\{(z\rho)^{1/4},\, n^{1/3}\}$: overhead forced by a dispersed intermediate-weight block;
\item the \emph{sparse hidden-tail cap} $h$, which is the \emph{only} term that changes between the two classes---taking the smaller value
\[
 h_\star = \sqrt{\frac{P}{\ell}\Bigl(1 + \log\min\{\rho/P,\, \ell\}\Bigr)}
\]
under unrestricted exact sampling, and rising to $\sqrt{P}$ under conditional restarts.
\end{itemize}
Combining these four regimes gives the single envelope
\[
 \Phi(h) = \min\!\Bigl\{\sqrt{n},\, \max\bigl\{1,\, b,\, \min\{h,\, \max\{z, a\}\}\bigr\}\Bigr\}.
\]

\begin{theorem}[Two-batch phase diagram and restart penalty]\label{thm:two}
Uniformly over all integers $n, m \ge 1$ and all reals $\rho \ge 1$,
\[
 D_2(n, m, \rho) = \Theta\bigl(\Phi(h_\star)\bigr),
 \qquad
 D_2^{\mathrm{res}}(n, m, \rho) = \Theta\bigl(\Phi(\sqrt{P})\bigr).
\]
Both rates remain unchanged if the aggregate range cap $U(N)/L(N) \le \rho$ is strengthened to the coordinatewise cap $U_i/L_i \le \rho$ for every $i \in N$.
\end{theorem}

Specializing Theorem~\ref{thm:two} to the $\rho = n$ slice isolates the exact asymptotic penalty of conditional exactness.

\begin{corollary}[Asymptotic separation from conditional restarts]\label{cor:restart-gap}
At range $\rho = n$ and intermediate sample counts $1 + \log n \le m \le \sqrt{n}$,
\[
 D_2(n, m, n) = \Theta\!\left(\sqrt{\frac{n}{1 + \log n}}\right),
 \qquad\text{whereas}\qquad
 D_2^{\mathrm{res}}(n, m, n) = \Theta(\sqrt{n}),
\]
yielding an asymptotic separation factor of $\Theta(\sqrt{\log n})$. By contrast, $D_2$ and $D_2^{\mathrm{res}}$ agree up to universal constants for a single draw ($m = 1$) and for all $m \ge n$.
\end{corollary}

\begin{figure}[htbp]
\centering
\resizebox{\linewidth}{!}{%
\begin{picture}(490,156)
\small
\definecolor{ink}{rgb}{0.04,0.28,0.48}
\definecolor{amber}{rgb}{0.70,0.26,0.05}
\definecolor{grid}{rgb}{0.78,0.81,0.84}
\put(3,144){\makebox(0,0)[l]{\bfseries A\quad More draws at fixed range $\rho=n$}}
\put(262,144){\makebox(0,0)[l]{\bfseries B\quad Wider range at fixed $m\ge n$}}
\put(3,127){\makebox(0,0)[l]{\scriptsize Worst-case overhead}}
\put(262,127){\makebox(0,0)[l]{\scriptsize Worst-case overhead}}
\linethickness{0.45pt}
{\color{grid}
\qbezier(47,28)(140,28)(233,28)
\qbezier(47,52)(140,52)(233,52)
\qbezier(47,79)(140,79)(233,79)
\qbezier(47,106)(140,106)(233,106)
\qbezier(47,25)(47,65.5)(47,106)
\qbezier(82,25)(82,52)(82,79)
\qbezier(111,25)(111,65.5)(111,106)
\qbezier(138,25)(138,52)(138,79)
\qbezier(165,25)(165,38.5)(165,52)
\qbezier(233,25)(233,26.5)(233,28)
\qbezier(305,28)(393,28)(481,28)
\qbezier(305,72)(393,72)(481,72)
\qbezier(305,106)(393,106)(481,106)
\qbezier(321,25)(321,26.5)(321,28)
\qbezier(375,25)(375,48.5)(375,72)
\qbezier(424,25)(424,48.5)(424,72)
\qbezier(463,25)(463,65.5)(463,106)
}%
{\color{ink}
\linethickness{1.65pt}
\qbezier(47,106)(64.5,92.5)(82,79)
\qbezier(82,79)(110,79)(138,79)
\qbezier(138,79)(151.5,65.5)(165,52)
\qbezier(165,52)(199,40)(233,28)
\qbezier(305,28)(313,28)(321,28)
\qbezier(321,28)(348,50)(375,72)
\qbezier(375,72)(399.5,72)(424,72)
\qbezier(424,72)(443.5,89)(463,106)
\qbezier(463,106)(472,106)(481,106)
}%
{\color{amber}
\linethickness{1.35pt}
\qbezier(47,106)(49.5,106)(52,106)
\qbezier(55,106)(57.5,106)(60,106)
\qbezier(63,106)(65.5,106)(68,106)
\qbezier(71,106)(73.5,106)(76,106)
\qbezier(79,106)(81.5,106)(84,106)
\qbezier(87,106)(89.5,106)(92,106)
\qbezier(95,106)(97.5,106)(100,106)
\qbezier(103,106)(105.5,106)(108,106)
\qbezier(111,106)(113,104)(115,102)
\qbezier(117,100)(119,98)(121,96)
\qbezier(123,94)(125,92)(127,90)
\qbezier(129,88)(131,86)(133,84)
\qbezier(135,82)(136.5,80.5)(138,79)
\put(88,116){\makebox(0,0){\footnotesize Restart}}
}%
\put(111,69){\makebox(0,0){\color{ink}\footnotesize Corrected}}
\put(42,106){\makebox(0,0)[r]{$\sqrt n$}}
\put(42,79){\makebox(0,0)[r]{$\sqrt{n/\ell}$}}
\put(42,52){\makebox(0,0)[r]{$n^{1/3}$}}
\put(42,28){\makebox(0,0)[r]{$1$}}
\put(154,76){\makebox(0,0)[l]{\footnotesize $n/m$}}
\put(205,55){\makebox(0,0){\footnotesize $(n^2/m)^{1/4}$}}
\put(300,106){\makebox(0,0)[r]{$\sqrt n$}}
\put(300,72){\makebox(0,0)[r]{$n^{1/3}$}}
\put(300,28){\makebox(0,0)[r]{$1$}}
\put(331,63){\makebox(0,0){\footnotesize $(nx)^{1/4}$}}
\put(428,98){\makebox(0,0){\footnotesize $\sqrt x$}}
\put(400,62){\makebox(0,0){\footnotesize Plateau}}
\put(47,16){\makebox(0,0){$1$}}
\put(82,16){\makebox(0,0){$\ell$}}
\put(111,16){\makebox(0,0){$\sqrt n$}}
\put(138,16){\makebox(0,0){$\sqrt{n\ell}$}}
\put(165,16){\makebox(0,0){$n^{2/3}$}}
\put(233,16){\makebox(0,0){$n^2$}}
\put(321,16){\makebox(0,0){$1/n$}}
\put(375,16){\makebox(0,0){$n^{1/3}$}}
\put(424,16){\makebox(0,0){$n^{2/3}$}}
\put(463,16){\makebox(0,0){$n$}}
\put(234,5){\makebox(0,0)[r]{\footnotesize Draw count $m$}}
\put(482,5){\makebox(0,0)[r]{\footnotesize Range per draw $x=\rho/m$}}
\end{picture}%
}%
\caption{Two slices of Theorem~\ref{thm:two} (breakpoints schematic, $\ell = 1 + \log n$ in Panel~A). The dashed curve marks the extra cost of enforcing a conditionally exact restart. In Panel~B both classes share the same rate, with a flat $n^{1/3}$ plateau separating fourth-root growth $(nx)^{1/4}$ from square-root growth $\sqrt{x}$.}
\label{fig:phase}
\end{figure}
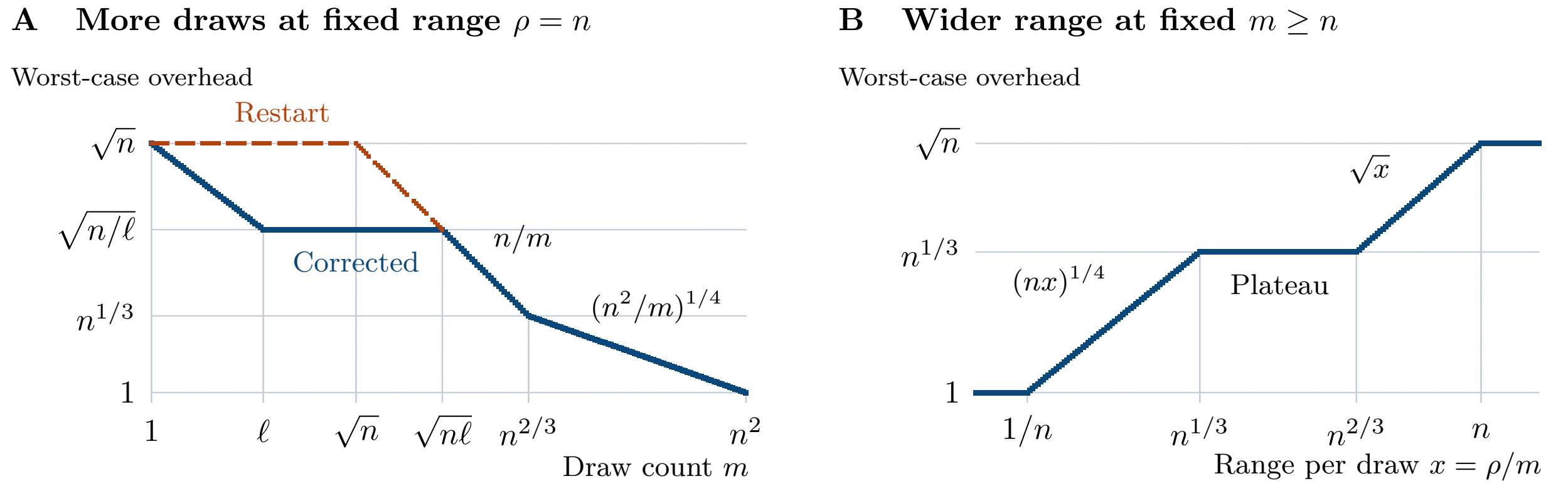

Figure~\ref{fig:phase} displays two slices of Theorem~\ref{thm:two}: Panel~A fixes $\rho = n$ and varies $m$, exhibiting the $\Theta(\sqrt{\log n})$ separation plateau between $m = \ell$ and $m = \sqrt{n}$ as well as the collapse to $O(1)$ once $m \ge n^2$; Panel~B fixes $m \ge n$ and sweeps range per draw $x = \rho/m$, where both classes coincide and transition from $(nx)^{1/4}$ across a flat $n^{1/3}$ plateau to $\sqrt{x}$ and finally $\sqrt{n}$.

\subsection{Exact cross-outcome compensation via a Poisson pilot}\label{sec:pilot-correction}

We now explain the mechanism behind the $\sqrt{\rho/\min(m, 1+\log\rho)}$ upper bound (Appendix~\ref{app:sparse}, covering $m \le n$ and $\rho \le n$). Normalize $U(N) = 1$ and put
\[
 B = \sqrt{\frac{\rho}{\min\{m,\, 1 + \log\rho\}}}.
\]
The sampler achieves expected cost $O(B\,\OPT(w))$ by using a batch-one Poisson pilot in two coupled roles: its acceptance count $X$ shrinks the batch-two priority cutoff, and whenever that shortened batch fails to collect $m$ acceptances, the pilot successes themselves step in as valid output labels. Because this fallback tilts the distribution of how many optional acceptances enter the output tuple, the complementary event $X = 0$---where the entire reference list is read and the true optional acceptance count $h$ becomes known---applies an exact closed-form binomial correction that cancels the tilt.

\paragraph{Batch one.}
Acquire the deterministic heavy set $F_0 = \{i \in N : m U_i \ge 1/B\}$. Independently draw $Z \sim \mathrm{Gamma}(m, 1)$, run independent Poisson processes of rates $U_i - L_i$ up to time $B Z$ for each $i \notin F_0$, and assign each point an independent uniform mark in $(L_i, U_i]$. Query all indices appearing in these processes within batch one. A pilot point at $i$ \emph{succeeds} if its mark is at most $w_i$; let $X$ count pilot successes (including repeated occurrences of an item, while paying for each distinct item once).

Update both bounds to $L'_i = U'_i = w_i$ on the deterministic set $F_0$, deliberately leaving the bounds outside $F_0$ unchanged. Because $F_0$ does not depend on the pilot, the updated lower mass $\lambda = L'(N)$ is deterministic for fixed $w$. Set $\alpha = B\lambda$. Whenever $\alpha \ge 1/6$, simply finish with a fresh exact single-batch sampler on the updated box $[L', U']$ (costing $O(B\,\OPT(w))$). Assume henceforth that $0 < \alpha < 1/6$.

\paragraph{Reference process and count distribution.}
Extend the optional Poisson processes outside $F_0$ from time $B Z$ to time $Z/\lambda$ using only known bounds. Add $m$ guaranteed points with independent labels drawn from $L'/\lambda$: place the $m$th guarantee at $Z/\lambda$ and the other $m-1$ uniformly before it. Taken together, the guaranteed points and true optional acceptances have the exact law of an accepted Poisson process of rates $w_i$ stopped at its $m$th guarantee; hence the labels of its first $m$ acceptances follow $(w/w(N))^{\otimes m}$.

Condition on $Z$, the unordered list of optional points with their marks, and the $m$ guarantee labels, leaving all arrival times before $Z/\lambda$ random. Let $h$ be the total number of true optional acceptances. Each lies inside the pilot $[0, B Z]$ independently with probability $\alpha = B\lambda$, so $X \sim \mathrm{Bin}(h, \alpha)$. When $h > 0$, the first $m$ acceptances form a uniform ordered sample without replacement from the $h$ optional acceptances and the first $m-1$ guarantees (the final guarantee at $Z/\lambda$ cannot enter). The reference probability of selecting $k$ optional positions is therefore hypergeometric:
\[
 Q_k = \frac{\binom{h}{k}\binom{m-1}{m-k}}{\binom{h+m-1}{m}},
 \qquad 1 \le k \le \min(h, m).
\]

\paragraph{Batch two and exact count correction.}
Assign fresh independent $\mathrm{Unif}[0, 1]$ priorities to all optional points and the first $m-1$ guarantees; sorting by these priorities reproduces the reference law while rendering the ordering independent of pilot membership. Using the revealed pilot count $X$, acquire all guaranteed indices and every optional index with priority at most $\beta_X = \min\{1,\, 6\alpha^{\min(X, m)/m}\}$, reusing batch-one reads:
\begin{itemize}
\item \emph{Positive pilot ($X > 0$):} If at least $m$ acceptances (optional successes plus early guarantees) have priority at most $\beta_X$, return the first $m$ in priority order. Otherwise, \emph{force} $k = \min(X, m)$ by sampling $k$ pilot successes and $m - k$ of the first $m-1$ guarantees uniformly without replacement within each pool, and output a uniform random permutation of the $m$ chosen positions.
\item \emph{Zero pilot ($X = 0$):} Here $\beta_0 = 1$, so every optional point is acquired and the exact count $h$ is observed. If $h = 0$, return all $m$ guarantees in reference order. If $h > 0$, draw $k$ from the corrected distribution below, then select $k$ optional acceptances and $m - k$ early guarantees uniformly without replacement and output a uniform random permutation.
\end{itemize}

Conditional on $X = x$, the pilot successes are a uniform $x$-subset of the $h$ optional acceptances, and whether the priority prefix is complete depends solely on the independent priorities. Thus every branch produces the exact uniform subset selection and ordering conditional on the count $k$---even in the presence of repeated item labels. Let $A_k$ be the unconditional probability (under the reference conditioning) of forcing $k$ on $X > 0$, put $A = \sum_j A_j$, and write $P_0 = \Pr(X = 0) = (1 - \alpha)^h$. Because complete prefixes contribute $(1 - P_0 - A)Q_k$ to count $k$, setting the conditional distribution on $X = 0$ to
\[
 \frac{Q_k - (1 - P_0 - A)Q_k - A_k}{P_0}
 = Q_k + \frac{A Q_k - A_k}{P_0}
\]
restores $Q_k$ exactly after averaging over $X$. Appendix~\ref{app:sparse} proves $A_k \le P_0 Q_k$ for every $k$ (guaranteeing nonnegativity for all $\alpha < 1/6$) and evaluates $A_k$ explicitly via finite binomial sums.

\paragraph{A concrete two-draw example.}
Take $m = h = 2$ and $\alpha = 1/36$. Two optional successes compete with one early guarantee, giving $Q_2 = 1/3$. For $X = 1$, the cutoff is $\beta_1 = \min\{1, 6(1/36)^{1/2}\} = 1$, so the prefix is always complete. For $X = 2$, the cutoff shrinks to $\beta_2 = 1/6$, leaving an incomplete prefix with probability $\Pr\{\mathrm{Bin}(3, 1/6) < 2\} = 25/27$. Thus $A = A_2 = \alpha^2(25/27)$. Forcing $k = 2$ on this fallback adds $2A/3$ to the probability of selecting both optional positions; on $X = 0$, the correction lowers the conditional probability of selecting both to $1/3 - 2A/(3 P_0)$, restoring $1/3$ exactly in expectation. The total count $h$ is required only on the $X = 0$ branch where it is observed.

\subsection{Why conditional restarts cannot match cross-outcome compensation}

To see why enforcing conditional exactness blocks the $\sqrt{\log n}$ gain, consider $\rho = n$ and $1 + \log n \le m \le \sqrt{n}$. Assign one distinguished item the interval $[1/n, 1]$ and $n - 1$ tail items the interval $[1/(m n^2), 1/(m n)]$. At the upper corner $U$, the sequential optimum is at most $2$, so any sampler targeting $o(\sqrt{n})$ competitive overhead must keep $\E|Q_1| = o(\sqrt{n})$ on every completion.

Now lower the distinguished item to $1/n$ and elevate a uniform subset of $\lfloor m\sqrt{n}/4 \rfloor$ tail items to $1/(m n)$. On this hidden input, $\OPT(w) = O(\sqrt{n})$, yet batch one discovers only $o(m)$ elevated tail items on average. Because almost all $m$ independent draws must land on distinct elevated items in expectation, most output positions remain uncommitted after batch one. Under the conditional-restart restriction, conditioned on any typical first transcript and commitment, raising \emph{any single unread tail item} $i$ to $1/(m n)$ while keeping all other unread items low creates a valid completion on which $i$ must be returned among the remaining draws with constant probability. This forces batch two to acquire each unread tail item with constant probability---incurring $\Omega(n)$ expected reads against $\OPT(w) = O(\sqrt{n})$, a $\Omega(\sqrt{n})$ ratio. Appendix~\ref{app:restart} proves the full lower bound across all $(n, m, \rho)$.

\subsection{Acquired-weight probing and how the regimes fit together}

Outside the pilot-correction regime, a second mechanism governs larger sample counts $m$: direct independent probing to lift the known lower bound on total mass $W = w(N)$. Normalize $U(N) = 1$, so $\OPT(w)$ lies within a factor of $2$ of $k = \sum_i \min(1, m U_i / W)$. In the fourth-root regime with target factor $B = (n\rho/m)^{1/4}$, the only nontrivial completions satisfy both $k < n/(4B)$ and $W > B/\rho$ (otherwise reading the full index or relying on the initial lower bound $1/\rho$ already achieves ratio $O(B)$). In that regime, at least half of the mass $W$ resides on items with $w_i \ge W/(4k)$, each satisfying $B^2 m w_i \ge 1$. Independently acquiring each item with probability $\min(1, B m U_i)$ in batch one reveals enough true weight $V$ that a Laplace-transform tail bound controls $\E[W/V] = O(B)$, enabling a cheap fresh single-batch restart in batch two (Appendices~\ref{app:dense} and~\ref{app:sparse}; for larger $\rho$, a probability floor $1/B$ on the $\lceil B^2 \rceil$ largest $U_i$ handles the $n^{1/3}$ plateau).

The matching lower bound contrasts a dispersed block of elevated weights against comparison completions in which only the block members already seen in batch one are elevated. Independence of the $m$ output draws forces linear reads on each comparison completion except on an exponentially small event of random tapes---small enough to take a union bound over all possible first-batch observations.

\paragraph{Assembling Theorem~\ref{thm:two} from Appendices~\ref{app:dense}--\ref{app:restart}.}
Each parameter region reduces directly to one of the four appendix theorems:
\begin{itemize}
\item When $m \le n$ and $\rho \le n$, we have $b \le z$, and whenever $(z\rho)^{1/4} > n^{1/3}$ we have $z \ge n^{1/3}$ and $z^3 \ge \rho$. Thus
\[
 \Phi(h_\star) = \min\left\{\sqrt{\frac{\rho}{\min(m, \ell)}},\, \max\bigl\{z, (z\rho)^{1/4}\bigr\}\right\},
\]
which is Theorem~\ref{thm:sparse} (Appendix~\ref{app:sparse}), whose lower bound compares likelihood ratios of first-batch transcripts across two densities of hidden tail items.
\item When $m \le n < \rho$, $h_\star \ge \sqrt{n/(1+\log n)} = \Omega(n^{1/3})$, so capping $a$ by $h_\star$ affects it by at most a constant factor; Theorem~\ref{thm:cross} (Appendix~\ref{app:cross}) establishes the exact rate, where the factor $1 + \log\min\{\rho/n, \ell\}$ in $h_\star^2$ arises from comparing against a sparser hidden input and separating heavy coordinates via two independent samples.
\item When $m \ge n$, $z \le 1$, and whenever $\rho \le n$ we have $a \le \rho^{1/4}$ and $h_\star = \Omega(\rho^{1/4})$, reducing $\Phi(h_\star)$ to $\min\{\sqrt{n}, \max\{1, a, b\}\}$---precisely Theorem~\ref{thm:dense} (Appendix~\ref{app:dense}).
\item Replacing $h_\star$ by $\sqrt{P}$ yields $\min\{\sqrt{P}, \max\{1, z, a, b\}\}$ (since $1, b \le \sqrt{\rho}$), which is the conditional-restart rate Theorem~\ref{thm:restart} (Appendix~\ref{app:restart}).
\end{itemize}

\FloatBarrier

%% file: sections/05-retrieval.tex
\section{Predicted weights and empirical study on quantized indices}\label{sec:measure}

The worst-case theory in Sections~\ref{sec:model}--\ref{sec:dense} treats every completion inside $[L, U]$ on equal footing. On quantized vector indices, however, the resident quantized inner product naturally predicts each item's log-weight at the geometric midpoint $\widehat{w}_i = \sqrt{L_i U_i}$ of its interval. We begin by establishing the exact consistency--robustness trade-off for trusting these predictions in two batches (Section~\ref{sec:mid}), and then evaluate both our multi-batch schedules, midpoint-clock policies, and multi-draw correction across dense and sparse retrieval benchmarks of up to ten million items.

\subsection{Trusting predicted weights: consistency versus robustness}\label{sec:mid}

For a single draw ($m = 1$) at unit costs in two batches, how cheaply can an exact sampler operate when the geometric-midpoint predictions $\widehat{w}_i = \sqrt{L_i U_i}$ are accurate without forfeiting worst-case robustness when they fail?

\begin{theorem}[Accuracy versus worst-case cost]\label{thm:mid}
For $D, \gamma \ge 1$, consider exact two-batch samplers at unit costs over all boxes with $R \le D$ that guarantee expected reads at most $\gamma\,\mathrm{OPT}_1(\widehat{w})$ when $w = \widehat{w}$. The optimal worst-case ratio $\sup_{w \in [L, U]} \E|S(w)|/\mathrm{OPT}_1(w)$ over all such boxes and completions is
\[
 \Theta\bigl(\max\{\sqrt{D},\, D/\gamma\}\bigr).
\]
\end{theorem}

The matching algorithm couples prediction and certification through a single exponential race. Draw independent $E_i \sim \mathrm{Exp}(1)$ and define the earliest, realized, and latest arrival times
\[
 A_i = \frac{E_i}{U_i}, \qquad T_i = \frac{E_i}{w_i}, \qquad B_i = \frac{E_i}{L_i}.
\]
The index minimizing $T_i$ has exact law $w/w(N)$. First screen to the $b$ contending items satisfying $A_i \le \min_j B_j$ (no excluded item can win under any completion). In batch one, acquire the noise-coupled predicted winner $c = \arg\min_i E_i/\widehat{w}_i$ together with the first $\min(k, b)$ contenders sorted by increasing $A_i$. In batch two, acquire every remaining unread contender whose earliest arrival $A_i$ is at most the best revealed arrival time, and return the overall minimum revealed $T_i$.

Setting $k = 0$ (reading only $c$ in batch one) achieves expected reads at most $\kappa\,\mathrm{OPT}_1(w)$, where $\kappa = (\max_i w_i/\widehat{w}_i)/(\min_i w_i/\widehat{w}_i)$ measures relative prediction distortion; at $\kappa = 1$, its read set matches the optimal sequential race identically. Adding a guard prefix of length $k = \lfloor \min\{\gamma, \sqrt{D}\} \rfloor - 1$ protects against bad predictions via a second-moment bound on contender counts. Conversely, any exact sampler with small expected reads at $\widehat{w}$ must keep its batch-one read count small on all completions (since batch one cannot see $w$), allowing an adversary to elevate a hidden subset of items outside batch one and force a costly second batch. Appendix~\ref{app:mid} proves both directions against arbitrary exact samplers without fixing a race.

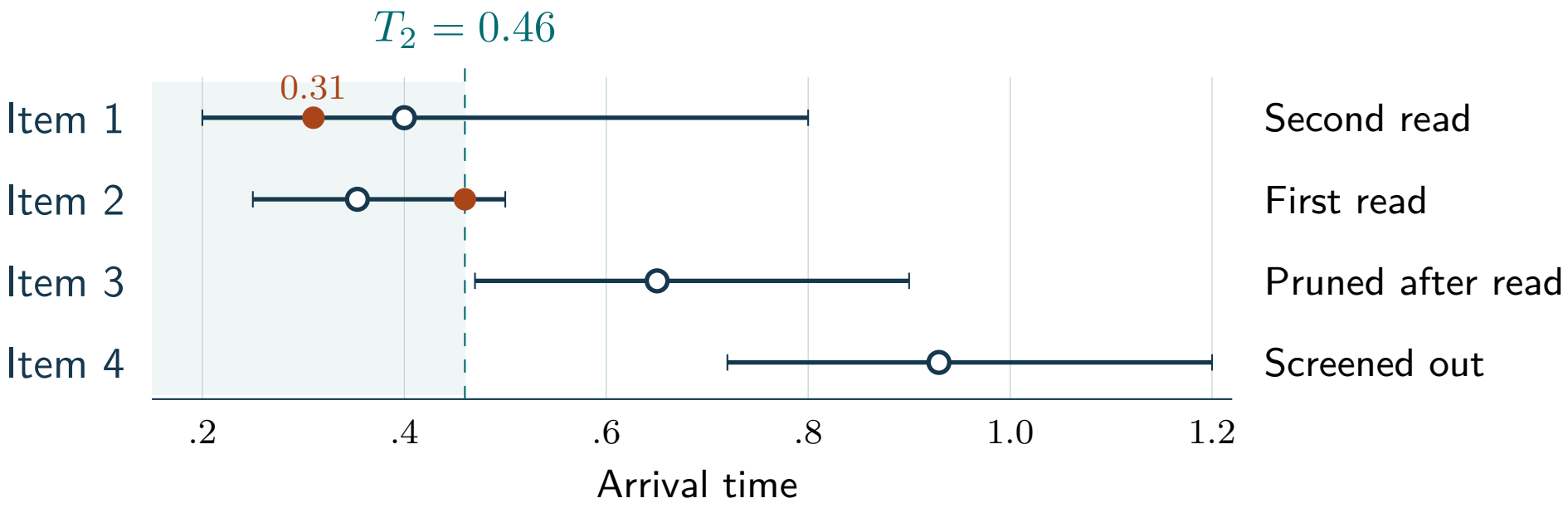
\begin{figure}[htbp]
\centering
\begin{tikzpicture}[x=8.05cm,y=.65cm,font=\small\sffamily]
\fill[sea!6] (.15,.6) rectangle (.46,4.43);
\foreach \x in {.2,.4,.6,.8,1.0,1.2}{
 \draw[linegrey,very thin] (\x,.55) -- (\x,4.5);
 \node[below,font=\scriptsize] at (\x,.5) {\x};
}
\draw[navy] (.15,.55)--(1.22,.55);
\draw[sea,dashed] (.46,.55)--(.46,4.65);
\node[above,text=sea] at (.46,4.65) {$T_2=0.46$};
\foreach \itemno/\y/\a/\b/\pred/\status in
{1/4/.20/.80/.40/{Second read},2/3/.25/.50/.353553/{First read},3/2/.47/.90/.650385/{Pruned after read},4/1/.72/1.20/.929516/{Screened out}}{
 \node[left,text=navy] at (.14,\y) {Item \itemno};
 \draw[navy,line width=1pt] (\a,\y)--(\b,\y);
 \draw[navy] (\a,\y-.10)--(\a,\y+.10) (\b,\y-.10)--(\b,\y+.10);
 \draw[fill=white,draw=navy,line width=1pt] (\pred,\y) circle (2.35pt);
 \node[right,font=\footnotesize\sffamily] at (1.235,\y) {\status};
}
\fill[rust] (.31,4) circle (2.55pt) (.46,3) circle (2.55pt);
\node[above,text=rust,font=\scriptsize] at (.31,4.02) {$0.31$};
\node[align=center,font=\footnotesize\sffamily] at (.69,-.48) {Arrival time};
\end{tikzpicture}
\caption{A two-batch exponential race. Each segment spans the arrival interval $[A_i, B_i]$; open circles mark midpoint predictions $\widehat{T}_i$ and solid circles mark revealed times $T_i$. The initial screening deadline is $\min_j B_j = 0.50$. Reading predicted winner item~2 moves the deadline to $T_2 = 0.46$, pruning item~3 and leaving only item~1 for batch two.}
\label{fig:clocks}
\end{figure}

\paragraph{Prediction and certification use different comparisons.}
For fixed exponential draws, each item's arrival lies in $[A_i, B_i]$ with geometric-midpoint prediction $\widehat{T}_i = \sqrt{A_i B_i}$. Figure~\ref{fig:clocks} illustrates how one batch-one read shrinks the certification deadline: acquiring the predicted winner (item~2, $T_2 = 0.46$) immediately prunes item~3 ($A_3 = 0.47 > 0.46$), leaving only item~1 for batch two. Even if item~1 had realized $T_1 = 0.48$ (so item~2 still won), reading item~1 would remain mandatory to certify the outcome under this race.

\paragraph{Choosing a guard prefix.}
With $k = \lfloor \min\{\gamma, \sqrt{D}\} \rfloor - 1$, exact consistency ($\gamma = 1$) forces $k = 0$ and leaves worst-case overhead $\Theta(D)$: at $D = 10^4$, permitting a factor $\gamma = 10$ at the midpoint buys a $9$-item prefix and drops worst-case overhead to order $10^3$, while $\gamma = 100$ recovers the unrestricted two-batch rate $\Theta(\sqrt{D}) = 10^2$. We now test this mechanism alongside our multi-batch schedules and multi-draw correction on real quantized indices.

\subsection{Evaluation protocols and quantized intervals}

To test our theory cleanly without conflating incompatible metrics, we separate three evaluation protocols on the same collections:
\begin{enumerate}
\setlength\itemsep{1pt}
\item \emph{Exact sampling (primary metric):} distinct full vectors acquired per exact draw (or $m$-draw tuple) from a fixed target softmax distribution, matching the unit-cost model of Section~\ref{sec:model}.
\item \emph{Certified retrieval:} removing sampling noise, distinct full vectors acquired to certify and return the exact ordered top ten together with their payloads.
\item \emph{Native retrieval:} standard ranking evaluation of each search system on its own task---recall@10 and throughput for nearest neighbors, and nDCG@10 for text.
\end{enumerate}

For each dense document vector $d_i$, the resident local index stores a symmetric scalar-quantized vector $\widetilde{d}_i$ together with its scalar residual norm $\|d_i - \widetilde{d}_i\|_2$. By Cauchy--Schwarz, the inner product $q^\top d_i$ lies in the interval centered at $q^\top \widetilde{d}_i$ with radius $\|q\|_2 \|d_i - \widetilde{d}_i\|_2$ (plus a small double-precision numerical margin; Appendix~\ref{app:poisson}). For Euclidean SIFT we subtract the locally stored $\|d_i\|^2/2$ from both endpoints. Exponentiating at temperature $0.01$ produces valid weight intervals $[L_i, U_i]$. The offline simulator computes exact scores in double precision to verify interval containment and identify the full-read reference winner; every sampling policy sees a true score $w_i$ only after requesting vector $i$. Repeated requests for the same index incur zero extra cost, and nonempty batches are recorded separately. Because scanning the resident codes and drawing exponential variates happen locally, these counts isolate external full-vector acquisitions rather than end-to-end wall-clock time. Complete experimental scripts and reproduction notebooks are available at \url{https://github.com/ModeLiberaL/exact-interval-sampling}.

\subsection{Collapsing single-batch overhead with two and three batches}

We embed the SciFact and FiQA collections from BEIR \citep{beir} using E5-small-v2 \citep{e5}. Alongside the full $57{,}638$-document FiQA index and the $5{,}183$-document SciFact index, we include a $5{,}183$-document FiQA subset sharing queries with full FiQA to isolate corpus size from score dispersion. Within each race, all schedules share the same marked Poisson process (Appendix~\ref{app:poisson}); each batch tightens the arrival deadline and the final batch acquires all remaining contenders. On $128$ training queries we select a fixed batch increment minimizing mean reads separately for each precision and round cap, and compare this tuned schedule against $R$-based geometric budgets, their randomly shifted counterpart from Section~\ref{sec:rounds}, and geometric prefixes of the realized single-batch set. Across all three indices, four precisions, $256$ held-out queries, and eight one-draw replicates per query ($24{,}576$ races total), every schedule matches the exhaustive reference winner identically.

Adding a second and third batch collapses single-batch acquisition cost dramatically (Table~\ref{tab:sci} and Figure~\ref{fig:acquisition}). At six bits on full FiQA, single-batch expected reads of $269.01$ drop by more than $3\times$ to $85.91$ in two batches and by $6.5\times$ to $41.36$ in three batches, coming within $2.3\times$ of the round-unrestricted sequential optimum ($17.98$). At eight bits, intervals tighten enough that even a single batch averages at most $4.04$ reads on every index (Figure~\ref{fig:acquisition}). Comparing three-batch geometric budgets against tuned fixed increments shows that corpus geometry matters even at identical index size: geometric scheduling saves $2.95$ reads on SciFact ($[-4.12, -1.73]$) while using $1.31$ more on the size-matched FiQA subset ($[0.50, 2.08]$), with higher mean nonempty batch counts on both. The randomly shifted schedule averages $39.51$, $40.81$, and $52.49$ reads in table order, above the unshifted geometric baseline---reflecting the difference between minimax protection against adversarial completions (Theorem~\ref{thm:rounds}) and average cost over benign query populations.

\begin{table}[htbp]
\centering
\caption{Six bits per coordinate on BEIR E5-small-v2 indices. Sequential and one-batch entries are exact expectations; remaining entries are mean distinct reads, with mean nonempty batches in parentheses for the two three-batch schedules compared in the last column. Difference is geometric minus tuned at three batches, with a query-paired 95\% interval from 5,000 resamples.}
\label{tab:sci}
\small
\begin{adjustbox}{max width=\linewidth}
\begin{tabular}{@{}lrrrrrr@{}}
\toprule
Index & Sequential & One & Geom., two & Geom., three & Tuned, three & Difference\\
\midrule
SciFact &16.35&231.95&44.25&28.22 (1.77)&31.18 (1.30)&$-2.95\ [-4.12,-1.73]$\\
FiQA subset &16.51&183.38&49.93&29.74 (1.89)&28.43 (1.48)&$+1.31\ [0.50,2.08]$\\
FiQA &17.98&269.01&85.91&41.36 (1.82)&38.09 (1.21)&$+3.26\ [1.14,5.65]$\\
\bottomrule
\end{tabular}
\end{adjustbox}
\end{table}

\subsection{Midpoint-clock prediction and guard prefixes at million-to-ten-million scale}

We next evaluate the two-batch prediction policies of Section~\ref{sec:mid} on the complete ANN-Benchmarks collections \citep{ann}: SIFT ($1{,}000{,}000$ vectors), GloVe ($1{,}183{,}514$ vectors), and Deep Image ($9{,}990{,}000$ vectors). Each index uses $64$ tuning queries and $256$ disjoint evaluation queries with four exponential races per query. All ten policies in Appendix~\ref{app:ann} share the exponential clocks of Section~\ref{sec:mid} (reused across precisions, giving $3{,}072$ distinct query--race pairs and $9{,}216$ evaluations across $5$, $6$, and $8$ bits), and every policy matches the exhaustive full-read winner on all $9{,}216$ races. Paired $95\%$ confidence intervals resample evaluation queries with their races together while holding the tuning split fixed.

We compare three two-batch interval policies sharing the same screening and second-batch certification rule: \emph{Prefix} adapts the geometric certificate schedule of \citet[Algorithm~4.10]{meissner} by fetching the first $\lceil\sqrt{b}\rceil$ screened contenders in $A_i$ order; \emph{Tuned} selects a fixed prefix length on the $64$ tuning queries; and \emph{Mid} fetches solely the noise-coupled midpoint winner $c = \arg\min_i E_i/\sqrt{L_i U_i}$ with zero tuning. As an external baseline, Lazy Gumbels \citep{mussmann} bounds the entire tail uniformly by the $k$th true weight. Even when granted the exact top-$k$ identities for free and the oracle per-query optimal $k$, that uniform-tail rule requires at least $94$ reads on average on every collection (Table~\ref{tab:lazy}), confirming the value of per-item interval bounds.

\begin{table}[htbp]
\centering
\caption{Distinct full-vector reads for a single exact draw at six bits per coordinate on ANN-Benchmarks. Seq.\ reports the analytic sequential optimum $\mathrm{OPT}_1(w)$ (empirical means appear in Table~\ref{tab:allreads}). Prefix, Tuned, and Mid use at most two batches. Rightmost columns show relative percentage savings of Mid over each comparator with query-paired 95\% bootstrap intervals.}
\label{tab:ann}
\small
\begin{adjustbox}{max width=\linewidth}
\begin{tabular}{@{}lr rrrr rr@{}}
\toprule
Index & Items & Seq. & Prefix & Tuned & Mid & vs.\ Prefix & vs.\ Tuned \\
\midrule
SIFT & 1,000,000 & 6.96 & 8.18 & 7.49 & 7.46 & $8.80\ [7.34,10.33]$ & $0.35\ [-0.36,1.04]$ \\
GloVe & 1,183,514 & 3.34 & 3.81 & 3.56 & 3.36 & $11.77\ [9.95,13.71]$ & $5.54\ [3.18,8.20]$ \\
Deep Image & 9,990,000 & 7.21 & 7.92 & 7.28 & 7.36 & $7.14\ [5.01,9.19]$ & $-0.99\ [-2.86,0.53]$ \\
\bottomrule
\end{tabular}
\end{adjustbox}
\end{table}

At six bits, tuning-free Mid approaches the sequential optimum closely ($7.46$ vs.\ $6.96$ on SIFT, $3.36$ vs.\ $3.34$ on GloVe, $7.36$ vs.\ $7.21$ on ten-million-item Deep Image) and saves $7.14\%$--$11.77\%$ of full-vector reads over Prefix across all three collections (Table~\ref{tab:ann}). On GloVe, both Mid and Tuned issue exactly one read in batch one ($k = 1$), isolating \emph{which} single item to fetch first and yielding a statistically resolved $5.54\%$ $[3.18, 8.20]$ reduction over Tuned. On SIFT and Deep Image, Tuned allocates two reads to batch one (trading slightly fewer batches on average; Table~\ref{tab:waves}) and matches Mid within statistical noise ($0.35\%$ $[-0.36, 1.04]$ and $-0.99\%$ $[-2.86, 0.53]$), while Mid requires no held-out tuning queries.

\paragraph{Causal ablations: noise coupling and guard prefixes.}
Controlled interventions confirm why Mid succeeds and when a guard prefix pays off (Table~\ref{tab:intervene}). On six-bit SIFT, the midpoint prediction $c$ wins $90.7\%$ of races, yet certifying its victory still triggers a second batch in roughly $86\%$ of races. Holding the screening and completion rule identical, removing the exponential clocks from the first choice (picking the largest unperturbed midpoint weight instead of $c$) inflates reads nearly fourfold from $7.46$ to $29.71$. Retaining the exponential clocks while degrading weight predictions to alternating endpoints ($U_i$ on even indices, $L_i$ on odd) raises reads from $7.46$ to $12.42$. As quantization coarsens to five bits on Deep Image, prediction accuracy drops from $88.7\%$ to $79.7\%$, and unguarded Mid pays $61.15$ reads; adding the geometric guard prefix of Theorem~\ref{thm:mid} reduces reads to $55.99$, closely matching Tuned ($55.16$; Figure~\ref{fig:ann}). These ablations directly corroborate both components of Theorem~\ref{thm:mid}: noise-coupled prediction minimizes reads when intervals are tight, while a guard prefix absorbs prediction errors when intervals widen.

\subsection{Ranking quality versus exact sampling cost, and small-$m$ multi-draw behavior}

\paragraph{Using retrieval systems as free proposers.}
A natural systems question is whether an existing high-performance ANN or learned sparse retriever can simply propose batch one for free. To give retrieval baselines the strongest possible advantage, we supply a ranked shortlist $P_k$ at zero acquisition cost, select the predicted winner $c_k$ among surviving candidates in $P_k$, and certify globally in batch two, tuning the shortlist cutoff $k$ separately per index and proposer (Appendix~\ref{app:legacy}).

On SIFT and Deep Image, wide ScaNN search attains $100\%$ measured recall@10 under the benchmark tolerance; yet even with $256$ free candidates, exact sampling still costs $10.28$ reads on SIFT and $8.84$ on Deep Image, compared with $7.46$ and $7.36$ for unrestricted Mid (Table~\ref{tab:annprop}). The reason is probability-mass leakage: on SIFT, the top ten items carry only $44.25\%$ of the softmax probability mass on average ($71.58\%$ on Deep Image), so restricting batch one to top-ranked neighbors frequently misses the noise-perturbed winner. On GloVe, where the top ten carry $95.39\%$ of the mass, free $256$-candidate ScaNN nearly matches Mid ($3.38$ vs.\ $3.36$). In native retrieval throughput on SIFT, QSG serves $23{,}103$ queries/s at $95.2\%$ recall on its host, whereas our exact certified top-ten scan on a different CPU serves $7.91$ queries/s including a full resident matrix--vector product (Table~\ref{tab:native}), reinforcing that exact certification and approximate search solve fundamentally different problems.

The same separation appears cleanly in text retrieval across all $948$ BEIR SciFact and FiQA test queries. In native ranking, SPARSEUP-v2 \citep{sparseup} achieves nDCG@10 of $0.7500$ (SciFact) and $0.5113$ (FiQA), substantially outperforming E5-small-v2 ($0.6875$ and $0.3747$). When the exact sampling target is held fixed at the E5 softmax distribution, however, proposing from SPARSEUP-v2's free top-$100$ list costs $23.43$ additional reads on SciFact and $62.54$ additional reads on FiQA relative to unrestricted Mid (Table~\ref{tab:beirnative}). Conversely, changing the target distribution to SPARSEUP-v2's own impact scores transforms the sampling geometry: with four-bit quantized positive impacts, Mid acquires just $1.192$ (SciFact) and $1.701$ (FiQA) full documents per exact draw---matching the mean cost with free top-$100$ native proposals---while certified retrieval recovers the exact ordered top ten on every test query at $13.290$ and $16.755$ payloads (Table~\ref{tab:postings}). Ranking quality is a property of the scoring model; exact sampling cost is governed by interval tightness and distribution-aware batching.

\paragraph{Eight independent draws per request: empirical regime boundary.}
Finally, to test the multi-draw correction of Section~\ref{sec:pilot-correction} at small sample count, we run Pilot and Restart on the \emph{exact same} batch-one read set for $m = 8$ independent draws per request on BEIR (distinct from the eight one-draw replicates in Table~\ref{tab:sci}), comparing realized Pilot reads against the conditional expected cost of a fresh single-batch Restart on the updated box while charging both for the shared first batch. On six-bit full FiQA, Pilot averages $961.1$ reads versus $789.4$ for Restart, a paired difference of $+171.7$ ($95\%$ CI $[146.5, 197.7]$; Table~\ref{tab:pilot}). At eight bits both procedures always trigger the direct-restart branch, making the pilot overhead larger than direct one-batch sampling. This empirical behavior mirrors the regime boundary of Theorem~\ref{thm:two}: the asymptotic $\Theta(\sqrt{\log n})$ advantage of cross-outcome compensation begins at $m \ge 1 + \log n$ on worst-case boxes of range $\rho = n$, above $m = 8$ for both indices, and empirical query ranges $U(N)/L(N)$ vary substantially across natural queries.

\FloatBarrier

%% file: sections/06-related-work.tex
\section{Related work}\label{sec:related}

Which queries are unavoidable depends sharply on what the algorithm must guarantee. A certification algorithm identifies the winner for a fixed realization of scores or clocks; an exact sampler is free to couple distinct inputs arbitrarily and to compensate conditional biases across first-batch outcomes, provided the marginal output law is exact on every completion. The landscape shifts again when every returned item's payload must be acquired, when $m$ independent draws share a cache, or when adaptive rounds are hard-capped. We position our theorems alongside the closest lines of work across four areas.

\subsection{Interval queries, limited adaptivity, and shared costs}

\paragraph{Certification under explorable uncertainty.}
For a single draw, fixing independent unit exponentials $E_i$ converts sampling into finding the minimum of arrival intervals $[E_i/U_i, E_i/L_i]$, linking the problem to optimization under explorable uncertainty---specifically, certifying the minimum-weight basis of a rank-one uniform matroid. Given all realized values, \citet{diwanverify} compute minimum-cost certificates for minimum-weight matroid bases in polynomial time, including closed uncertainty regions. \citet{guptaupdate} consider selection when queries shrink intervals incrementally rather than resolving values immediately; in our model, each read permanently settles $w_i$ and delivers the associated payload.

For deterministic round-limited certification of an extremum on $n \ge 2$ items, \citet[Sec.~4.5, Theorem~4.29]{meissner} proves the tight query ratio $\lceil n^{1/r} \rceil$ relative to an offline smallest certificate, achieved for minimum-finding by geometrically growing prefixes in left-endpoint order (Algorithm~4.10 and Theorem~4.31, which motivate our Prefix comparator in Section~\ref{sec:measure}). \citet[preprint, pp.~5, 7--8, 19--20, Theorems~6.1 and~6.2]{erlebach} fix per-round query capacity $k$, prove $1$-round-competitiveness of left-endpoint prefixes for minimum-finding, and establish deterministic reductions between fixed-round and fixed-capacity guarantees.

Randomization reduces certification cost in sequential models: \citet{halldorssort} achieve a randomized $3/2$-competitive ratio for sorting under uncertainty, and \citet[Theorem~4]{mathwieser} attain $3/2$ for spanning-tree verification on cactus graphs (a single cycle corresponds to maximum-edge identification), both without hard round caps. Under a known prior over hidden values, \citet{chaplickstoch} minimize expected decision-tree cost for minimum identification and related tasks, while \citet{bampisorient} share queries across overlapping hyperedge minima. In stochastic submodular cover with limited adaptivity, \citet{agarwallimited} permit stopping inside a round, whereas \citet[Appendix~A of the full version]{ghuge} show an exponential separation ($O(s)$ vs.\ $\Omega(2^{s/r})$) when an entire parallel batch must be paid for upfront.

\emph{Relation to Theorem~\ref{thm:rounds}.} Certifying a fixed exponential race suffices for one draw, but lower bounds for certifying a prescribed coupling do not extend to arbitrary exact samplers that may vary their coupling across inputs. Theorem~\ref{thm:rounds} compares against the sequential exact-sampling benchmark $\OPT(w)$ (including mandatory payload acquisition) and proves unit-cost lower bounds across all exact samplers by coupling runs only up to the first query on a hidden coordinate.

\paragraph{Shared acquisition costs and the coverage cone.}
\citet[Eq.~(2) and Theorem~1.1]{chakrabarty} characterize coverage functions by nonnegativity of the $W$-transform coefficients $c_B$ multiplying group-intersection indicators $\ind\{S \cap B \ne \varnothing\}$. Because every feasible sampler acquires a nonempty set, $c_N$ contributes a constant offset. Theorem~\ref{thm:cone} proves that nonnegativity of $c_B$ on all nonempty proper groups is both necessary and sufficient for pointwise optimality of cached rejection sampling. The necessity proof in Appendix~\ref{app:necessity} goes beyond algebraic characterization by constructing an implementable exact sampler whose joint law perturbs one target group's touch probability while holding every other group's touch probability and the exact product output law fixed across the box.

\subsection{Exact sampling, parallel scheduling, and speculative verification}

\paragraph{Envelopes, Bernoulli races, and exponential races.}
Adaptive rejection sampling refines upper envelopes and lower squeezes as density evaluations accumulate for log-concave densities \citep{gilkswild} or regular densities under fixed budgets \citep{achddou}; \citet[Definition~1]{chewi} count queries required to build an envelope of mass at most twice the target for shape-constrained discrete laws. In our model, intervals $[L_i, U_i]$ supply both envelopes upfront: marks below $L_i$ certify acceptance prior to reading item $i$, allowing a batch to plan through the $m$th guarantee, while mandatory payload acquisition still charges for returning known-weight items.

Sampling $i$ with probability $U_i/U(N)$ and accepting with unknown coin probability $w_i/U_i$ is a special case of the Bernoulli race \citep{schmon}. Caching revealed weights decouples distinct reads (at most $n$) from raw proposal counts ($m U(N)/w(N)$), and Lemma~\ref{lem:groups} pins down the exact probability of touching every subset $B \subseteq N$. \citet[Lemmas~7.8, 7.9, and~7.13]{maddison} connects rejection and perturbation representations of exponential races; A$^*$ sampling \citep{astar} and Lazy Gumbels \citep[Algorithm~1 and Theorem~3.1]{mussmann} search for Gumbel maxima using regional or top-$k$ tail bounds. Extending perturbation races to multiple draws changes the target: taking the top $m$ perturbed items yields sampling \emph{without} replacement \citep{kooltopk}, whereas our product target $(w/w(N))^{\otimes m}$ requires independent draws with replacement.

\paragraph{Parallel sampling and randomized schedules.}
\citet{anaricount} and \citet{anariauto} develop parallel samplers for joint distributions with dependent coordinates given oracle access to conditional marginals. On our product distribution $(w/w(N))^{\otimes m}$, querying the unconditional first-coordinate marginal would immediately reveal the normalized law; our oracle reveals only one unnormalized weight per acquired item, while all $m$ draws share acquisition costs. Most closely related to Corollary~\ref{cor:fixed}, \citet{lijinwei} prove a sharp separation between randomized schedules and deterministic adaptive schedules under a hard round cap in parallel discrete generation (masked diffusion): there, deterministic adaptive schedules suffer linear KL divergence and asymptotic TV error $1/4$ due to coordinate dependence, whereas randomized schedules achieve exponentially small error. Our Corollary~\ref{cor:fixed} operates in an orthogonal regime where \emph{both} classes must be completely exact and compares distinct acquisition cost, establishing a $\Theta(\max\{1, \min(r, (\log D)/r)\})$ separation between predetermined read counts and a single uniform log-shift.

\paragraph{Conditional exactness and cross-outcome compensation.}
In speculative decoding, target models verify draft prefixes in parallel and draw from a residual distribution upon rejection \citep{leviathan}; verifying blocks jointly improves expected accepted length while preserving the exact sequence law \citep{sunblock}. Closely related to our conditional-restart notion, \citet[Sec.~3]{targetrows} analyze draft-tree conditioning and cross-round reuse of verified target probability distributions, identifying when exact reuse requires matching full context addresses. While those works optimize token acceptance under sequential language-model verification, Theorem~\ref{thm:two} and Corollary~\ref{cor:restart-gap} quantify the \emph{distinct-acquisition} penalty of enforcing conditional exactness per batch-one transcript when $m$ independent draws share cached payloads, revealing an exact $\Theta(\sqrt{\log n})$ separation eliminated by cross-outcome binomial count correction (Section~\ref{sec:pilot-correction}).

\subsection{Learning-augmented queries and online bidding}

\paragraph{Consistency and robustness with predictions.}
Learning-augmented algorithms trade off \emph{consistency} (competitive ratio under accurate predictions) against \emph{robustness} (worst-case ratio under arbitrary errors), as in ski rental \citep{purohit,weizhang} and explorable uncertainty \citep{predict,predictmst,predicthyper}. For interval minimum-finding, predictions identify mandatory queries under the forecast \citep[Lemma~4.1]{predict}; for MST and hypergraph orientation, consistency $1 + 1/k$ trades off against robustness $k$, while single-set sorting admits consistency $1$ and robustness $2$ \citep{predictmst,predicthyper}.

In Theorem~\ref{thm:mid}, the geometric-midpoint forecast $\widehat{w}_i = \sqrt{L_i U_i}$ is coupled directly to the target exponential clocks $E_i$ to pick the batch-one predicted winner---reusing target randomness in a spirit analogous to noise-coupled speculative draft trees \citep{pando}. Under two batches and unit costs, matching $\mathrm{OPT}_1(\widehat{w})$ at consistency $\gamma = 1$ forces robustness $\Theta(D)$, while relaxing consistency to $\gamma$ permits a guard prefix that lowers optimal robustness to $\Theta(\max\{\sqrt{D}, D/\gamma\})$ against all exact samplers.

\paragraph{Online bidding, partially shifted grids, and queueing renewal equations.}
Classical online bidding charges the \emph{sum} of all bids through the first one reaching an unknown threshold, where a uniform log-shift achieves competitive ratio $e$ \citep[proof of Theorem~1(b)]{bidding}, with learning-augmented and noisy-advice extensions in \citet{untrusted} and \citet{noisyseq}. Bounded bidding charges only the $k$ largest bids \citep{bounded}, which coincides with paying only the winning bid at $k = 1$, but leaves the number of bids unbounded (allowing ratios arbitrarily close to $1$ on $[1, D]$). Our scalar game in Theorem~\ref{thm:exact-factor} and Appendix~\ref{app:scalar} caps the number of bids at $r$ while charging only the winning bid.

Our $r$-round intermediate budgets in Section~\ref{sec:rounds} directly rescale the partially shifted geometric grid of \citet[Theorem~10]{simon} and \citet[Appendix~A.1.2]{degryse} (setting $\ell = \beta$ and $h = a + d - \beta$ in the latter notation), with the round limit $r$ fixing both shift width and spacing and Lemma~\ref{lem:tail} bridging expected endpoints to realized costs. For the exact constant under $1 \le C(S) \le D$, Appendix~\ref{app:scalar} builds on the stopping-bid tail bounds of \citet[Eq.~(12)]{degryse} and \citet[Eq.~(18)]{biddingprofile}. As detailed in Remark~\ref{rem:dde-md1} of Appendix~\ref{app:scalar}, an exponential change of variables maps the interior derivative of our renewal equation to the delay differential equation of \citet[Sec.~3.2, Eq.~(3)]{biddingprofile}, while our finite-horizon terminal condition introduces a jump discontinuity that prevents truncating their solution; moreover, $F_c(u) = \E[c^{-T_u}]$ admits a closed-form identification with the complementary stationary waiting-time distribution of an $M/D/1$ queue \citep[Sec.~3.7, Eq.~(54)]{vanleeuwaarden}. The novel contributions here are the exact finite-horizon boundary optimum (including discrete price tables and growing-$r$ transitions) and the bidirectional reduction proving that no exact sampler can beat the bidding bound.

\subsection{Unbiased softmax estimation and certified retrieval}\label{sec:softmax-prior}

\paragraph{Bias of fixed-size negative sampling.}
The softmax gradient identity in Section~\ref{sec:intro} motivates reducing score evaluations via kernel-feature proposals \citep{blanc} or dispersion-corrected two-level sampling \citep{twolevel}. \citet[Theorem~3.1]{linbias} prove that no estimator depending solely on the positive logit and a fixed number of uniformly sampled negative logits (without replacement) can estimate the positive class probability unbiasedly across all logits. By contrast, an exact draw from $w/w(N)$ makes the positive-class indicator unbiased identically, at the price of a random read count even under a fixed round cap.

\paragraph{Why exactness forces positive probability of a full read.}
A decision-tree parity argument \citep{bdw} makes this obstruction explicit in our model, even with unlimited adaptivity. Fix $i \in N$ and $w_i$ with $n \ge 2$, and suppose $L_j < U_j$ for every $j \ne i$. Consider all $2^{n-1}$ corners formed by choosing $w_j \in \{L_j, U_j\}$ for each $j \ne i$, assigning each corner sign $(-1)^{u(w)}$ where $u(w)$ counts coordinates set to their upper endpoint. Suppose an exact sampler reads at most $n - 1$ items almost surely at every corner; fix a random tape on which this holds and all corner runs terminate. Any transcript returning $i$ as its first sample must acquire $i$ and leave at least one coordinate $j \ne i$ unread. Toggling $w_j$ between $L_j$ and $U_j$ pairs identical transcripts with opposite signs, so the signed sum of first-sample indicators vanishes on every such tape and hence in expectation. For the exact target probabilities, however,
\[
 \sum_{\text{corners } w} (-1)^{u(w)} \frac{w_i}{w(N)}
 = \int_0^\infty w_i e^{-t w_i}
   \prod_{j \ne i} \bigl(e^{-t L_j} - e^{-t U_j}\bigr)\,dt > 0.
\]
Thus some completion must trigger a full $n$-item read with strictly positive probability. Our round-complexity bounds characterize how cheaply exact samplers can operate in expectation while retaining that necessary full-read tail.

\paragraph{What an index certifies.}
An exact top-$k$ list can support softmax sampling via Lazy Gumbels \citep{mussmann,haris}, bounding the entire tail by the $k$th score and inspecting at most $n/k$ tail perturbations in expectation; Table~\ref{tab:lazy} separates the cost of reading known top-$k$ scores from certifying those identities from intervals. For exact nearest-neighbor retrieval, CertEx \citep{certex} and Zarc \citep{zarc} prune candidates locally using distance certificates before fetching surviving vectors from remote or host memory. Section~\ref{sec:measure} applies the same local-certificate / remote-payload architecture to two distinct tasks: certified top-ten retrieval compares each item's score upper bound against the tenth-best revealed lower bound, whereas exact single-draw sampling compares each item's earliest arrival $E_i/U_i$ against the best revealed arrival $T_j$, allowing even a low-scoring item to win when its exponential clock is small.

%% file: sections/07-scope.tex
\section{Scope, limitations, and open questions}\label{sec:limits}

Our results provide a tight characterization of round-limited exact sampling under coordinatewise interval uncertainty. We record the precise scope of the model assumptions and highlight three open directions.

\paragraph{Acquisition model and shared charges.}
The unit-cost theorems count distinct payloads requested, capturing settings in which returning an item requires fetching or computing its associated vector or object even if its scalar weight is already known. When all weights are known upfront ($L = U$), the optimal cost is therefore the expected number of distinct outputs in $m$ draws; if only indices were needed without payloads, that cost would be zero. Block-level storage fetches are captured by group charges $c_B \ge 0$ provided a query reveals only the weights of items explicitly requested; if fetching a storage block also reveals all unrequested weights inside the block for free, the observation model changes and deserves separate analysis.

\paragraph{Local computation versus external fetches.}
The experiments in Section~\ref{sec:measure} deliberately separate external full-vector reads, communication rounds, and end-to-end throughput. Scanning a resident quantized index still requires $O(n)$ local work and can dominate elapsed time on single-host CPU hardware---for example, six-bit certified top-ten retrieval on Deep Image fetches $158.21$ full vectors on average yet runs at $1.03$ queries/s due to the full double-precision matrix--vector scan (Appendix~\ref{app:legacy}). Our read and round reductions translate into wall-clock speedups specifically when remote RPC latency, disk I/O, or heavy exact scoring (such as cross-encoder or model forward passes) dominates local quantized scanning. Identifying exact hardware crossover points requires co-measuring resident scan time and remote batch service latency on the same target architecture.

\paragraph{Box independence and finite precision.}
All lower bounds assume the Cartesian interval box $[L, U]$, in which every coordinate combination is a feasible completion. Structural side information---such as a known partition function $w(N)$, low-rank geometric constraints on $d_i$, or known correlations across items---can rule out the adversarial completions used in our lower bounds and may admit strictly cheaper optimal benchmarks. Conversely, every upper bound valid across $[L, U]$ remains valid on any subset of the box (measured against the box benchmark $\OPT(w)$). Mathematical exactness is proved in real arithmetic; empirical interval containment checks and coupled replay matches in double precision are verified and reported separately (Appendices~\ref{app:poisson} and~\ref{app:ann}).

\paragraph{Open questions.}
Three theoretical questions emerge directly from this work:
\begin{enumerate}
\setlength\itemsep{2pt}
\item \emph{Using random pilot weights inside exact corrections.} The two-batch Poisson-pilot algorithm in Section~\ref{sec:pilot-correction} updates its interval bounds only on the deterministic set $F_0$ so that $\lambda = L'(N)$ stays independent of the pilot realization. Incorporating the weights revealed by random pilot draws into the updated box---while preserving exactness despite the resulting selection bias---could narrow the gap between minimax-optimal corrections and average-case restarts at modest $m$.
\item \emph{Adaptive deterministic batch sizes.} Corollary~\ref{cor:fixed} proves an exact $\Theta(\max\{1, \min(r, (\log D)/r)\})$ separation between randomized schedules and samplers whose cumulative read counts are fixed before randomization. Whether deterministic policies that dynamically choose subsequent batch sizes from revealed weights can match $O(f_r(D))$ without external schedule randomization remains open.
\item \emph{Multi-round phase diagrams with finite weight range.} Theorem~\ref{thm:two} resolves the complete joint dependence on $(n, m, \rho)$ and the exact penalty of conditional restarts for $r = 2$ batches. Extending the joint $(n, m, \rho)$ characterization---and determining how cross-outcome compensation compounds across $r \ge 3$ batches---is a compelling open problem.
\end{enumerate}

%% file: references.tex
\begingroup\small
\setlength{\bibsep}{5pt}

\endgroup

%% file: appendices/a-cost-condition.tex
\section{Necessity of the cost condition}\label{app:necessity}

Fix a box with \(0<L_i<U_i<\infty\) for every \(i\). The unknown
weights may equal either endpoint. To prove necessity in
Theorem~\ref{thm:cone}, fix any nonempty proper subset \(B\subsetneq N\).
We construct an exact one-batch sampler that increases the probability
of touching \(B\) and preserves the touch probability of every other
group. The main constraint is that the batch must be chosen before
seeing any weights, while the output law must be exact for every
completion. We first construct the joint law of the batch and a single
output.

\paragraph{A reference joint law.}
Put \(U_\Sigma=U(N)\). At each step independently propose \(j\) with
probability \(U_j/U_\Sigma\) and draw a uniform mark on \([0,U_j]\).
A mark at most \(L_j\) guarantees acceptance. Call any larger mark
optional. Generate proposals through the first guarantee and query
their set of distinct indices \(\mathcal S\) in one batch. Return the
index \(Y\) of the first proposal whose mark is at most its true weight.
The sequence ends almost surely since each step has guarantee
probability \(L(N)/U_\Sigma>0\). A step accepts \(i\) with probability
\(w_i/U_\Sigma\) and accepts some index with probability \(w(N)/U_\Sigma\), so
\(\Pr_w(Y=i)=w_i/w(N)\). A proposal in \(H\) before any guarantee in
\(H^c\) gives
\[
 \Pr(\mathcal S\cap H\ne\varnothing)
 =\frac{U(H)}{U(H)+L(H^c)}=q_H .
\]

Write \(h_i(S)=\Pr_w(\mathcal S=S,Y=i)\). The set probabilities
depend only on the box, and each \(h_i(S)\) depends on the completion
only through \(w_S\). To see both properties explicitly, fix
\(A\subseteq N\) and put \(V=U(N\setminus A)\). A guarantee in \(A\)
must precede any proposal outside \(A\) for the batch to lie in \(A\).
Hence
\[
 P(A)=\Pr(\mathcal S\subseteq A)=\frac{L(A)}{V+L(A)} .
\]
For \(i\in A\), consider the first proposal that either leaves \(A\)
or is accepted in \(A\). A guarantee at \(i\) completes the event
\(\{\mathcal S\subseteq A,Y=i\}\). An optional acceptance at \(i\)
fixes the winner but still requires the fresh suffix to stay in \(A\)
through its first guarantee. Thus
\[
 F_i(A)=\Pr_w(\mathcal S\subseteq A,Y=i)
 =\frac{L_i+(w_i-L_i)P(A)}{V+w(A)} .
\]
Set \(F_i(A)=0\) for \(i\notin A\). Inclusion-exclusion gives
\[
 h_i(S)=\sum_{A\subseteq S}(-1)^{|S|-|A|}F_i(A).
\]
The same inversion applied to \(P\) gives \(\Pr(\mathcal S=S)\).

\paragraph{Available mass at each output.}
Define
\[
 z_j=\frac{w_j-L_j}{U_j-L_j},\qquad
 \eta=\frac{\min_{j\in N}\min\{L_j,U_j-L_j\}}{U_\Sigma},\qquad
 \varepsilon=\frac{\eta^{n+1}}{2}>0 .
\]
For \(i\in S\) we claim that
\begin{equation}\label{eq:necessity-mass}
 h_i(S)\ \ge\ 2\varepsilon
 \left[z_i+\prod_{j\in S\setminus\{i\}}(1-z_j)\right].
\end{equation}
Fix an ordering of \(S\setminus\{i\}\) and consider two disjoint
events, each specifying the entire sequence through the first guarantee.
\begin{enumerate}
\item Propose \(i\) with an optional accepted mark, then each remaining
member once in the fixed order with any optional mark, then \(i\) with
a guaranteed mark. The probability is at least
\(\eta^{|S|+1}z_i\).
\item Propose each remaining member once in the fixed order with a
rejected mark, then \(i\) with a guaranteed mark. The probability is
at least \(\eta^{|S|}\prod_{j\in S\setminus\{i\}}(1-z_j)\).
\end{enumerate}
Both sequences yield exactly \(S\) and return \(i\). Their lengths
differ by one. Since \(0<\eta<1\) and \(|S|\le n\), adding their
probabilities proves~\eqref{eq:necessity-mass}, including for a singleton
with the empty product equal to one.

\paragraph{Perturbing the joint law.}
Let \(D_B=N\setminus B\), choose \(d\in D_B\), and order \(D_B\) and \(B\)
separately. Let \(b\) be the last element of \(B\). Introduce
independent bits \(Z_j\) with \(\Pr_w(Z_j=1)=z_j\). For \(T\subseteq B\),
scan \(D_B\) and then \(T\) in their respective orders. Let \(J(T)\)
be the first index with bit one, or \(d\) if no such index exists.
Write \(e_i\) for the \(i\)th coordinate vector and \(h(S)\) for
the vector of joint masses over output indices.

For each \(S=D_B\cup T\) add to \(h(S)\) the vector
\begin{equation}\label{eq:necessity-alternating}
 \varepsilon(-1)^{|T|+1}\mathbb E_w[e_{J(T)}].
\end{equation}
For \(S=N\) also add
\begin{equation}\label{eq:necessity-correction}
 \varepsilon\Pr_w(Z_{D_B}=\mathbf 0,\ Z_B=\mathbf 1)(e_d-e_b).
\end{equation}
All other sets retain their original masses. Denote the resulting
vectors by \(h'(S)\).

\paragraph{Preservation of the output law.}
Use common bits for all \(T\) when summing
\eqref{eq:necessity-alternating}. If a bit in \(D_B\) is one,
the choice is constant in \(T\) and the signs sum to zero.
If a bit in \(B\) is zero, toggling its membership in \(T\) pairs
equal choices with opposite signs. The remaining case has all bits
in \(D_B\) zero and all bits in \(B\) one. The empty set contributes
\(-e_d\) to the signed sum. Among nonempty sets whose first member
precedes \(b\), toggling \(b\) cancels the contributions. Only
\(\{b\}\) remains, contributing \(e_b\). Taking expectations shows
that~\eqref{eq:necessity-correction} cancels the total change in each
output probability. In particular \(\sum_S h'_i(S)=w_i/w(N)\).

\paragraph{Nonnegativity and implementation.}
For \(S=D_B\cup T\) and \(i\in S\), the event \(J(T)=i\) requires
either \(Z_i=1\) or all bits in \(S\) to be zero. Its probability
is at most the bracket in~\eqref{eq:necessity-mass}.
The only subtraction in~\eqref{eq:necessity-correction} is at \(b\),
of magnitude at most \(\varepsilon z_b\). Even if both changes
subtract from the same entry, their combined subtraction is at most
the right side of~\eqref{eq:necessity-mass}. Thus \(h'_i(S)\ge0\)
throughout the box, and \(h'_i(S)=0\) for \(i\notin S\).

Summing over \(i\) changes the mass of \(D_B\cup T\) by exactly
\(\varepsilon(-1)^{|T|+1}\), independently of \(w\). These changes
sum to zero. The sampler can therefore draw \(S\) with probability
\(\pi'(S)=\sum_i h'_i(S)\) using only the box. After querying \(S\),
it returns \(i\) with probability \(h'_i(S)/\pi'(S)\) for each set
of positive mass. The law of \(J(T)\) uses only the bits in \(S\),
and the extra correction applies only to \(N\). Thus all conditional
probabilities are computable from the queried weights.

\paragraph{Overlapping groups.}
If \(H\cap D_B\ne\varnothing\), every modified set touches \(H\),
so its touch probability is unchanged. For nonempty \(H\subseteq B\),
the change in touch probability is the negative of the change in
the probability of missing \(H\), namely
\[
 -\varepsilon\sum_{T\subseteq B\setminus H}(-1)^{|T|+1}
 =\begin{cases}
 \varepsilon & H=B,\\
 0 & H\subsetneq B .
 \end{cases}
\]
This isolates the coefficient \(c_B\).

\paragraph{Independent draws and optimality.}
Sample \(m\) independent sets from \(\pi'\), query their union in
one batch and draw each output independently conditional on its own
set and weights. For fixed \(w\), this gives the product target law.
Every group \(H\ne B\) still has touch probability \(g_m(q_H)\).
The increment for \(B\) is
\[
 \delta_B=g_m(q_B+\varepsilon)-g_m(q_B)
 =(1-q_B)^m-(1-q_B-\varepsilon)^m>0 .
\]
Here \(q_B<1\) since \(D_B\ne\varnothing\) and \(L(D_B)>0\), and
\(q_B+\varepsilon\le1\) by the validity of the perturbed law.
If \(c_B<0\), the change in expected cost is \(c_B\delta_B<0\)
on every completion relative to the one-batch sampler attaining
all \(g_m(q_H)\). This improves both its one-batch cost and its
worst-case cost. At \(w=L\) the sequential sampler attains the same
group probabilities \(g_m(q_H)\), so it also fails pointwise optimality.
This proves necessity. The coefficient \(c_N\) contributes a constant
because the union of queried indices is always nonempty.

In fact any increments \(v_B\ge0\) on nonempty proper groups with
\(\sum_B v_B/\delta_B\le1\) are jointly attainable. Choose the
modified \(m\)-draw sampler for \(B\) with probability \(v_B/\delta_B\)
and the reference sampler with the remaining probability. Every
component of the mixture has the same product output law.

\paragraph{A four-item counterexample.}
Let \(n=4\) and \(C(S)=\min\{|S|,3\}\). The marginal cost drops from
one to zero after the third distinct query, so \(C\) is monotone
and submodular. Inverting \(C(N)-C(N\setminus A)=
\sum_{\varnothing\ne H\subseteq A}c_H\) gives coefficients
\(0,1,-1,1\) on groups of sizes \(1,2,3,4\), respectively.
Choose any triple as \(B\). For one draw the changes in total
probability mass at batch sizes one through four are
\(\varepsilon(-1,3,-3,1)\). The expected number of distinct queries
is unchanged, while the expected capped cost falls by \(\varepsilon\).

%% file: appendices/b-lower-bounds.tex
\section{Lower bounds for arbitrary exact samplers}\label{sec:lower}

We prove the lower bound of Theorem~\ref{thm:rounds} with unit costs.
The construction uses slightly more weight scales than rounds. On an
expensive execution, several adjacent scales must then be crossed together.
Counting all such pairs gives the full dependence on $r$.

\paragraph{How many scales to use.}
Write $a=(\log n)/r$ and $A=n^{1/r}$. For $a<3$ the ratio is at least
one and $f_r(n)\le e^3$, so assume $a\ge3$. Set
\begin{equation}\label{eq:scales}
 s=r+\lfloor r/a\rfloor,\; q=n^{1/s},\;
 \theta_j=q^j/8\quad(0\le j\le s).
\end{equation}
We have $s\le4r/3$ and $\log q=ar/s\ge a-1$, so $q\ge A/e>3$.
The extra scales cost at most a factor $e$ in spacing.

Run any exact sampler on $L$. Let $Q_t$ be the indices read through
round $t$ and $x_t=|Q_t|$, starting at $x_0=0$ and padding with empty
batches after termination. Suppose $\E x_r\ge n/2$. Since $x_r\le n$,
the event $x_r\ge n/4$ has probability at least $1/3$. On this event
all $s+1$ thresholds are reached. Their first crossing rounds form a
nondecreasing list with at most $r$ distinct entries. At least $s+1-r$
adjacent pairs have equal entries. Averaging over tapes, there is a fixed
$j\in\{1,\ldots,s\}$ for which
\begin{equation}\label{eq:joint-crossing}
 \begin{aligned}
 &\Pr\{\exists t:\ x_{t-1}<\theta_{j-1},\ x_t\ge\theta_j\}\\
 &\qquad\ge \frac{s+1-r}{3s}
 \ge \frac{1}{4\min\{r,a\}} .
 \end{aligned}
\end{equation}
The last step uses $1+\lfloor r/a\rfloor\ge\max\{1,r/a\}$.
The gain from counting several crossings matters when $r>a$.

\paragraph{A finite box for multiple draws.}
For $m\ge2$, partition $N$ into blocks $B_0,\ldots,B_s$ of sizes $b_k$.
Use $b_k=\lceil q^k/2\rceil$ for $k<s$ and put the remaining indices in
$B_s$. Then $q^k/2\le b_k\le q^k$ for every $k$, since
$\sum_{k<s}q^k=(n-1)/(q-1)\le n/2$. Set
\[
 u_k=(mq)^{s-k},\qquad \rho=2n m^{s-1}.
\]
For $i\in B_k$ take $U_i=u_k$ and $L_i=u_k/\rho$.
Thus $U(N)/L(N)=\rho$, and every coordinate has this same ratio.
The upper mass satisfies
\[
 U(N)\le (mq)^s\sum_{k=0}^s m^{-k}\le 2nm^s,
 \qquad L(N)\le m .
\]
Since $u_s=1$, we have $p_{\{i\}}(L)\ge1/(m+1)$ for every $i$.
Lemma~\ref{lem:groups} gives inclusion probability at least
$1-(1+1/m)^{-m}\ge1/2$, as required for \eqref{eq:joint-crossing}.

Let $w^{(h)}$ equal $L$ except at one index $h\in B_k$, raised to $u_k$.
The first $k+1$ blocks together cost at most $\sum_{\ell\le k}b_\ell$.
For later blocks the denominator in $p_{\{i\}}(w^{(h)})$ includes $u_k$.
Using $g_m(p)\le mp$ gives
\begin{equation}\label{eq:opt-h}
 \begin{aligned}
 \OPT(w^{(h)})
 &\le \sum_{\ell\le k}b_\ell
       +m\sum_{\ell>k}b_\ell\,u_\ell/u_k\\
 &\le q^k\left(\frac{q}{q-1}+\frac{m}{m-1}\right)
 \le 4q^k .
 \end{aligned}
\end{equation}
In particular $b_0=1$ gives $c_0\le1+m/(m-1)\le3$ by taking $k=0$
and using monotonicity. Thus $n/6\le R\le n$.

\paragraph{Hiding the high weight.}
For the fixed pair in \eqref{eq:joint-crossing}, draw $h$ uniformly
from $B_{j-1}$ independently of the tape. On any tape with that crossing,
fewer than $q^{j-1}/8$ indices have been read before round $t$.
The conditional probability of missing $h$ is at least $3/4$.
In this case, running on $w^{(h)}$ with the same tape gives identical
answers before batch $t$. The whole batch is chosen before any of its
answers arrive, so the query count reaches at least $q^j/8$.
By \eqref{eq:opt-h}, every possible hidden index has optimum at most
$4q^{j-1}$. Some fixed completion therefore has ratio at least
\[
 \frac{1}{4\min\{r,a\}}\cdot\frac34\cdot\frac{q^j/8}{4q^{j-1}}
 =\Omega(f_r(n)).
\]
The required weight range $2nm^{s-1}$ is polynomial in $n$ whenever
$m^r$ is polynomial in $n$. For $m=1$, Appendix~\ref{app:finite}
proves the same bound on $[1,n]^n$ by hiding a set of high weights.

For any endpoint cap $D\ge2$, take $n=\lfloor D\rfloor$. Unit costs
give $R\le n$, and $f_r(n)\ge f_r(D)/2$ since $f_r(x)/x$ is
nonincreasing. For $1\le D<2$ a ratio of one suffices. This completes
Theorem~\ref{thm:rounds}.

\paragraph{Proof of Corollary~\ref{cor:fixed}.}
The deterministic budgets in Section~\ref{sec:rounds} give an
$O(R^{1/r})$ bound for all $r$. Round down the intermediate budgets,
skip repeated counts, and use $n$ as the last count. Reaching $M$
permits a shorter terminating batch.

For the lower bound take $s=r$, so $q=A$. We may again assume $a\ge3$.
Among $r+1$ thresholds, one fixed adjacent pair is first crossed together
by the predetermined counts on every tape reaching $n/4$. Even a shortened
terminating batch on such a tape reaches $\theta_r=n/8$. The probability
in \eqref{eq:joint-crossing} for this pair is therefore at least $1/3$.
The hidden index argument for $m\ge2$ and the hidden set argument in
Appendix~\ref{app:finite} for $m=1$ now give $\Omega(A)$. Taking
$n=\lfloor D\rfloor$ for $D\ge2$ gives the claim. The restriction permits adaptive item identities and early termination; choosing counts from the realized proposal stream falls outside it.

\subsection{A simultaneous guarantee without the cost structure}
One schedule controls every group without knowing the charges. Apply the budgets to the number of proposals including repeats, with endpoints $m$ and $m\rho$ for $\rho=U(N)/L(N)$. Round intermediate budgets down. The lengths have expectations $\E K=mU(N)/w(N)$ and $\E M=m\rho$ by independent Bernoulli trials. Given $\mathcal F_K$ and $b$ guarantees through $K$, $\E[M\mid\mathcal F_K]=K+(m-b)\rho$. The argument of \eqref{eq:decomp} now gives a processed length $T$ with $\E T=O(f_r(\rho))\E K$. For each stage process the lesser of its cumulative length target and $M$, stopping at the stage's end if $m$ acceptances have occurred. Thus $\{T\ge t\}$ depends only on the shift and proposals before $t$. The expected number of processed proposals in $B$ is $U(B)\E T/U(N)$. With $x=U(B)/w(N)$ this bounds the touch probability by $\min(1,O(f_r(\rho))mx)$. The optimum is at least $1-(1+x)^{-m}\ge mx/(1+mx)$, proving the simultaneous factor $O(f_r(\rho))$.

%% file: appendices/c-finite-ranges.tex
\section{Finite weight ranges}\label{app:finite}

We count distinct queries at unit cost. For one draw and a fixed number
of indices \(n\ge2\), imposing \(U(N)/L(N)\le\rho\) gives
\[
  \sup_{\substack{0<L\le U\\ U(N)/L(N)\le \rho}}
  \inf_{\mathcal A}
  \sup_{w\in[L,U]}
  \frac{\mathbb E C(S_{\mathcal A}(w))}{\mathrm{OPT}_1(w)}
  =\Theta\bigl(f_r(D)\bigr),
  \qquad D=\min\{n,\rho\}.
\]
The infimum is over samplers exact on the box using at most \(r\)
rounds. The constants are universal. The rate also holds under the
coordinatewise constraint \(U_i/L_i\le\rho\) for every \(i\).

For the upper bound, \(c_0=\mathrm{OPT}_1(U)=1\), and
\[
 c_1=\sum_{i\in N}\frac{U_i}{U_i+L(N\setminus\{i\})}
 \le \min\left\{n,\frac{U(N)}{L(N)}\right\}.
\]
Thus \(R=c_1/c_0\le D\) and Theorem~\ref{thm:rounds} applies.
The function \(f_r(x)\) is nondecreasing and \(f_r(x)/x\) is
nonincreasing. Indeed, for \(t=(\log x)/r\) the three pieces of
\(f_r\) are \(e^t\), \(e^t/t\), and \(e^t/r\), with transitions
at \(1\) and \(r\). Also \(x^{1/r-1}\) is nonincreasing while the
denominator of \(f_r\) is nondecreasing.

\subsection{A single draw on the homogeneous box}

Take \([1,n]^n\). For a nonempty set \(J\) of \(h\) indices, let
\(w^J\) be \(n\) on \(J\) and one elsewhere. For each \(i\), the
denominator \(U_i+w^J(N\setminus\{i\})\) is at least \(hn\), since
\(U_i\) covers the high weight at \(i\) if \(i\in J\). Hence
\begin{equation}\label{eq:finite-sparse}
 \mathrm{OPT}_1(w^J)\le n/h .
\end{equation}

Fix a sampler and expose its tape on the all-one input. Let \(Q_t\)
contain the indices read through round \(t\) and \(x_t=|Q_t|\), starting
at \(x_0=0\) and padding with empty batches after termination. The
singleton bounds give \(\mathbb E x_r\ge n^2/(2n-1)\ge n/2\).
Thus \(x_r\ge n/4\) with probability at least \(1/3\).

Set \(a=(\log n)/r\), \(A=n^{1/r}\). The lower bound is trivial for
\(a<3\). Otherwise take \(s=r+\lfloor r/a\rfloor\) and \(q=n^{1/s}\),
so \(s\le4r/3\) and \(q\ge A/e\). On every tape reaching \(n/4\),
all \(s+1\) thresholds \(q^j/8\), \(0\le j\le s\), are reached in
at most \(r\) rounds. Their nondecreasing first crossing times include
at least \(s+1-r\) equal adjacent pairs. Some fixed \(j\in\{1,\ldots,s\}\)
therefore satisfies
\[
 \alpha_j=\Pr\{\exists t:\ x_{t-1}<q^{j-1}/8,\ x_t\ge q^j/8\}
 \ge\frac{s+1-r}{3s}\ge\frac{1}{4\min\{r,a\}} .
\]

Independently of the tape, draw \(J\) uniformly among all subsets of size
\(h=\lfloor n/q^{j-1}\rfloor\). On a tape with this joint crossing,
\[
 \mathbb E_J |Q_{t-1}\cap J|
 =\frac{x_{t-1}h}{n}<\frac18 .
\]
With conditional probability at least \(7/8\), no earlier query encounters
\(J\). On \(w^J\) the same tape then produces the same observations
through round \(t-1\) and the same choice of the entire next batch.
The cost reaches \(q^j/8\), while \eqref{eq:finite-sparse} gives
\(\mathrm{OPT}_1(w^J)\le2q^{j-1}\) because
\(h\ge n/(2q^{j-1})\). Averaging over sets yields
\begin{equation}\label{eq:finite-mixture}
 \max_{J:\,|J|=h}
 \frac{\mathbb E C(S_{\mathcal A}(w^J))}{\mathrm{OPT}_1(w^J)}
 \ge\alpha_j\cdot\frac78\cdot\frac{q^j/8}{2q^{j-1}}
 =\Omega(f_r(n)).
\end{equation}
For predetermined counts, set \(s=r\). The fixed list forces one
particular pair to cross together on every tape reaching \(n/4\).
For that pair \(\alpha_j\ge1/3\) and \(q=A\), giving
\(\Omega(n^{1/r})\) as used in Corollary~\ref{cor:fixed}.

\subsection{Embedding the hard box under a range cap}

For \(D\ge2\), choose \(k=\lfloor D\rfloor\) active indices with
intervals \([1,k]\). If \(k<n\), give the other indices equal known
positive weights summing to \(1/2\). Denote their total by \(\delta\),
with \(\delta=0\) when \(k=n\). Every coordinate ratio is at most \(k\)
and
\[
 \frac{U(N)}{L(N)}=\frac{k^2+\delta}{k+\delta}\le k\le\rho .
\]
At the lower endpoint, each active index must be read with probability
at least \(k/(2k-1+\delta)\ge1/2\). Count only active indices in
\(Q_t\) and \(x_t\). Then \(\mathbb E x_r\ge k/2\) and \(x_r\le k\).
All inactive answers are identical across completions. Consequently
the crossing argument applies with \(k\) in place of \(n\) and a
uniform hidden set among the active indices. Total cost dominates
the active count.

The inactive mass can only reduce each active inclusion probability in
the sequential optimum. The inactive probabilities sum to
\(\delta/w(N)\le1\). The optimum on the homogeneous \(k\)-index box
is at least one, so the comparison cost increases by at most a factor
of two. This gives \(\Omega(f_r(k))=\Omega(f_r(D))\), using
\(k\ge D/2\) and monotonicity of \(f_r(x)/x\). For \(1\le D<2\),
\(f_r(D)\le2\) and the ratio is at least one.

\subsection{Many independent draws can remove the two-round penalty}

For \(m\) independent outputs sharing the queried weights, the sequential
inclusion probability of index \(i\) is \(g_m(p_{\{i\}}(w))\).
Fix \(\tau>0\). In the first batch, read the set
\[
 Q=\{i\in N:mU_i\ge\tau U(N)\}.
\]
Every \(i\in Q\) has \(p_{\{i\}}(w)\ge U_i/U(N)\), so its sequential
inclusion probability is at least \(1-e^{-\tau}\). Let
\(V=w(Q)+L(N\setminus Q)\) be the updated total lower weight. Then
\[
 w(N)\le V+\sum_{i\notin Q}U_i
 \le V+\frac{n\tau}{m}U(N)
 \le V\left(1+\frac{n\tau\rho}{m}\right).
\]
In the second batch use fresh randomness for the exact one-batch
sampler with intervals on \(Q\) collapsed to their observed weights.
Reuse all first-batch answers. For \(i\notin Q\), the ratio of the
one-draw inclusion probability in this batch to the sequential one is
\[
 \frac{U_i+w(N)-w_i}{U_i+V-L_i}
 \le\frac{w(N)}{V},
\]
since \(U_i-w_i\le U_i-L_i\) and \(V\le w(N)\). Concavity of \(g_m\)
and \(g_m(0)=0\) preserve the bound for \(m\) draws. Summing over the
two disjoint sets of indices gives
\[
 \frac{\mathbb E C}{\mathrm{OPT}_m(w)}
 \le \max\left\{\frac{1}{1-e^{-\tau}},\
                    1+\frac{n\tau\rho}{m}\right\}.
\]
Taking \(\rho=n\), \(m=n^3\), and \(\tau=\log n\) bounds the worst
two-round ratio by \(1+O(\log n/n)\). For one draw the same class has
worst-case ratio \(\Theta(\sqrt n)\). Thus the one-draw lower bound
under a finite range constraint cannot hold uniformly in \(m\).

%% file: appendices/d-scalar-game.tex
\section{The exact price of rounds under a cost range bound}\label{app:scalar}

Suppose the cost of every nonempty acquisition set lies in $[1,D]$.
For nonnegative group charges this amounts, after scaling, to
$C(N)/\min_i C(\{i\})\le D$. This restriction is stronger than the
bound $R\le D$ on two expectations in Theorem~\ref{thm:rounds}.
Here we can determine the minimax ratio exactly.

For a closed set $E\subseteq[1,D]$ containing both endpoints, let
$\gamma_r(E)$ be the infimum, over randomized increasing sequences of at
most $r$ bids in $E$ ending at $D$, of $\sup_{x\in E}\E Z_x/x$.
Here $Z_x$ is the first bid at least $x$, and the entire charge is $Z_x$.
For independent uniform random variables $V_i$ on $[0,1]$, put
\[
 T_s=\min\{k\ge0:V_1+\cdots+V_k>s\},\qquad
 F_c(s)=\E[c^{-T_s}]\quad(c\ge1).
\]

\begin{theorem}[Exact cost range bound]\label{thm:scalar}
For every $m,r\ge1$, the minimax ratio in Theorem~\ref{thm:rounds}
with the supremum taken over all index sizes and all boxes with
nonnegative group charges satisfying $1\le C(S)\le D$ for $S\ne\varnothing$
is $\gamma_r([1,D])$, the unique $c\ge1$ satisfying
\begin{equation}\label{eq:scalar-root}
 D F_c(r-1)=1.
\end{equation}
For fixed prices $1=x_1<\cdots<x_n=D$ and $C(S)=\max_{i\in S}x_i$
on nonempty sets, the supremum over boxes is exactly
$\gamma_r(\{x_1,\ldots,x_n\})$.
\end{theorem}

\paragraph{From bids to batches and back.}
Suppose $E$ contains all nonempty set costs. Draw the bids independently
of the marked proposals in Lemma~\ref{lem:groups}. For each bid acquire
the longest prefix through $M$ within that budget, reusing all prior
reads. The first bid to cover $H=C(S_K)$ suffices to return the first
$m$ acceptances. The cost is at most $Z_H$, and $\E H=\OPT(w)$.
Conditioning on $H$ proves the upper bound for either choice of $E$.

For the finite lower bound set $x_0=0$ and charge $x_j-x_{j-1}$ for
touching $\{j,\ldots,n\}$. These charges give the stated maximum cost.
Take $U_i=\varepsilon^{i-1}$ and $L_i=\varepsilon^{2n}$, where
$0<\varepsilon<1$. Let $w^{(k)}$ agree with $L$ except at $k$, where
its weight is $U_k$. As $\varepsilon\downarrow0$, the group bounds
for suffixes on $w^{(k)}$ tend to one for $j\le k$ and zero for $j>k$.
Thus $\OPT(w^{(k)})\to x_k$.

On $L$, the singleton bounds and a union bound force every exact
sampler to acquire all indices with probability $1-o(1)$, uniformly
over samplers. Condition on this event and record the successive strict
increases of the cumulative cost. These form a bid sequence ending at
$D$. On the same tape the run on $w^{(k)}$ chooses exactly the same
batches through the first bid at least $x_k$, since all earlier indices
are less than $k$. Its cost is therefore at least $Z_{x_k}$ on this event.
Some fixed $k$ has conditional mean bid at least $\gamma_r(E)x_k$.
Letting $\varepsilon$ tend to zero proves the finite claim.

Now take grids of $[1,D]$ with maximum spacing $\eta\downarrow0$.
For any threshold $x$, let $y\in[x,x+\eta]$ be the next grid point
at or above $x$. A grid strategy has $Z_x=Z_y$.
Consequently the continuous ratio is at most $1+\eta$ times the grid
ratio. This proves the sampling lower bound for the full interval.

\paragraph{Exact bidding on the interval.}
We use the expected counting measure of the bids and a single uniform
shift, as in the stopping-bid bounds of
\citep[Eq.~(12)]{degryse} and \citep[Eq.~(18)]{biddingprofile}.
Pad each sequence to length $r$ with copies of $D$. Let $\mu$ be its
expected counting measure and let $b$ be a nondecreasing quantile
function on $[0,r)$ carrying Lebesgue measure to $\mu$. In particular
$b=D$ on $(r-1,r)$. For $\tau=\mu([1,x))$ and $y\ge x$,
\[
 \Pr(Z_x>y)\ \ge\ (1-\mu([x,y]))_+
 =\Pr\{b(\tau+V_1)>y\}.
\]
The inequality counts bids in $[x,y]$. Equality holds for the strategy
$b(i+V_1)$, $0\le i<r$, since the shifted integer grid hits any interval
of length $z$ with probability $\min(1,z)$. Duplicate bids can be dropped.

If the ratio is at most $c$, taking $x=1$ gives
$\int_0^1 b(u)\,du\le c$. For $0\le t<r-1$, every $x>b(t)$ has
$\tau\ge t$. Taking $x\downarrow b(t)$ gives
\[
 c b(t)\ge\int_t^{t+1} b(u)\,du,
\]
which also holds trivially if $b(t)=D$.
Iterate this inequality from $t$ by adding independent uniform
increments until passing $r-1$. Keeping the nonnegative contribution
of paths that have crossed by step $k$ and letting $k\to\infty$ gives
$b(t)\ge D F_c(r-1-t)$. Since $F_c(s)=1$ for $s<0$ and
\[
 c F_c(s)=\int_{s-1}^{s} F_c(v)\,dv\quad(s\ge0),
\]
the first-bid bound implies $D F_c(r-1)\le1$.
The left side decreases continuously from $D$ to zero as $c$ increases
from one to infinity.

At the root of \eqref{eq:scalar-root}, set $b(t)=D F_c(r-1-t)$ on
$[0,r)$. This function starts at one, is nondecreasing and continuous
on $[0,r-1]$, and equals $D$ on $(r-1,r)$. For each $x$ the length
$\tau$ of $\{t:b(t)<x\}$ satisfies $\tau\le r-1$ and $b(\tau)\le x$.
Thus the shifted strategy has $\E Z_x=\int_\tau^{\tau+1}b(u)\,du
=c b(\tau)\le cx$, completing the proof.

\begin{remark}[Relation to the endpoint-ratio minimax value]\label{rem:sandwich}
Let $M_r(D)$ denote the minimax ratio of Theorem~\ref{thm:rounds} over instances with $R = c_1/c_0 \le D$, and put $\gamma = \gamma_r([1, D])$. Then
\[
 \gamma \le M_r(D) \le 1 + 2\gamma.
\]
Indeed, every instance with $1 \le C(S) \le D$ for all nonempty $S$ satisfies $c_0 \ge 1$ and $c_1 \le D$, hence $R \le D$, yielding $\gamma \le M_r(D)$. Conversely, given any instance with $R \le D$ and any randomized bid sequence $1 \le Z_1 \le \cdots \le Z_r = D$ satisfying $\sup_{x \in [1, D]} \E[Z_x]/x \le \gamma + \varepsilon$, truncate bids to $[1, R]$ by setting $\widetilde{Z}_j = \min(Z_j, R)$ ($1 \le j \le r$), so $\widetilde{Z}_x = \min(Z_x, R) \le Z_x$ for every $x \in [1, R]$. Run the prefix schedule of Section~\ref{sec:rounds} with budgets $\tau_j = c_0 \widetilde{Z}_j$ ($1 \le j < r$) independent of the proposal stream, acquiring the remainder of $S_M$ in round $r$ if $H = C(S_K) > \tau_{r-1}$. Put $t = \min(c_1, \max(c_0, H)) \in [c_0, c_1]$ and $x = t/c_0 \in [1, R]$. Because $\tau_1 \ge c_0$, whenever $H \le \tau_{r-1} \le c_1$ we have $t = \max(c_0, H)$ and $H \le \tau_j \iff x \le \widetilde{Z}_j$, so the realized cost satisfies $Q \le c_0 \widetilde{Z}_x$. Whenever $H > \tau_{r-1}$, either $H \le c_1$ (giving $x > \widetilde{Z}_{r-1}$ and thus $c_0 \widetilde{Z}_x = c_0 R = c_1$) or $H > c_1$ (giving $x = R$ and again $c_0 \widetilde{Z}_x = c_1$); Lemma~\ref{lem:tail} then gives $\E[Q \mid \mathcal{F}_K, \tau] \le H + c_1 = H + c_0 \widetilde{Z}_x$. Averaging over the bids yields
\[
 \E[Q \mid \mathcal{F}_K]
 \le H + (\gamma + \varepsilon) t
 \le H + (\gamma + \varepsilon)\max(c_0, H)
 \le H + (\gamma + \varepsilon)(c_0 + H).
\]
Since $c_0 \le \E H = \OPT(w)$, averaging over $\mathcal{F}_K$ and letting $\varepsilon \downarrow 0$ proves $M_r(D) \le 1 + 2\gamma$.
\end{remark}

\begin{remark}[Delay differential equation and $M/D/1$ waiting-time identity]\label{rem:dde-md1}
Differentiating the optimal integral equation $c b(t) = \int_t^{t+1} b(u)\,du$ almost everywhere on $(0, r-1)$ gives $c b'(t) = b(t+1) - b(t)$. Setting $s = 1/c$, $x = t - (r-1)$, and $G(x) = e^{sx} b(x + r - 1)/D$ transforms this relation into
\[
 G'(x) = s e^{-s} G(x + 1), \qquad 1 - r < x < 0,
\]
matching the interior delay differential equation of \citet[Sec.~3.2, Eq.~(3)]{biddingprofile}. Here, however, the finite-horizon boundary conditions are $G(x) = e^{sx}$ for $x \in (0, 1)$, $G(0^-) = s$ (a jump discontinuity at $0$ whenever $c > 1$), and $G(1 - r) = e^{s(1-r)}/D$, so the infinite-horizon plateau solution cannot be truncated to solve the $r$-bid problem.

For $c > 1$, put $\lambda = 1/c \in (0, 1)$ and let $J$ be an independent geometric random variable on $\{0, 1, 2, \dots\}$ with $\Pr(J \ge k) = \lambda^k$. For every $u \ge 0$,
\[
 F_c(u) = \E\bigl[\lambda^{T_u}\bigr] = \Pr(J \ge T_u) = \Pr\!\Biggl(\sum_{i=1}^J V_i > u\Biggr).
\]
Conditioning on $J = k$, applying the inclusion--exclusion distribution of $\sum_{i=1}^k V_i$, and summing the resulting geometric series gives
\[
 F_c(u) = 1 - (1 - \lambda) e^{\lambda u} \sum_{j=0}^{\lfloor u \rfloor} \frac{(-\lambda e^{-\lambda})^j (u - j)^j}{j!},
\]
taking the $j = 0$ term to be $1$. This is precisely the complementary stationary waiting-time distribution of an $M/D/1$ first-come-first-served queue with arrival rate $\lambda$ and unit service time \citep[Sec.~3.7, Eq.~(54)]{vanleeuwaarden}. Evaluating at $u = 1$ recovers the two-round equation $D[1 - (1 - 1/c)e^{1/c}] = 1$ (at $D = 1$, $c = 1$ directly).
\end{remark}

\paragraph{Finite recursion.}
For $E=\{x_1,\ldots,x_n\}$, set $d_n=0$. For $i=n-1,\ldots,1$ choose
the least $d_i\ge d_{i+1}$ satisfying
\[
 \sum_{k=i}^{n-1}(x_{k+1}-x_k)(1-d_i+d_{k+1})_+
 \le(c-1)x_i .
\]
Then $\gamma_r(E)$ is the least $c\ge1$ with $d_1\le r-1$.
Indeed, the actual expected bid counts on $[x_i,D)$ satisfy these
inequalities by summing the tail bounds at $y=x_k$. Backward induction
shows they dominate the $d_i$. Conversely, bid $x_i$ for $i<n$ if
$[d_{i+1},d_i)$ contains a point of $\mathbb Z+V_1$, in increasing price
order, and end at $D$. This uses at most $\lceil d_1\rceil+1$ bids
and attains each displayed tail bound simultaneously. The finite game
attains its optimum by compactness of the simplex of mixed strategies.

\paragraph{Leading constants.}
For fixed $r$ and $D\to\infty$,
$\gamma_r([1,D])\sim(D/r!)^{1/r}$, since $T_{r-1}\ge r$ and
$\Pr(T_{r-1}=r)=1/r!$ by the volume of the unit simplex.
The same equivalent holds for $\gamma_r([n])$ with $D=n$.
Rounding continuous bids down gives the integer upper bound.
Adding one to each integer bid gives a strategy on $[1,n+1]$ whose
expected payment at $x$ is at most
$\gamma_r([n])\max(1,\lceil x-1\rceil)+1\le(\gamma_r([n])+1)x$.

For $r\to\infty$ write $a=(\log D)/r$ and $c=\gamma_r([1,D])$.
If $a=o(r)$, then $c\sim(e^a-1)/a$, with value one at $a=0$.
Indeed choose $\lambda\ge0$ with $\E e^{\lambda V_1}=c$.
The martingale $\exp(\lambda\sum_{i=1}^k V_i)/c^k$ stopped at
$T_{r-1}$ is bounded by $e^{\lambda r}$, so
$e^{-\lambda r}\le F_c(r-1)\le e^{-\lambda(r-1)}$.
Hence $a\le\lambda\le ra/(r-1)=a+o(1)$.

If $a/r\to\alpha\in(0,\infty]$, the leading constant instead satisfies
\[
 \frac{rc}{e^a}\ \longrightarrow\
 e\max_{j=0,1,\ldots}(j+1)e^{-\alpha j},
\]
where only $j=0$ contributes at $\alpha=\infty$.
To see this, test $z=K e^a/r$ for any fixed $K>0$. Summing the
distribution function of $T_{r-1}$ gives
\[
 D F_z(r-1)=(1-z^{-1})\sum_{j\ge0}
 D z^{-r-j}\Pr\left\{\sum_{i=1}^{r+j}(1-V_i)<j+1\right\}.
\]
The probability is at most $(j+1)^{r+j}/(r+j)!$ by simplex volume.
For fixed $j$ the relative volume excluded by the unit cube is at most
$(r+j)(j/(j+1))^{r+j}=o(1)$. Stirling's formula thus gives the limit
$e(j+1)e^{-\alpha j}/K$ for the $r$th root of each fixed summand.
For $j\le r$ these roots are bounded by
$\max(1,e/K)^2(j+1)^2 e^{-aj/r}$, uniformly small for large $j$.
The remaining sum is $O(Dz^{-2r})$ with vanishing $r$th root.
Taking the largest of the first $r+1$ terms changes their sum by a
factor at most $r+1$. The limiting $r$th root is therefore the displayed
maximum times $e/K$. Comparing it with one proves the limit by
monotonicity in $z$.

%% file: appendices/e-many-draws.tex
\section{Two batches with at least as many draws as items}\label{app:dense}

\begin{theorem}[Two batches with a range constraint]\label{thm:dense}
Fix $m\ge n$ and $\rho\ge1$. Let $x=\rho/m$. Among $n$-item boxes with unit costs and $U(N)/L(N)\le\rho$, the worst optimal two-batch ratio is
\[
 \Theta\!\left(\min\!\left\{\sqrt n,\,
 \max\left\{1,\min\{(nx)^{1/4},n^{1/3}\},\sqrt x\right\}\right\}\right).
\]
The result also holds when the range constraint is imposed on each coordinate.
\end{theorem}

\subsection{Upper bound}
Normalize $U(N)=1$, write $W=w(N)$ and let $k(z)=\sum_i\min\{1,mU_i/z\}$. Then $k(W)/2\le\OPT(w)\le k(W)$ by the singleton formula. The lower bound follows by using $p_{\{i\}}\ge U_i/(W+U_i)$ and $g_m(p)\ge mp/(1+(m-1)p)$, the latter by Bernoulli's inequality.

Let $B$ be the maximum inside the formula. Theorem~\ref{thm:rounds} already gives $O(\sqrt n)$. If $B>\sqrt n$, use that schedule. Otherwise, query each item independently with probability $\pi_i=\min(1,BmU_i)$. If $B\ge n^{1/3}$, raise these probabilities to at least $1/B$ on the $\min(n,\lceil B^2\rceil)$ largest $U_i$. This costs at most $Bk(1)+2B$ in expectation. For the second batch, replace the intervals of the acquired items by their true weights and use the exact one-batch procedure with fresh randomness. Write $V$ for the updated sum of lower bounds. For an unread item the ratio of its one-draw touch bound to the original sequential one is
\[
 \frac{U_i+W-w_i}{U_i+V-L_i}\le W/V .
\]
Concavity of $g_m$ preserves the bound for $m$ draws. Thus it suffices to bound $\E[W/V]$. If $W\le B/\rho$, this is immediate. If $k=k(W)\ge n/(4B)$, the cost of reading everything already gives a ratio at most $8B$.

In the remaining case the items with $mU_i<W$ have total true weight at most $kW/m\le W/4$. Among the at most $k$ other items, those with $w_i\ge W/(4k)$ therefore carry at least $W/2$. Call this set $G$. If $B<n^{1/3}$, then $B^4\ge n\rho/m$ and each $i\in G$ satisfies
$B^2m w_i\ge B^4m/(n\rho)\ge1$.
Otherwise $k\le B^2$ and $G$ lies among the items with the probability floor. In either case for an item in $G$ with $\pi_i<1$,
\[
 \pi_i(1-e^{-B^2m w_i})\ge (1-e^{-1})Bm w_i.
\]
For $B^2m w_i\ge1$ use $\pi_i\ge Bm w_i$. For smaller arguments use the floor and concavity. A certain read contributes a factor $e^{-B^2mw_i}$ to the Laplace transform. Independence now gives $\E e^{-B^2mV}\le e^{-BmW/4}$. Hence $\Pr(V<W/(8B))\le e^{-BmW/8}$ and
\[
 \E[W/V]\le8B+\rho W e^{-BmW/8}\le8B+8x/(eB)=O(B).
\]

\subsection{Lower bound}
We prove Theorem~\ref{thm:dense} using boxes in which every coordinate ratio is at most $\rho$. These boxes also satisfy $U(N)/L(N)\le\rho$. We can assume that the factor to be proved is at least $8$, since a ratio of one suffices otherwise.

\paragraph{A common counting argument.}
Use a distinguished item with interval $[1/\rho,1]$, a set $G$ of intermediate items with upper weight $u$ and lower weight $u/\rho$, and at least $3n/4$ remaining items, called the tail, of fixed weight $1/(m\rho)$. The fixed weight does not supply the payload. Write $w^H$ for the completion in which precisely $H\subseteq G$ is high and the distinguished item is low. Use $Q_1,Q_2$ for the cumulative sets through each batch, allowing empty batches.

Consider any given input $v$. Suppose the first answers on $v$ agree with those on some $w^H$ with $H\subseteq Q_1$ and $w^H(N)\le6/\rho$. Although this comparison input may depend on the first batch, we claim
\begin{equation}\label{eq:rare-tape}
 \Pr_v\{\text{such an }H\text{ exists and }|Q_2|\le n/100\}\le e^{-n/50}.
\end{equation}
Indeed, pad the read set to a set $Q$ of size $d=\lfloor n/100\rfloor$. For fixed $Q$ and $H\subseteq Q\cap G$ with the required mass bound, any tape witnessing the event with this pair makes the same two query decisions on $w^H$. Consequently all outputs on $w^H$ belong to $Q$, whether or not they coincide with those on $v$. At least $n/2$ tail items lie outside $Q$. By independence of the outputs on this fixed comparison input,
\[
 \Pr_{w^H}\{\text{all outputs in }Q\}\le(1-n/(12m))^m\le e^{-n/12}.
\]
Taking a union over the pairs costs at most $\binom nd 2^d\le(200e)^{n/100}$ and $\log(200e)/100-1/12<-1/50$. This proves \eqref{eq:rare-tape}. The exponential bound is what permits the comparison input to depend on the observed subset.

\paragraph{A dispersed block.}
Set $A=\min\{(n\rho/m)^{1/4},n^{1/3}\}$, $k=|G|=\lceil n/A\rceil$, and $u=A/(\rho k)$. Then $\rho\ge m A^4/n\ge A^4$. At the all-upper input,
\[
 \OPT(U)\le1+mku+n/\rho\le 3n/A^3,
\]
using $n\ge A^3$. The first-batch distribution is independent of the input. If $\E|Q_1|>n/A^2$, the required $\Omega(A)$ ratio follows already at $U$.

Otherwise, on $v=w^G$, with probability at least $1/2$ we have $|Q_1|\le 2n/A^2$. Let $H=Q_1\cap G$. Then $w^H$ agrees with all first answers and
\[
 w^H(N)\le 1/\rho + |H|u + ku/\rho + n/(m\rho)
 \le (1+2+A/\rho+1)/\rho\le6/\rho .
\]
Equation~\eqref{eq:rare-tape} forces an expected $\Omega(n)$ reads on $v$. Yet $v(N)\ge A/\rho$ and each tail item has sequential touch probability at most $1/A$. Hence $\OPT(v)\le1+k+n/A=O(n/A)$.

\paragraph{A single hidden item.}
Set $A=\min\{\sqrt{\rho/m},\sqrt n\}$, $k=|G|=\lceil A\rceil$ and $u=A/\rho$. Again the tail has at least $3n/4$ items. Here $\rho\ge m A^2$, so $\OPT(U)\le1+mku+n/\rho\le4$. If $\E|Q_1|>A/4$ this gives the bound. Otherwise some fixed $h\in G$ is missed in batch one with probability at least $3/4$. On $v=w^{\{h\}}$ all such tapes admit $H=\varnothing$ since $w^\varnothing(N)\le(1+kA/\rho+n/m)/\rho\le6/\rho$. The same argument gives an expected $\Omega(n)$ reads versus $\OPT(v)\le1+k+n/A=O(n/A)$. Taking the larger of the two lower bounds completes the proof.

%% file: appendices/f-few-draws.tex
\section{Two batches with fewer draws}\label{app:sparse}

Let \(D_2(n,m,\rho)\) be the supremum over \(n\)-item boxes with
\(U(N)/L(N)\le\rho\) of the best worst-case ratio to \(\mathrm{OPT}_m(w)\)
using at most two batches and unit costs. Write \(\ell=1+\log\rho\).

\begin{theorem}\label{thm:sparse}
Uniformly for \(1\le m\le n\) and \(1\le\rho\le n\),
\[
 D_2(n,m,\rho)=\Theta\!\left(
 \min\left\{\sqrt{\frac{\rho}{\min(m,\ell)}},
 \max\left\{\frac{n}{m},\left(\frac{n\rho}{m}\right)^{1/4}\right\}\right\}
 \right).
\]
The same bound holds under the coordinatewise restriction
\(U_i/L_i\le\rho\). For sufficiently large \(\rho\), the successive
rates are
\[
 \begin{cases}
 \sqrt{\rho/\min(m,\ell)} & 1\le m\le n\sqrt{\ell/\rho},\\
 n/m & n\sqrt{\ell/\rho}\le m\le n/\rho^{1/3},\\
 (n\rho/m)^{1/4} & n/\rho^{1/3}\le m\le n .
 \end{cases}
\]
\end{theorem}

We prove the two upper bounds under the aggregate restriction and
the matching lower bounds under the coordinatewise restriction.
We can assume \(\rho\) sufficiently large. For bounded \(\rho\), a
single batch has ratio at most \(\rho\) by the singleton bounds and
concavity of \(g_m\), while every ratio is at least one.

\subsection{A two-batch sampler using an exact correction}

Normalize \(U(N)=1\), write \(W=w(N)\), and set
\[
 k(z)=\sum_i\min\{1,mU_i/z\}.
\]
The singleton formula gives \(k(W)/2\le\mathrm{OPT}_m(w)\le k(W)\).
Indeed \(U_i/(U_i+W)\le p_{\{i\}}(w)\le U_i/W\), and
\(1-(1+u)^{-m}\ge mu/(1+mu)\) for \(u\ge0\).
For this construction put
\[
 s=\min(m,\ell),\qquad B=\sqrt{\rho/s}.
\]

\paragraph{First batch.}
Include the deterministic set \(F_0=\{i:mU_i\ge1/B\}\).
Independently draw \(Z\) with the gamma law of shape \(m\) and rate
one. For each \(i\notin F_0\) generate a Poisson process of rate
\(U_i-L_i\) up to time \(BZ\). Give each point an independent
uniform mark in \((L_i,U_i]\). A zero rate gives no points.
Include all indices appearing in these processes in the first batch.
Call these points the pilot. The expected cost is at most
\[
 |F_0|+\sum_{i\notin F_0}\min\{1,Bm(U_i-L_i)\}\le 2B k(1).
\]

Replace both bounds on \(F_0\) by the acquired true weights to obtain
\(L',U'\). We deliberately exclude the random pilot observations
from this update. The updated bounds then depend on the input alone,
and pilot membership can still be randomized conditionally on the
proposal list. Write
\[
 \lambda=L'(N),\qquad V=W-\lambda,\qquad \alpha=B\lambda .
\]
For fixed \(w\) these quantities are deterministic, and the sampler
needs only \(\lambda\) and \(\alpha\). If \(\alpha\ge1/6\), use fresh
randomness to run the exact single-batch sampler on the updated box.
Its expected additional cost is at most \(k(\lambda)\le6B k(W)\).
We henceforth assume \(0<\alpha<1/6\).

\paragraph{A reference experiment.}
Extend the optional Poisson processes from \(BZ\) to \(Z/\lambda\).
The new points can be generated without querying their weights.
An optional point at \(i\) is a true acceptance if its mark is at most
\(w_i\). There are also \(m\) guaranteed points with independent
indices of law \(L'_i/\lambda\). The last guarantee is at \(Z/\lambda\).
The first \(m-1\) guarantees have independent uniform times before
that endpoint. These are the conditional arrival times, in random
order, of a rate-\(\lambda\) Poisson process stopped at its \(m\)th
point. Taken together, the guaranteed and accepted optional processes
have rates \(w_i\) at the respective indices. The first \(m\)
acceptances of the full processes therefore have joint law
\((w/W)^{\otimes m}\), and occur by the last guarantee.

To describe the conditional simulation, randomly permute the list of
optional points and condition on \(Z\), their indices and marks in
this list, and the identities of the guaranteed points. Leave all
arrival times except the endpoint unconditioned. The optional times
are independent uniforms on \([0,Z/\lambda]\). Thus pilot membership
is independent Bernoulli with probability \(\alpha\) across positions.
The analysis treats repeated appearances of the same item as distinct
positions. Marks and \(w\) fix the true acceptance labels at these
positions, whether or not the sampler has queried them.

Let \(h\) be the total number of true optional acceptances and \(X\)
the number in the pilot. Then \(X\sim\mathrm{Bin}(h,\alpha)\) under
this conditioning. If \(h=0\), the reference returns all \(m\)
guarantees, with the last one at the end. If \(h>0\), the reference
returns an ordered uniform sample of \(m\) positions without
replacement from the \(h\) true optional acceptances and the first
\(m-1\) guarantees. The probability of taking \(k\) optional positions
is
\begin{equation}\label{eq:sparse-q}
 Q_k(h)=
 \frac{\binom hk\binom{m-1}{m-k}}{\binom{h+m-1}{m}},
 \qquad 1\le k\le\min(h,m).
\end{equation}
In particular \(Q_0(h)=0\) for \(h>0\), as only \(m-1\) guarantees
precede the endpoint. Give every optional point and each of the first
\(m-1\) guarantees a fresh independent uniform priority in \([0,1]\).
Ordering accepted
positions by these priorities reproduces the conditional reference
law after averaging over the original times. It also makes the
reference ordering independent of the pilot indicators. Priorities
can be assigned without observing any additional weights.

\paragraph{Second batch when \(X=x>0\).}
The first batch reveals \(X\). For every integer \(x\ge0\) define
\[
 \beta_x=\min\{1,6\alpha^{\min(x,m)/m}\}.
\]
Read all guaranteed indices and all optional indices with fresh
priority at most \(\beta_x\), reusing earlier reads. If the priority
prefix among the optional points and first \(m-1\) guarantees contains
at least \(m\) acceptances, return its first \(m\) acceptances in
priority order. Call this a complete prefix. Otherwise force
\(k=\min(x,m)\). Take \(k\) pilot acceptances uniformly without
replacement and \(m-k\) uniformly chosen positions among the first
\(m-1\) guarantees. Return these positions in uniform random order.
In particular, when \(x\ge m\) an incomplete prefix uses only pilot
acceptances.

\paragraph{Bounding the mass of forced outcomes.}
For \(h>0\) define \(P_0=(1-\alpha)^h\). In this paragraph all
probabilities use the conditioning of the reference experiment.
Let \(A_k(h)\) be the probability of forcing \(k\) optional positions,
including the probability of entering the \(X>0\) branch.
We claim
\begin{equation}\label{eq:sparse-fallback}
 A_k(h)\le P_0 Q_k(h).
\end{equation}
Every \(x\) that can force \(k\) has \(\beta_x=\beta_k\).
For \(\beta_k=1\) the prefix is always complete since \(h>0\).
Otherwise let \(N=h+m-1\), \(\beta=\beta_k\) and
\(p=(\beta-\alpha)/(1-\alpha)\). Assume \(h\ge k\) since the
claim is automatic for \(h<k\). Forcing \(k\) entails at least
\(k\) pilot successes and fewer than \(m\) priorities below the
cutoff among the \(N\) accepted positions. By independence, a union
bound on the successes and~\eqref{eq:sparse-q},
\[
 \frac{A_k(h)}{P_0 Q_k(h)}
 \le \alpha^k\binom Nm(1-\alpha)^{-h}
      \Pr\{\mathrm{Bin}(N,\beta)<m\}.
\]
In each summand with \(j<m\) successes, use
\(1-\beta=(1-p)(1-\alpha)\) and \(N-j\ge h\). Thus the last two
factors are bounded by
\((\beta/p)^m\Pr\{\mathrm{Bin}(N,p)<m\}\).
For \(Y\sim\mathrm{Bin}(N,p)\), count \(m\)-subsets of successes:
\[
 \binom Nm p^m\Pr\{\mathrm{Bin}(N,p)<m\}
 \le\binom Nm p^m\Pr\{\mathrm{Bin}(N-m,p)<m\}
 =\E\left[\binom Ym\ind\{Y<2m\}\right]\le4^m.
\]
Since \(\beta=6\alpha^{k/m}\ge6\alpha\), we have
\(p\ge5\beta/6\). The ratio is at most
\((4\alpha^{k/m}\beta/p^2)^m\le(24/25)^m\),
proving~\eqref{eq:sparse-fallback}.

\paragraph{Second batch when \(X=0\).}
Here \(\beta_0=1\). Read all remaining indices in the two lists, so
\(h\) is available. For \(h=0\) return the guarantees as in the
reference experiment. For \(h>0\), let
\[
 d_x(h)=\Pr\{\mathrm{Bin}(h+m-1,\beta_x)<m\},\qquad
 b_x(h)=\binom hx\alpha^x(1-\alpha)^{h-x}.
\]
The first probability is the conditional probability of an incomplete
prefix given \(X=x\). The number of priorities below the cutoff is
independent of the permutation that sorts the \(h+m-1\) accepted
positions. Thus the total mass of outputs with \(k\) optional positions
already assigned on \(X>0\) is
\[
 R_k(h)=
 Q_k(h)\sum_{x=1}^h b_x(h)(1-d_x(h))
 +\sum_{\substack{1\le x\le h\\ \min(x,m)=k}} b_x(h)d_x(h).
\]
The second term is exactly \(A_k(h)\). The first is at most
\((1-P_0)Q_k(h)\). By~\eqref{eq:sparse-fallback} we may therefore
sample \(k\) on the \(X=0\) branch with probabilities
\[
 \frac{Q_k(h)-R_k(h)}{P_0}.
\]
They sum to one since \(\sum_k R_k(h)=1-P_0\). All terms are finite
binomial sums. Choose \(k\) uniform positions among the \(h\) optional
acceptances and \(m-k\) among the first \(m-1\) guarantees, independently
without replacement in each list. Return their uniform random ordering.

The correction restores the full law of the output tuple. Conditional
on \(k\), a complete prefix selects uniform subsets in both lists and
a uniform ordering. In the forced case, given \(X=x\), the pilot
successes form a uniform \(x\)-subset of the \(h\) optional acceptances.
The incomplete-prefix event depends only on independent priorities
once \(x\) is fixed. Uniform subsampling of that \(x\)-subset therefore
also gives a uniform \(k\)-subset of the \(h\) positions, independent
of the selected guarantees. These are statements about positions
conditional on the actual indices and marks. They remain valid with
arbitrary repetitions of item labels. Together with~\eqref{eq:sparse-q}
this proves exactness after removing the conditioning.

\paragraph{Cost of optional points.}
Conditional on \(Z\), the pilot acceptance count is Poisson with mean
\(BZV\). Points beyond the pilot are independent of this count.
For \(i\notin F_0\), the expected number of nonpilot proposals read at
\(i\) is at most \(U_i\E[Z\beta_X]/\lambda\). This includes the
full read on \(X=0\) since \(\beta_0=1\).
Put \(J=\log(1/\alpha)\). Using
\(\beta_X\le6(\alpha+e^{-JX/m})\) and
\(\E[Ze^{-uZ}]=m(1+u)^{-m-1}\) gives
\[
 \frac{\E[Z\beta_X]}{\lambda}
 \le6m\left[
 B+\frac{1}{\lambda(1+BV(1-e^{-J/m}))^{m+1}}
 \right].
\]
The function \(z\log(1/(Bz))\) is increasing for
\(1/\rho\le z\le1/(6B)\). Thus
\[
 \lambda\min(m,J)
 \ge\frac{1}{\rho}\min\{m,\log(\rho/B)\}
 \ge\frac{s}{4\rho}.
\]
Since \(m(1-e^{-J/m})\ge(1-e^{-1})\min(m,J)\) and \(B^2s=\rho\),
the denominator in the second term is at least
\(\lambda+cV/B\) for a universal \(c>0\). The displayed expectation
is consequently \(O(Bm/W)\). Capping each item's read probability
at one and summing gives expected cost \(O(Bk(W))\).

\paragraph{Cost of guarantees.}
If \(W\le2B\lambda\), the probability of reading \(i\notin F_0\) via
a guarantee is at most \(\min(1,mL_i/\lambda)\), which suffices.
Otherwise \(V\ge W/2\) and all optional mass lies outside \(F_0\), where
\(mU_i<1/B\). Hence
\[
 k(W)\ge\frac{mV}{\max(W,1/B)}
 \ge\frac m2\min(1,BW).
\]
Here \(W>2B/\rho\) and \(B^3\ge\rho\) for sufficiently large \(\rho\).
It follows that \(m=O(Bk(W))\), which covers even reading every
guaranteed index. This proves the first upper bound.

\subsection{An upper bound from the acquired weight}

For this second algorithm take
\[
 B=\max\{4n/m,(n\rho/m)^{1/4}\}.
\]
Read each item independently with probability
\(\pi_i=\min(1,BmU_i)\). This costs at most \(Bk(1)\) in expectation.
Fix all acquired weights at their true values, let \(V\) be the
updated lower sum, and use the one-batch sampler with fresh randomness.
Its expected cost conditional on the first batch is at most
\(k(V)\le(W/V)k(W)\). If \(W\le B/\rho\) the factor is at most \(B\).
If \(k(W)\ge n/B\), even reading everything suffices.

Otherwise put \(k=k(W)\). The items with \(mU_i<W\) carry at most
\(kW/m\le W/4\) in true weight. Among the remaining at most \(k\)
items, those with \(w_i\ge W/(4k)\) therefore carry at least \(W/2\).
Call that set \(F\). For \(i\in F\),
\[
 B^2m w_i\ge B^2m W/(4k)\ge B^4m/(4n\rho)\ge1/4.
\]
For a random read with \(\pi_i<1\), the contribution to the Laplace
transform of the acquired weight at \(B^2m\) is
\[
 1-\pi_i(1-e^{-B^2m w_i})\le e^{-(1-e^{-1/4})Bm w_i}.
\]
The same bound holds for a certain read. Independence and
\(V\ge\sum_{i\text{ read}}w_i\) give
\(\E e^{-B^2mV}\le e^{-cBmW}\) with \(c=(1-e^{-1/4})/2\).
Thus
\[
 \E[W/V]\le 2B/c+\rho W e^{-cBmW/2}
 \le 2B/c+\frac{2\rho}{ceBm}=O(B).
\]
This proves the second upper bound.

\subsection{A lower bound from hidden tail items}

\paragraph{A probability bound for small read sets.}
Write \(Q_1,Q_2\) for the cumulative read sets after the two batches.
Suppose \(m\le t\le n\), and consider a fixed input \(v\) with
\(v(N)\le5/\rho\) and at least \(3t/4\) items of upper weight
\(1/(m\rho)\). Select a uniform subset \(T\) of \(\lceil m/4\rceil\)
of these items, independently of the algorithm. For each fixed \(T\),
the group lower bound gives
\[
 \Pr_v(Q_2\cap T=\varnothing)\le(1-p_T(v))^m\le e^{-m/24},
\]
since \(U(T)\ge1/(4\rho)\). On any tape with \(|Q_2|\le t/512\),
at each step of drawing \(T\) without replacement at least \(t/2\)
items remain eligible. The probability of missing \(Q_2\) is at least
\((1-2/512)^{\lceil m/4\rceil}\ge e^{-m/128}\).
Averaging over \(T\) therefore gives
\begin{equation}\label{eq:sparse-rare}
 \Pr_v(|Q_2|\le t/512)\le e^{-m/32}.
\end{equation}
This uses independence of the outputs on each raised input and
allows arbitrary dependence between queries.

\paragraph{The sparse construction.}
Set
\[
 A=\min\left\{\sqrt{\rho/\min(m,\ell)},n/m\right\},
 \qquad t=\min\{n,\lfloor m\rho\rfloor\}.
\]
We prove an \(\Omega(A)\) lower bound. Assume \(A\ge16\) since a
bounded \(A\) is immediate. Use a pool of \(t\) items with one
distinguished upper weight of one and \(t-1\) tail items of upper
weight \(1/(m\rho)\). Set \(L_i=U_i/\rho\) in the pool. Any other
items have fixed positive weights totaling at most \(1/(\rho n)\).
We have \(m\le t\), \(t\ge\rho/2\), and \(t\le m\rho\).

At the all-upper input the sequential cost is at most
\(1+t/\rho+m/(\rho n)=O(t/\rho)\) by the singleton bounds.
With \(\eta=10^{-4}\), we may assume
\(\E|Q_1|\le\eta^2 A t/\rho\), since otherwise this input proves
the lower bound. The first-batch distribution is common to all inputs.

Let \(\mathbb P_j\) denote the experiment with the distinguished
item low and a uniform \(j\)-subset of the tail high, the rest low.
Use
\[
 K=\lfloor mA/4\rfloor\le t/4
\]
for the hard input distribution. The inequality follows from
\(mA\le\min(n,m\rho)\). Every such completion has total weight
at least \(A/(8\rho)\). Hence its sequential cost is at most
\(1+8t/A+8m/(nA)=O(t/A)\). These bounds use the displayed
unnormalized weights. We show that under \(\mathbb P_K\) the expected
number of reads is \(\Omega(t)\).

Let \(X\) count the high tail items in \(Q_1\). By Markov's
inequality \(\Pr(|Q_1|>\eta A t/\rho)\le\eta\). Conditional on any
first set of size at most \(\eta A t/\rho\),
\[
 \E_K[X\mid Q_1]\le\frac{\eta A t K}{\rho(t-1)}
 \le\frac{\eta m}{\min(m,\ell)}.
\]
If \(m\le\ell\), the probability of any high item in this first
set is at most \(\eta\). Couple to the all-low input using the same
random tape. Except for probability at most \(2\eta\), the first
answers and hence both batch choices agree. The all-low mass is at
most \(1/\rho+t/(m\rho^2)+1/(\rho n)\le3/\rho\).
By~\eqref{eq:sparse-rare}, the probability of reading more than
\(t/512\) items under \(\mathbb P_K\) is at least
\(1-e^{-1/32}-2\eta>0\).

For \(m>\ell\), compare instead with \(\mathbb P_m\), under which
every input has mass at most \(4/\rho\). With probability at least
\(1-129\eta\) under \(\mathbb P_K\), the first transcript satisfies
\[
 |Q_1|\le\eta A t/\rho,\qquad X\le m/(128\ell).
\]
Fix a tape and a particular pattern of \(x\) high and \(q-x\) low
answers among \(q\) queried tail items in this event. For a pattern
of positive probability under \(\mathbb P_K\), its probability under
\(\mathbb P_m\) relative to \(\mathbb P_K\) equals
\[
 \frac{(m)_x}{(K)_x}
 \frac{(t-1-m)_{q-x}}{(t-1-K)_{q-x}}
 \ \ge\ \left(\frac{m}{2K}\right)^x
 \ \ge\ (2A)^{-x}\ \ge\ e^{-m/128},
\]
where \((z)_a\) is the falling factorial. The second fraction is at
least one since \(K\ge m\). Also \(x\le m/2\) and
\(\log(2A)\le\ell\). The tape and first transcript determine the
entire second batch before any further answers are observed.
Applying~\eqref{eq:sparse-rare} to the comparison mixture gives
\[
 \mathbb P_K(|Q_2|\le t/512)
 \le129\eta+e^{m/128-m/32}.
\]
This is bounded away from one. In both cases some fixed hard input
has ratio \(\Omega(A)\).

\subsection{A lower bound from a dispersed intermediate block}

It remains to prove the fourth-root bound when
\(n/\rho^{1/3}\le m\le n\). Put
\[
 A=(n\rho/m)^{1/4},\qquad k=\lceil n/A\rceil .
\]
Then \(A^3\le\rho\le n\) and \(A\ge\rho^{1/4}\). Use one
distinguished item of upper weight one, a block \(G\) of \(k\)
items of upper weight \(u=A/(\rho k)\), and at least \(3n/4\)
remaining tail items of upper weight \(1/(m\rho)\).
Set \(L_i=U_i/\rho\) throughout.

At the all-upper input the sequential cost is at most
\[
 1+mA/\rho+n/\rho
 =1+n/A^3+n/\rho\le3n/A^3.
\]
We may assume \(\E|Q_1|\le n/A^2\), since otherwise this input
proves the bound. Take the hard input \(v\) with all of \(G\)
high and everything else low. Its mass is at least \(A/\rho\)
and its sequential cost at most \(1+k+n/A\).

With probability at least \(1/2\), \(|Q_1|\le2n/A^2\).
For any tape in this event put \(H=Q_1\cap G\). The comparison input
with precisely \(H\) high agrees with all first answers on \(v\) and
has total mass at most
\[
 1/\rho+(2n/A^2)u+ku/\rho+n/(m\rho^2)\le5/\rho .
\]
Here \(n/m=A^4/\rho\le A\). For each fixed \(H\) the probability
of a small cumulative read set on this comparison input is bounded
by~\eqref{eq:sparse-rare} with \(t=n\). To account for the dependence
of \(H\) on the tape, put \(d=\lfloor2n/A^2\rfloor\). Since
\(d\le k/2\) for large \(A\), the number of possible sets is bounded by
\[
 \sum_{j=0}^d\binom kj\le(ek/d)^d
 \le\exp\{O(n\log A/A^2)\}.
\]
The logarithm of this bound divided by \(m\) is
\(O(A^2\log A/\rho)=O(\log A/A)=o(1)\) uniformly as \(\rho\)
grows. A union bound over \(H\) now gives
\[
 \Pr_v(|Q_2|>n/512)\ge\frac12-\exp\{o(m)-m/32\}.
\]
Thus the ratio is \(\Omega(A)\), completing the proof of
Theorem~\ref{thm:sparse}.

%% file: appendices/g-large-range.tex
\section{Two batches when the range exceeds the index size}\label{app:cross}

We complete the characterization for unit costs. The notation
\(k(z)\), \(W\) and \(D_2\) is as in Appendix~\ref{app:sparse}.
Write
\[
 \ell_n=1+\log n,\quad \xi=\rho/n,\quad d=1+\log\min\{\xi,\ell_n\},\quad u=d/\ell_n .
\]

\begin{theorem}\label{thm:cross}
For \(1\le m\le n\le\rho\), the sharp two-batch ratio is
\[
 D_2(n,m,\rho)=\Theta\!\left(\min\left\{\sqrt n,
 \max\left\{\min\{\sqrt{nu},n/m\},
 \min\{(n\rho/m)^{1/4},n^{1/3}\},\sqrt{\rho/m}\right\}\right\}\right).
\]
This holds under either the aggregate or the coordinatewise range restriction.
\end{theorem}

At \(\rho=n\) the first term in the maximum recovers the
\(\sqrt{n/\ell_n}\) plateau. As the range increases, the height contributed by
this term increases by an asymptotic factor of up to \(\sqrt{1+\log \ell_n}\).
A small number of large coordinates can make the initial lower bound
on total weight extremely small. We separate out these coordinates and
use two independent samples of the remaining ones. One improves the
lower bound and the other controls the size of an exact correction.

\subsection{Upper bound}

Normalize \(U(N)=1\). We may assume \(n\) sufficiently large.
The general schedule gives \(O(\sqrt n)\), so assume \(\rho/m<n\).
We give two algorithms, choosing between them from the public parameters.
Put \(a=\min\{(n\rho/m)^{1/4},n^{1/3}\}\) and \(b_0=\sqrt{\rho/m}\).

\paragraph{When there are many draws.}
An upper bound of order \(\max\{n/m,a,b_0\}\) follows from the
independent first reads of Appendix~\ref{app:dense}.
For clarity, take \(B=\max\{4n/m,a,b_0\}\).
If \(k=k(W)<n/B\), then \(k<m/4\), so the items with \(mU_i<W\)
have total weight at most \(W/4\). When \(W>B/\rho\), the large-item
argument there applies unchanged. If \(B<n^{1/3}\) then
\(B^4m\ge n\rho\), yielding \(B^2m w_i\ge1/4\) on the set carrying
at least half the weight. Otherwise the largest \(\lceil B^2\rceil\)
upper bounds, or all items if fewer, include all \(mU_i\ge W\).
The probability floor \(1/B\) there gives the same Laplace bound.
In both cases the remainder \(O(\rho/(Bm))\) is \(O(B)\).
The cases \(k\ge n/B\) or \(W\le B/\rho\) are immediate as before.

\paragraph{A sampler for sparse inputs.}
We prove the other upper bound \(O(\max\{\sqrt{nu},b_0\})\).
For \(m<\ell_n\) the first construction of Appendix~\ref{app:sparse}
gives \(O(\sqrt{\rho/m})\), since its upper bound does not require
\(\rho\le n\). Assume \(m\ge\ell_n\). Take \(B=C\max\{\sqrt{nu},b_0\}\)
and let \(D\) index the \(\lceil n/B\rceil\) largest upper bounds.
Put
\[
 T_0=\sum_{i\notin D}U_i,\quad b=B\max\{1,1/(mT_0)\},
\]
where \(C\) is a sufficiently large universal constant. We may take
\(B<\sqrt n\), using the general schedule otherwise. We have
\(B^3\ge n\) for all sufficiently large \(n\).

\paragraph{First batch.}
Independently include each index in a preliminary set \(S\) with
probability
\[
 \pi_i=\begin{cases}
  \min\{1,\max\{1/B,BmU_i\}\} & i\in D,\\
  \min\{1,\max\{B/n,bmU_i\}\} & i\notin D .
 \end{cases}
\]
Independently draw \(Z\sim\mathrm{Gamma}(m,1)\) and generate the pilot
of Appendix~\ref{app:sparse} on indices outside \(D\cup S\), up to
time \(bZ\). Read \(S\) and the pilot in one batch. The expected cost
is \(O(B k(1))\). The two floors cost at most \(|D|/B+B=O(B)\).
On the tail, when \(b>B\) the sum of the uncapped probabilities
\(bmU_i\) is \(B\), and when \(b=B\) the sum after capping is at most
\(Bk(1)\). The same bounds apply to pilot reads by concavity.

Fix the intervals on \(S\) at the observed weights, leaving all
other bounds unchanged. Write \(\lambda\) for the resulting lower sum.
In particular \(\lambda\ge1/\rho\). Conditional on \(S\), the pilot
law has not changed. If \(k(\lambda)<|D|\) or \(b\lambda\ge1/6\),
use a fresh one-batch sampler on this updated box in the second batch.
Otherwise include \(D\) in the second batch. Let \(\lambda'\) be the
lower sum after fixing all of \(D\cup S\). This quantity will only be
known after the second batch. We explain how to run the corrected
sampler on that box.

\paragraph{Scheduling the second batch.}
For fixed input and \(S\), the value of \(\lambda'\) is deterministic
and independent of the pilot. Let \(X\) count pilot acceptances and put
\[
 \beta_x(z)=\min\{1,6(bz)^{\min(x,m)/m}\}.
\]
For each remaining tail item, generate an independent continuation of
its marked optional process after time \(bZ\). Include every index
in the first
\[
 Z\beta_X(\lambda)(1/\lambda-b)_+
\]
units of these continuations. Also include the indices of \(m\)
independent draws from the lower weights after fixing \(S\).

After receiving the second batch, keep each of those \(m\) draws
independently with probability \(\lambda/\lambda'\), replacing each
discarded draw by an independent draw proportional to the newly known
weight increments in \(D\setminus S\). This gives the required
guarantee indices at lower sum \(\lambda'\).
When \(b\lambda'<1\), use optional continuations of length
\(Z(1/\lambda'-b)\). Use normalized positions in each continuation
as fresh priorities and generate independent uniform priorities for
the pilot and the first \(m-1\) guarantees. Conditional on the point
counts and unordered marked lists, these priorities are independent
uniforms, independent of pilot membership. The reference law only
needs a uniformly random ordering before the final guarantee, so the
original times of the other guarantees can be discarded. The required
prefix is available since
\(\beta_x(z)(1/z-b)_+\) is nonincreasing in \(z>0\).
Later points can be simulated without reading any more weights.
If \(b\lambda'<1/6\), apply the correction of
Appendix~\ref{app:sparse} with \(\alpha=b\lambda'\). Otherwise the
whole reference list is available and we simply return its first
\(m\) acceptances. When \(b\lambda'\ge1\), even the pilot contains
all optional points through \(Z/\lambda'\), so we truncate it there
and use the ordinary reference law with independent uniform times for
the first \(m-1\) guarantees. This proves exactness conditional on
\(S\), with no third batch.

\paragraph{Cost after the preliminary sample.}
Conditional on \(S\), expected additional cost is always \(O(k(\lambda))\).
The direct branch has this bound. In the other branch
\(|D|\le k(\lambda)\), and the guarantee indices and the continuations
each contribute at most \(\sum_i\min(1,mU_i/\lambda)\) in expectation.
As usual the bound is sufficient when \(k\ge n/B\) or \(W\le B/\rho\).
Suppose \(k<n/B\) and \(W>B/\rho\).

If \(D\) carries at least half of \(W\), the floor \(1/B\) on \(D\)
gives \(\E\exp(-B^2m\lambda)\le\exp(-BmW/4)\) as in
Appendix~\ref{app:dense}. Thus \(\E[W/\lambda]=O(B)\), which suffices
since \(k(\lambda)\le (W/\lambda)k\).

Otherwise the tail carries at least \(W/2\). Every tail item has
\(mU_i<W\), since fewer than \(n/B\) items can be saturated. Thus
\[
 m/2\le mT_0/W\le k,\qquad |D|=O(Bk),
\]
where the second inequality uses \(m\ge\ell_n\) and \(B^2\ge n/\ell_n\).
The branch \(k(\lambda)<|D|\) is now affordable. On the branch
\(b\lambda\ge1/6\) the additional cost is at most
\(|D|+mT_0/\lambda\le |D|+6bmT_0=O(Bk)\). Here and below,
\(bmT_0\le B\max(1,kW)\).

\paragraph{Lower sum supplied by the tail.}
Put \(y=bW\) and \(q=n/(Bk)>1\). Then
\[
 y\ge B/k=(B^2/n)q\ge C^2 u q .
\]
For a tail item, put \(z_i=bmn w_i/B\). For \(z_i\le1\)
the floor \(B/n\) gives
\(\pi_i(1-e^{-z_i})\ge bm w_i/2\). For \(z_i>1\) use
\(\pi_i\ge bm w_i\) when the read is not certain. A certain read
contributes \(e^{-z_i}\le e^{-bmw_i}\) directly. Consequently
\[
 \E\exp(-bmn\lambda/B)\le e^{-my/4},
 \qquad \Pr\{\lambda<BW/(8n)\}\le e^{-my/8}.
\]
Even paying \(n\) on this event costs \(O(Bk)\) in expectation,
since \(my\ge C^2 q\).

\paragraph{Cost of the correction.}
On the complementary event let \(r_0=W/(B\lambda)\). When
\(r_0\le 2\), \(k(\lambda)\le 2Bk\). Otherwise
\[
 r_0\le 8n/B^2\le8/u,\qquad
 y\ge BW\ge (B^2/n)r_0/\xi .
\]
The true optional weight \(V=W-\lambda'\) in the unobserved tail
is at least \(W/2-\lambda\ge W/3\), since \(r_0>2\) and \(B\ge3\). Set \(J=\log(1/(b\lambda))\)
on the correction branch. The expected number of continuation reads
conditional on \(S\) is at most
\[
 T_0\,\E[Z\beta_X(\lambda)\mid S]/\lambda
 \le 6mT_0\left(b+\frac{1}{\lambda(1+bV(1-e^{-J/m}))^{m+1}}\right).
\]
This is the same Poisson calculation as in Appendix~\ref{app:sparse},
since \(X\mid S,Z\sim\mathrm{Pois}(bZV)\). The scheduling cutoff
uses \(\lambda\) even though the output correction uses \(\lambda'\).

It remains to bound the power in the denominator below by a constant
times \(r_0\). First,
\[
 \ell_n y\ge C^2 d\max\{1,r_0/\xi\}\ge c C^2\log(1+r_0)
\]
for an absolute \(c>0\). For \(\xi\le\ell_n\) use
\(\log(1+r_0)\le\log \xi+\log(1+r_0/\xi)\), and for \(\xi>\ell_n\) use
\(r_0\le8\ell_n\). Also \(J=\log(Br_0/y)>\log 6\).
For \(y\le1\), \(J\ge\log B\ge \ell_n/3\) for large \(n\).
For \(y>1\), the function \(t\log(Br_0/t)\) is increasing on
\([1,y]\), so \(yJ\ge\log(Br_0)\ge \ell_n/3\). As \(m\ge\ell_n\),
\[
 (m+1)\log(1+bV(1-e^{-J/m}))
 \ge c_1\min\{m,y\min(m,J)\}
 \ge c_2\min\{\ell_n,\ell_n y\}
\]
for absolute positive constants. Choosing \(C\) large enough proves
the claim since \(r_0\le8\ell_n\). The expected cost is therefore at most
\(O(|D|+m+bmT_0+BmT_0/W)=O(Bk)\), as required.
Taking the better of the two algorithms yields the asserted upper
bound because \(a\le n^{1/3}\le\sqrt{nu}\) for sufficiently large \(n\).

\subsection{Lower bound}

\paragraph{A sparse lower bound above the index size.}
Let \(A=\min\{\sqrt{nu},n/m\}\).
We show that \(D_2(n,m,\rho)=\Omega(A)\) even under the coordinatewise
restriction. For \(d\le16\), the sparse construction at range \(n\)
already gives this bound since
\(A\le4\min\{\sqrt{n/\ell_n},n/m\}\). We may assume \(d>16\) and \(A\ge16\).

Use one distinguished item with interval \([1/\rho,1]\) and \(n-1\)
tail items with interval \([1/(mn\rho),1/(mn)]\).
At the all-upper input, \(\OPT(U)\le1+(n-1)/n\le2\).
Write \(Q_1,Q_2\) for the cumulative read sets after the two batches.
With \(\eta=1/100\), we may assume \(\E|Q_1|\le\eta^2 A\), since
otherwise the all-upper input proves the claim.

Let \(\mathbb P_a\) set the distinguished item low and raise a uniform
\(a\)-subset of the tail to its upper weights, leaving all other items
low. Compare the hard distribution \(\mathbb P_K\) with \(\mathbb P_j\),
where
\[
 K=\lfloor mA/4\rfloor,\qquad j=\lfloor mu\rfloor.
\]
Here \(j\le m\le K\le n/4\). Every hard input has mass at least
\(K/(mn)\ge A/(8n)\), so its sequential cost is at most \(1+8n/A\).
Every comparison input \(v\) has mass at most
\[
 v(N)\le 1/\rho+j/(mn)+1/(m\rho)\le(2/\xi+u)/n.
\]

For fixed \(v\), choose a uniform subset \(T\) of \(\lceil m/4\rceil\)
tail items independently of the sampler. Since \(U(T)\ge1/(4n)\),
the group bound for each such \(T\) gives
\[
 \Pr_v(Q_2\cap T=\varnothing)
 \le\left(\frac{v(N\setminus T)}{U(T)+v(N\setminus T)}\right)^m
 \le [8(1/\xi+u)]^m .
\]
On a tape with \(|Q_2|\le n/512\), at least \(n/2\) items remain
eligible at each step of drawing \(T\). Thus the chance of missing
\(Q_2\) is at least \((1-2/512)^{\lceil m/4\rceil}\ge e^{-m/128}\).
Averaging over \(T\) and then \(v\) yields
\[
 \mathbb P_j(|Q_2|\le n/512)
 \le [8e^{1/128}(1/\xi+u)]^m\le e^{-md/2},
\]
where \(1/\xi+u\le(1+d)e^{1-d}\) and \(d>16\).

Let \(X\) count the high items in \(Q_1\).
Under \(\mathbb P_K\), the event
\[
 E=\{|Q_1|\le\eta A,\ X\le mu/8\}
\]
has probability at least \(1-5\eta\). Indeed, the first size bound
fails with probability at most \(\eta\). Given any first set satisfying
it, \(\E_K[X\mid Q_1]\le\eta A K/(n-1)\le\eta mu/2\).
Fix a random tape and a pattern of \(x\) high answers among \(q\)
queried tail items on \(E\) having positive probability under
\(\mathbb P_K\). The likelihood ratio of this pattern under
\(\mathbb P_j\) relative to \(\mathbb P_K\) satisfies
\[
 \frac{(j)_x}{(K)_x}
 \frac{(n-1-j)_{q-x}}{(n-1-K)_{q-x}}
 \ge (u/A)^x\ge e^{-\ell_n x}\ge e^{-md/8}.
\]
The second fraction is at least one. For \(x>0\), we have
\(j\ge mu/2\) and \(x\le j/2\), giving
\((j)_x/(K)_x\ge(j/(2K))^x\). For \(x=0\) the first fraction is one,
including when \(j=0\). Also \(A/u\le\sqrt{n\ell_n}\le n\).

The tape and first answers determine \(Q_2\). Applying the likelihood
bound on \(E\) gives
\[
 \mathbb P_K(|Q_2|\le n/512)
 \le5\eta+e^{md/8}\mathbb P_j(|Q_2|\le n/512)
 \le5\eta+e^{-3md/8}.
\]
Thus some hard input requires \(\Omega(n)\) expected reads, proving
the claimed ratio.

\paragraph{Single hidden item.}
Use the single hidden item in Appendix~\ref{app:dense} with
\(A=\min\{\sqrt{\rho/m},\sqrt n\}\), now giving the tail items
interval \([1/(m\rho^2),1/(m\rho)]\).
For \(A\ge8\), \(\OPT(U)\le 4\) since \(\rho\ge n\).
If \(\E|Q_1|>A/1000\) this suffices. Otherwise there is an
intermediate item missed in the first batch with probability
at least \(1-1/1000\). The all-low mass is bounded by
\((1+\lceil A\rceil A/\rho+n/(m\rho))/\rho\le5/\rho\).
Equation~\eqref{eq:sparse-rare} with \(t=n\) applies. On raising
just the missed item, the probability of more than \(n/512\)
reads is at least \(1-e^{-m/32}-1/1000\), since the two batch
choices agree on a miss. The sequential cost is \(O(n/A)\).

\paragraph{Dispersed block.}
If \(n/m\ge a\) the sparse term already covers \(a\).
Otherwise use the last construction of Appendix~\ref{app:sparse}
with \(A=a\). Here \(A^3\le n\le\rho\),
\(mA/\rho\le n/A^3\), and \(n/m<A\). Thus
\(\OPT(U)\le3n/A^3\), the comparison mass is at most \(5/\rho\),
and the logarithm of the number of comparison inputs divided by
\(m\) is \(O(n\log A/(mA^2))=O(\log A/A)\).
The same union bound gives \(\Omega(A)\). This completes the proof.

%% file: appendices/h-restarts.tex
\section{What is lost by a conditionally exact restart?}\label{app:restart}

For two batches, consider algorithms that commit any number of output
positions after the first batch, using only indices already acquired.
The remaining \(s\) positions must be independent draws from \(w/W\)
conditional on the first transcript and the commitment, for every
completion. Here the transcript comprises the first read set and its
answers. The commitment includes which positions have been filled and
their values. We call this the restart restriction. The choice of
\(s\), any dependence among committed labels, and the one-batch
implementation of the residual draws are unrestricted. Exactness of
the complete tuple is still required.

\begin{theorem}\label{thm:restart}
For unit costs and either range convention, let \(D_2^{\mathrm{res}}\)
denote the analogue of \(D_2\) under the restart restriction. Put
\[
 P=\min\{n,\rho\},\quad z=n/m,\quad
 a=\min\{(z\rho)^{1/4},n^{1/3}\},\quad b=\sqrt{\rho/m}.
\]
Uniformly for \(n,m\ge1\) and \(\rho\ge1\),
\[
 D_2^{\mathrm{res}}
 =\Theta\!\left(\min\{\sqrt P,\max\{1,z,a,b\}\}\right)
 =\Theta\!\left(\max\{D_2,\min\{\sqrt P,z\}\}\right).
\]
\end{theorem}

\paragraph{Upper bound.}
Put \(d=\lceil\sqrt{c_0 c_1}\rceil\) in the notation of
Theorem~\ref{thm:rounds}. Read through the first occurrence of \(d\)
distinct items or the last guarantee, whichever comes first. This
is a stopping time for the marked proposals. Commit the acceptances
in order, up to \(m\), and draw any remaining labels from a fresh
stream in one batch. The fresh stream has the law of the continuation
at the stopping time, so the full tuple is exact. A restart requires
\(H=|S_K|\ge d\) and costs at most \(c_1\) in conditional expectation.
Since \(\E H=\OPT(w)\ge c_0\ge1\), the ratio is at most
\[
 \frac{d+c_1\Pr(H\ge d)}{\E H}
 \le \frac{d}{c_0}+\frac{c_1}{d}
 =O(\sqrt R)=O(\sqrt P).
\]

For the other upper bound put \(B=\max\{1,4z,a,b\}\).
When \(B<\sqrt P\), use the independent first reads of
Appendix~\ref{app:dense}, commit no labels and restart on the updated
box. The acquired-weight argument in Appendix~\ref{app:cross} applies
throughout this range. Indeed \(k(W)<n/B\) implies \(k(W)<m/4\).
For \(B<n^{1/3}\) we have \(B^4m\ge n\rho\). Otherwise
\(n/B\le B^2\), so the probability floor on the largest
\(\lceil B^2\rceil\) upper weights covers every item with \(mU_i\ge W\)
when \(k(W)<n/B\).
The remainder \(\rho/(Bm)\) is at most \(B\) since \(B\ge b\).
This gives ratio \(O(B)\). For \(B\ge\sqrt P\) use the first bound.

\paragraph{Terms shared with unrestricted sampling.}
Define
\[
 A=\min\{\sqrt P,z\},\qquad F=\min\{\sqrt P,\max\{1,z,a,b\}\}.
\]
We show \(F=O(\max\{D_2,A\})\). As every restart sampler is also
unrestricted, \(D_2^{\mathrm{res}}\ge D_2\).

For \(m\ge n\), \(z\le1\) and \(a,b\le\sqrt\rho\), so
Theorem~\ref{thm:dense} gives \(D_2=\Theta(F)\).
For \(m\le n\le\rho\), Theorem~\ref{thm:cross} gives
\(D_2=\Omega(\min\{\sqrt n,\max\{a,b\}\})\).
Together with \(A\) this covers \(F\).

For \(m\le n\) and \(\rho\le n\), we have \(b\le z\).
If \(z\ge a\), then \(F=A\). Otherwise
\(z<(z\rho)^{1/4}\), hence \(z<\rho^{1/3}\) and
\(a\le\rho^{1/3}=O(\sqrt{\rho/(1+\log\rho)})\).
Both arguments of the outer minimum in Theorem~\ref{thm:sparse}
are therefore \(\Omega(a)\), giving \(D_2=\Omega(F)\).

\paragraph{The additional lower bound for restarts.}
It remains to prove \(D_2^{\mathrm{res}}=\Omega(A)\).
Use the coordinatewise construction in Appendix~\ref{app:sparse} with
\[
 t=\min(n,\lfloor mP\rfloor).
\]
We may assume \(A\ge128\). One item has upper weight
one, \(t-1\) tail items have upper weight \(1/(mP)\), and their
lower weights are their upper weights divided by \(P\). Extra
indices have fixed weights of total at most \(1/(Pn)\).
Since \(t\ge P/2\) and \(m\le n\),
\(\OPT(U)\le1+t/P+m/(Pn)=O(t/P)\). We may thus assume that the
first read set \(Q_1\) satisfies \(\E|Q_1|\le\eta At/P\)
with \(\eta=1/100\).
Set the distinguished item low. Choose \(K=\lfloor mA/4\rfloor\)
tail items uniformly without replacement and set them high, keeping
the remaining tail items low.
Then \(m\le mA\le t\), \(W\ge A/(8P)\), and
\(\OPT(w)=O(t/A)\) on every such input.

Let \(X\) count high tail items in the first batch. Independence of
the first set from the hidden locations gives
\[
 \E X\le\frac{K}{t-1}\E|Q_1|\le\eta m/2.
\]
For each fixed high set, the expected number
of labels outside the high set is at most \(24m/A\), since their
total weight is at most \(3/P\). Each high label has probability
at most \(8/(mA)\). By independence the expected number of equal
pairs of high labels is at most \(\binom m2 8/(mA)\le4m/A\).
The committed count is bounded by \(X\) plus these two random counts,
even if the algorithm tries to commit only repeated labels.
Consequently \(\E[m-s]\le\eta m/2+28m/A\).

By Markov's inequality the event
\[
 |Q_1|\le t/4,\qquad X\le m,\qquad s\ge m/2
\]
has probability at least \(1-4\eta/A-3\eta/2-56/A\ge1/2\).
Fix a transcript and commitment of positive probability on this event.
The probability of this history and the conditional law of the second
read set are the same for all completions of the unobserved weights.
For each unread tail item \(i\), consider the completion raising
just \(i\) among the unread indices. Its total weight is at most
\(5/P\). Thus on this completion the conditional probability of
returning \(i\) in the residual tuple is at least
\[
 1-(1-1/(5m))^{s}\ge1-e^{-1/10}.
\]
The second set must include \(i\) with at least this probability.
Summing over at least \(t/2\) unread tail items and averaging over
histories gives \(\Omega(t)\) expected reads. Hence some fixed input
has ratio \(\Omega(A)\), completing both equivalences.

For example, with \(\rho=n\) and
\(1+\log n\le m\le\sqrt n\), the restriction costs a factor of
order \(\sqrt{\log n}\). This lower bound allows the entire first
batch to be reused in the restart. The additional cost comes from
requiring the residual law to be
exact separately for every first transcript and commitment.

%% file: appendices/i-proposals.tex
\section{Sampling the proposal process without enumerating all rejections}
\label{app:poisson}

A discrete run through the $m$th guaranteed acceptance takes $mU(N)/L(N)$ proposals in expectation. Even for $m=1$ this number can exceed the size of the index by many orders of magnitude. The cost-budget algorithm needs only two types of events, first appearances and acceptances. The following construction implements it with finite local work independent of that expected proposal count.

\paragraph{One draw.}
Use independent Poisson processes of rates $U_i$ for the items, each with independent marks uniform on $[0,U_i]$. Their ordered labels and marks have the discrete proposal law of Lemma~\ref{lem:groups}. Write $\operatorname{Exp}(\lambda)$ for a waiting time of rate $\lambda$ and use infinity for zero rate. Generate $P_i\sim\operatorname{Exp}(U_i)$ and the first mark $Z_i$. The first guaranteed time $G_i$ and the first true acceptance $A_i$ have the following joint construction with independent additional exponentials.
\[
 G_i=\begin{cases}P_i&Z_i\le L_i,\\P_i+\operatorname{Exp}(L_i)&Z_i>L_i,\end{cases}
 \qquad
 A_i=\begin{cases}
 P_i&Z_i\le w_i,\\
 \min(G_i,P_i+\operatorname{Exp}(w_i-L_i))&Z_i>w_i .
 \end{cases}
\]
Indeed, conditional on the first proposal, the subsequent guaranteed events and the subsequent accepted events with marks above $L_i$ are independent thinnings on disjoint mark intervals. This specifies the joint law of the relevant times for every fixed $w$.

The single batch is the set of $i$ with $P_i\le\min_jG_j$. Its order is by increasing $P_i$. All of this is known without reading any $w_i$. Upon acquisition of item $i$ reveal $A_i$. The sequential set contains exactly the $i$ with $P_i\le\min_j A_j$. For unit costs the budgeted batches simply take prefixes in this order. After each batch reduce the cap to the smaller of $\min_j G_j$ and the earliest observed acceptance time. A first arrival beyond the cap cannot win. This can shorten the terminal batch, which only reduces the cost in the upper bound. The construction takes $O(n)$ random variates and $O(n\log n)$ local time including sorting. An independent recomputation of the minimum over all $A_i$ provides the full-read reference for each realization.

\paragraph{Multiple draws.}
Generate the first $m$ guaranteed events from a process of rate $L(N)$ with labels proportional to $L_i$. Independently generate each item's first optional event with rate $U_i-L_i$ and mark uniform on $(L_i,U_i]$ for positive rates. These events specify the ordered first appearances through the last guarantee. After querying an item, include its first optional event if accepted. Generate subsequent accepted optional events at rate $w_i-L_i$ after that first optional event. Keeping at most $m$ accepted events per item suffices. The $m$ earliest accepted events for the acquired items are final once their latest time precedes the first appearance of every unread item. This implements cost budgets, for which repeated proposals leave the acquisition set unchanged. Schedules that budget raw proposal counts need the additional repeated arrivals.

\paragraph{Numerical protocol.}
We divide all weights and both endpoints of a query by its largest upper weight. The local index stores a symmetric scalar quantization of each unit vector $d_i$. For $b$ bits put $a_i=\|d_i\|_\infty/(2^{b-1}-1)$ and $\widehat d_i=a_i\,\mathrm{round}(d_i/a_i)$. A scalar stores $\|d_i-\widehat d_i\|_2$. The interval for the inner product has center $q^\top\widehat d_i$ and radius $\|q\|_2\|d_i-\widehat d_i\|_2+2\cdot10^{-12}$. The mathematical bound follows from Cauchy--Schwarz. The replay checks inclusion against every computed full inner product in double precision. The allowance is a numerical margin, with no general floating-point certification claim.

We use E5-small-v2 \citep{e5}, mean pooling of nonpadding tokens, query and passage prefixes, a 512-token limit and unit normalization. Embeddings are stored in single precision and renormalized in double precision before scoring. Query identifiers are sorted within the BEIR split before sampling without replacement with seed 20261212. We take 128 training queries for tuning and 256 disjoint test queries for evaluation in each corpus. The full collections contain 5,183 SciFact and 57,638 FiQA documents. We also sample 5,183 FiQA documents without replacement, using the same seed, and retain the full FiQA query split. Each receives eight independent draws per precision. All policies share realizations within each comparison. The fixed batch size minimizes average training reads separately for each round limit and precision over integers 1 to 32 plus 72 log-spaced values from 32 to the corpus size, rounded to integers. Ties favor smaller batches. For a realized one-batch size $b$, the alternative prefix schedule uses cumulative counts $\lceil b^{j/r}\rceil$. Each policy finishes by reading the remaining possible winners in its last batch. The intervals in Table~\ref{tab:sci} resample held-out queries with their eight draws together, holding the chosen batch sizes fixed. The replay uses no document relevance values.

For the offline simulation, each entry of a prefix table stores the minimum true acceptance among the first $k$ items and thus uses only that prefix. A decision after $k$ acquisitions reads just that entry. All schedules use nested prefixes, so verifying that the shortest final prefix returns the full-race winner verifies all longer final prefixes on the same draw.

On SciFact at eight bits, explicit rejection gave 1.97 sequential and 3.78 single-batch reads compared with 1.96 and 3.80 under the sparse implementation. The most probable document was drawn on 30.1\% and 31.2\% of realizations respectively, with mean target probability 31.1\%. At four bits the expected number of discrete proposals through the first guarantee averaged $7.48\cdot10^{12}$. The sparse implementation instead generates at most four scalar variates per document for the race. The replay measures exactness and acquisitions. It does not measure elapsed-time savings or changes in retrieval quality.

\subsection{Eight draws with a shared first batch}

We ran the first algorithm in Appendix~\ref{app:sparse} with
$m=8$, setting $\rho=U(N)/L(N)$ separately for each query.
We use the aggregate upper bound, which holds even when $\rho>n$.
The comparison fixes the first read set, including the pilot, and then
runs the optimal single-batch sampler on the updated box with fresh
randomness. For that restart we use its exact conditional expected
read count, charging every first read and only additional indices
thereafter. The pilot algorithm uses the same restart when
$\alpha\ge 1/6$. On that branch the difference in the table is just
the cost of an actual draw minus its conditional expectation.

\begin{table}[htbp]
\centering
\caption{Distinct reads for eight draws. Each row uses eight tuples
per query on 256 held-out queries. The last column gives the paired
mean of pilot minus restart and a 95\% interval from 5,000 query
resamples. Sequential and one-batch costs are exact expectations. Pilot uses realized reads. Restart averages the conditional expected cost given the first batch.}
\label{tab:pilot}
\small
\begin{adjustbox}{max width=\linewidth}
\begin{tabular}{@{}lrrrrrr@{}}
\toprule
Index & Bits & Sequential & One & Pilot & Restart & Difference \\
\midrule
SciFact &5&1209.3&4899.9&1516.7&1512.8& $+3.9\ [-6.3,13.9]$\\
&6&103.6&1018.5&364.2&293.5& $+70.7\ [54.3,88.2]$\\
&8&11.9&23.8&25.1&25.1& $-0.05\ [-0.39,0.30]$\\
FiQA &5&2099.1&36242.0&5169.4&4376.3& $+793.0\ [662.7,932.4]$\\
&6&130.3&1625.6&961.1&789.4& $+171.7\ [146.5,197.7]$\\
&8&15.1&30.1&35.1&35.2& $-0.15\ [-0.55,0.23]$\\
\bottomrule
\end{tabular}
\end{adjustbox}
\end{table}

The implementation samples per-item Poisson counts and only generates
the portion of the continuation below the priority cutoff. It obtains
the accepted counts by binomial thinning on the queried indices.
Conditional on those counts, the first $m$ positions of a complete
prefix are a uniform ordered sample without replacement from the
multiset of accepted positions. On a zero pilot count the algorithm
uses the corrected law of the optional count. We evaluate the correction
by dividing the forced probabilities by $P_0$ before subtraction.

Among the 12,288 tuples, 654 took the zero-pilot branch with a
nonzero computed correction. No positive-pilot prefix required forced
completion. For example, at six bits on FiQA, 1,663 tuples used a
complete priority prefix, 217 used the zero-pilot branch and 168
restarted. The most probable document received 9.48\% of the draws,
compared with a mean target probability of 9.37\%. These frequencies
are descriptive. Exactness follows from the conditional law argument.
At eight bits both procedures always restarted, and the first batch
itself made them more expensive than direct single-batch sampling.

\begin{figure}[htbp]
\centering
\includegraphics[width=.92\linewidth]{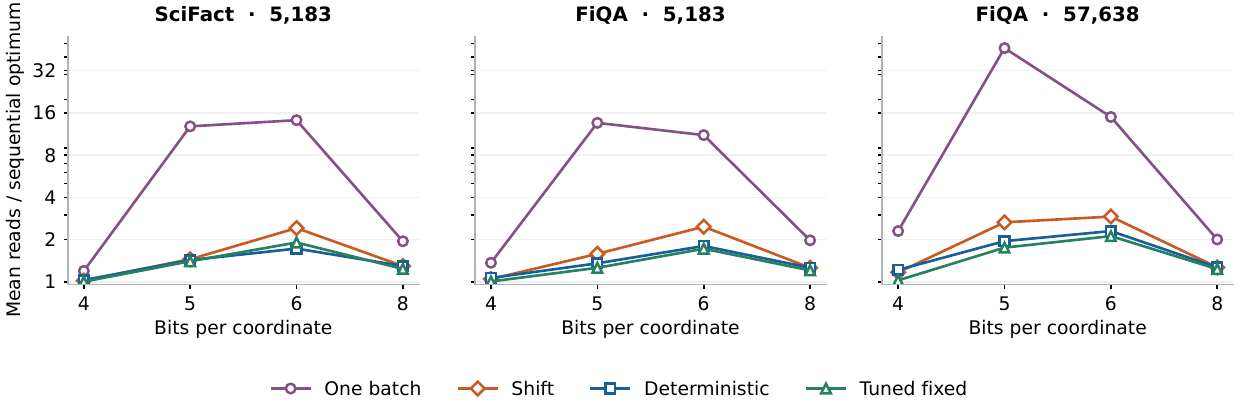}
\caption{Cost of batching at four index precisions. Each point divides mean distinct reads by mean sequential optimum. The vertical scale is logarithmic. Except for the single batch, schedules have a three-batch limit.}
\label{fig:acquisition}
\end{figure}

\FloatBarrier

%% file: appendices/j-predictions.tex
\section{Two batches with predicted weights}\label{app:mid}

Write $P=\mathrm{OPT}_1(w)$ and $W=w(N)$. All costs here count distinct items. The upper bound works with any fixed resident prediction $\widehat w\in[L,U]$. The lower bound already holds for $\widehat w_i=\sqrt{L_i U_i}$.

\paragraph{Exactness and the cost at accurate predictions.}
The race in Section~\ref{sec:mid} has independent exponential times with rates $w_i$, so its winner has probabilities $w_i/W$. Both the true and predicted winners survive the initial screen, since each minimum is at most $\min_i B_i$. No item excluded from the second batch can beat the best revealed time. Return the smallest revealed time's index. This implementation only uses $T_i$ after acquiring $i$.

Let $N_A(t)=|\{i:A_i\le t\}|$, $T_*=\min_i T_i$ and $h=N_A(T_*)$. Reading in $A_i$ order until no unseen item can win uses $h$ reads. For any $v\in[L,U]$ let $X_v=N_A(\min_i E_i/v_i)$. Independence gives
\[
 \mu_v=\E X_v=\sum_i\frac{U_i}{U_i+v(N)-v_i}.
\]
Indeed, $A_i\le E_i/v_i$ automatically, and $A_i$ must beat all other clocks. Lemma~\ref{lem:groups} now gives $\E h=P$ and $\E b=R$ by setting $v=w$ and $v=L$, respectively.

Write $\epsilon_i=w_i/\widehat w_i$ and $\kappa=\max_i\epsilon_i/\min_i\epsilon_i$. If $j$ wins the true race, then $T_c\epsilon_c\le T_j\epsilon_j$, so $T_c\le\kappa T_*$. The predicted winner itself belongs to the first $N_A(T_c)$ items. With $k=0$ the read count is exactly $\min\{b,N_A(T_c)\}$. Thus
\[
 \E N_A(\kappa T_*)=
 \sum_i\frac{\kappa U_i}{\kappa U_i+W-w_i}\le\kappa P.
\]
If $c=j$, the read set equals the sequential one on that realization. With the additional prefix the total is at most $k+N_A(T_c)$.

\paragraph{A second moment bound.}
For every $v$, $\E X_v^2\le2\mu_v^2-\mu_v$. To see this, put $V=v(N)$, $J=\arg\min_i E_i/v_i$ and $Z=V\min_i E_i/v_i$. Then $Z\sim\mathrm{Exp}(1)$ independently of $J$, with $\Pr(J=i)=v_i/V$. Write $X_v=1+\sum_i I_i$ where $I_i$ counts a qualifying nonwinner. Conditional on $(Z,J)$ the indicators for $i\ne J$ are independent with probabilities $1-e^{-d_i Z}$, $d_i=(U_i-v_i)/V$, by memorylessness. Put $a_i=d_i/(1+d_i)$ and $q_i=\E I_i=(1-v_i/V)a_i$. For $i\ne j$,
\[
 \E I_i I_j =
 (1-(v_i+v_j)/V)a_i a_j
 \left(1+\frac{1}{1+d_i+d_j}\right)\le2q_iq_j.
\]
Expanding the square gives $\E X_v^2\le 1+3(\mu_v-1)+2(\mu_v-1)^2=2\mu_v^2-\mu_v$.

\paragraph{Protection from a prefix.}
If $h\le k$, the first batch contains the winner and all potential challengers. Otherwise at most $b$ reads are needed. By Cauchy--Schwarz, the read count $Q_k$ therefore satisfies
\[
 \E Q_k\le\min\left\{R,\ k+\kappa P,\ 1+k+\frac{\sqrt{\E b^2\,\E h^2}}{k+1}\right\}
 \le\min\left\{R,\ k+\kappa P,\ 1+k+\frac{2RP}{k+1}\right\}.
\]
Here $\ind\{h>k\}\le h/(k+1)$. On a fixed realization, adding $c$ to a prefix can increase cost by at most one, since it can only shrink the remaining set.

Set $\eta=\min\{\gamma,\sqrt D\}$ and $k=\lfloor\eta\rfloor-1$. At the midpoint $\E Q_k/P\le1+k\le\gamma$. For every completion the ratio is at most $\eta+4D/\eta$ since $P\ge1$ and $k+1\ge\eta/2$. This proves the upper bound in Theorem~\ref{thm:mid}.

\paragraph{Lower bound without fixing a race.}
Theorem~\ref{thm:rounds} already gives $\Omega(\sqrt D)$ for one draw, two batches and unit costs. Take $1\le\gamma\le\sqrt D$ and $n=\lfloor D\rfloor\ge100$. Give one distinguished item interval $[1,n^8]$ and each of the other $n-1$ items interval $[1,n^2]$. Then $n-1\le R\le n$ by the formula for $\mu_L$. At the geometric midpoint the distinguished item has weight $n^4$ and all others have weight $n$, giving $P\le1+(n-1)/n^2$. The first batch has the same law for every completion of the box. Its expected size is therefore at most $2\gamma$, regardless of the actual input.

Independently of the sampler choose a uniform subset $S$ of $s=\lfloor(n-1)/(8\gamma)\rfloor$ ordinary items and raise just these from $L$ to their upper bounds. The chance the first batch meets $S$ is at most $2\gamma s/(n-1)\le1/4$. On a miss, using the same random tape as at $L$, both batch selections agree on the two inputs. At $L$ the expected number of reads is at least $R$. Since a hit can remove at most $n$ reads, the average cost on the raised inputs is at least $R-n/4$. On each of them the optimum is at most $1+s/s+(n-1-s)/(s+1)=1+n/(s+1)=O(\gamma)$, by bounding the distinguished item, raised items and remaining items in turn. Some fixed $S$ thus gives ratio $\Omega(D/\gamma)$. For bounded $D$ a ratio of one suffices for the lower bound. This completes the proof.

\FloatBarrier

%% file: appendices/k-softmax.tex
\section{Full-index softmax experiments}\label{app:ann}
\paragraph{Scores and queries.}
We use the SIFT, GloVe and Deep Image collections from
ANN-Benchmarks \citep{ann}. Their respective file identifiers are
\texttt{sift-128-euclidean}, \texttt{glove-100-angular}
and \texttt{deep-image-96-angular}. Every row of the training array is in the index. Independently of its values, we draw an ordered subset of 320 rows from each 10,000-row query array with NumPy's default random generator initialized at 20261212 on each file. The first 64 queries select one prefix size per index and precision. The sampling comparison uses the remaining 256 queries for evaluation. None of its policies uses nearest-neighbor labels. Appendix~\ref{app:legacy} also reports conventional retrieval using the benchmark distances.

For SIFT, divide the query and index vectors by 512, keep the squared document norm locally and set $s_i=q^\top d_i-\|d_i\|^2/2$. This agrees with negative half squared distance up to a query constant. On GloVe and Deep Image, normalize nonzero vectors to unit length and use $s_i=q^\top d_i$. The unnormalized weights are $\exp(100s_i)$. Each coordinate of $d_i$ is rounded to the nearest multiple of $\|d_i\|_\infty/(2^{p-1}-1)$, with $p\in\{5,6,8\}$ and zero vectors retained. For the resulting vector $\widetilde d_i$, keep the residual norm locally. Substituting $\widetilde d_i$ in the dot product gives $\widetilde s_i$. The log-weight box is
\[
 100\,\widetilde s_i \ \pm\ 100\bigl(\|q\|\,\|d_i-\widetilde d_i\|+2\cdot 10^{-12}\bigr).
\]
The additive padding is for floating-point computation. We subtract the same center maximum before exponentiation. The simulator computes all true scores in double precision for reference, checks containment, and charges each policy for the distinct full vectors in its requested sets. The policy sees the quantized scores, intervals, sampled exponentials and responses to its requests. This experiment measures external reads. It still scans the resident representation of all items.

\paragraph{Two-batch policies.}
For each query we run four separate one-draw races. At each precision the policies use the same random numbers, also reused across precisions. The final batch uses the initial screen and the best first-batch time as in Section~\ref{sec:mid}. All prefix lengths are capped at $b$. Each policy takes one or two nonempty batches. All ten policies returned the full-read winner on every one of the 9,216 evaluation races (three indices, three precisions, 256 queries and four draws). There are 3,072 distinct query--draw pairs across the three indices because precisions share the noise.
\begin{itemize}
\item The \emph{minimum} reads the first item in $A$ order. The \emph{interval prefix} uses $\lceil\sqrt b\rceil$, adapting the geometric certificate schedule of \citet[Algorithm~4.10]{meissner} to the screened set and tightening after the first batch. The \emph{geometric} prefix uses $\lfloor\sqrt R\rfloor$.
\item The \emph{tuned} prefix minimizes summed reads on the 64 tuning queries over sizes 1 through 32 and 72 rounded log-spaced sizes between 32 and $n$, breaking ties toward smaller sizes. It uses the same four races per tuning query.
\item The \emph{midpoint} reads just $c$ first. The \emph{guarded} policy unions $c$ with the geometric prefix. We also add $c$ to the interval prefix. These unions charge a repeated index once.
\item To remove the perturbation in the first choice, read the highest midpoint weight among the $b$ survivors. To change prediction quality without changing the box, use $U_i$ on even zero-based indices and $L_i$ on odd ones with the same exponential clocks. We evaluate that replacement both alone and with the geometric prefix.
\end{itemize}

\paragraph{Top-$k$ sampling with a uniform tail bound.}
We separately price Lazy Gumbels \citep[Algorithm~1]{mussmann} at $k=\lceil\sqrt n\rceil$. Let $S$ be the true top $k$, $\tau=\min_{i\in S}w_i$, and $W_S=w(S)$. With free top-$k$ identities we still charge the $k$ reads. To certify those identities using intervals, read all items with $U_i$ at least the $k$th largest $L_i$ in the first batch. That set contains $S$. Resolve ties by index. If the first batch has size $d$, the expected distinct read cost is
\[
 d+(n-d)\frac{\tau}{W_S+\tau}.
\]
Indeed the best time in $S$ has rate $W_S$ and each unread item competes against that time at rate $\tau$. Extra cached items need no further reads. This counts the requests of the uniform-tail rule even if the individual bounds could tighten it. These analytic means are separate from the coupled simulations. To separate the choice of $k$ from the uniform tail bound, we also give the free-identity oracle the best $k$ \emph{for each query}, minimizing the displayed expectation with $d=k$. This is an additional diagnostic that uses the true scores. The search is exhaustive: at $k_0=\lceil\sqrt n\rceil$, $W_S\ge k_0\tau$, so the expected cost is below $2k_0$. No $k\ge2k_0$ can improve it. This comparison varies the parameter within that rule. It does not lower-bound the cost of more general top-$k$ samplers.

\paragraph{Uncertainty.}
We resample 256 queries with replacement 10,000 times per setting. Draws and all paired policies stay together within a query. The tuning split and selected prefix lengths remain fixed. Relative savings are $100(1-\overline Q_{\rm mid}/\overline Q_{\rm ref})$, recomputed from the two means in each resample. Intervals are the 2.5th and 97.5th percentiles for that setting.

\subsection{Reads, interventions and batch counts}

\begin{table}[htbp]
\centering
\caption{Mean full-vector reads. Seq.\ and One are empirical means of $h$ and $b$ on the same trials. Min reads one item in $A$ order. Geom.\ and Prefix use $\lfloor\sqrt R\rfloor$ and $\lceil\sqrt b\rceil$ items, respectively. Guard adds the predicted winner to Geom.}
\label{tab:allreads}
\small
\begin{adjustbox}{max width=\linewidth}
\begin{tabular}{@{}lr rrrrrrrr@{}}
\toprule
Index & Bits & Seq. & One & Min & Geom. & Prefix & Tuned & Mid & Guard\\
\midrule
SIFT & 6 & 7.29 & 44.32 & 7.70 & 8.56 & 8.18 & 7.49 & 7.46 & 8.56 \\
GloVe & 6 & 3.31 & 11.09 & 3.56 & 3.62 & 3.81 & 3.56 & 3.36 & 3.62 \\
Deep Image & 6 & 7.07 & 41.38 & 7.80 & 8.13 & 7.92 & 7.28 & 7.36 & 8.13 \\
SIFT & 5 & 47.85 & 953.78 & 58.45 & 53.42 & 50.43 & 48.80 & 53.08 & 53.42 \\
GloVe & 5 & 13.50 & 131.32 & 18.52 & 14.57 & 14.50 & 14.19 & 14.44 & 14.57 \\
Deep Image & 5 & 54.04 & 861.97 & 78.91 & 55.99 & 54.89 & 55.16 & 61.15 & 55.99 \\
SIFT & 8 & 1.56 & 2.33 & 1.57 & 1.57 & 1.80 & 1.57 & 1.56 & 1.56 \\
GloVe & 8 & 1.32 & 1.76 & 1.32 & 1.32 & 1.51 & 1.32 & 1.32 & 1.32 \\
Deep Image & 8 & 1.57 & 2.54 & 1.58 & 1.59 & 1.87 & 1.58 & 1.58 & 1.59 \\
\bottomrule
\end{tabular}
\end{adjustbox}
\end{table}

\begin{table}[htbp]
\centering
\caption{Changing the first choice while keeping the screen and completion rule fixed. Plain removes the noise in the first choice. Edge substitutes alternating endpoints for midpoint estimates. G+E adds that candidate to Geom., P+M adds the midpoint candidate to Prefix. Hit is the percentage of races where the predicted winner wins the true race.}
\label{tab:intervene}
\small
\begin{adjustbox}{max width=\linewidth}
\begin{tabular}{@{}lr rrrrrrrr@{}}
\toprule
Index & Bits & Plain & Edge & Mid & G+E & Guard & Prefix & P+M & Hit (\%)\\
\midrule
SIFT & 6 & 29.71 & 12.42 & 7.46 & 8.57 & 8.56 & 8.18 & 8.18 & 90.7 \\
GloVe & 6 & 4.79 & 5.13 & 3.36 & 3.71 & 3.62 & 3.81 & 3.81 & 94.2 \\
Deep Image & 6 & 23.78 & 12.75 & 7.36 & 8.17 & 8.13 & 7.92 & 7.92 & 88.7 \\
SIFT & 5 & 369.90 & 97.16 & 53.08 & 53.42 & 53.42 & 50.43 & 50.43 & 82.1 \\
GloVe & 5 & 21.14 & 27.44 & 14.44 & 14.61 & 14.57 & 14.50 & 14.50 & 86.4 \\
Deep Image & 5 & 360.26 & 126.77 & 61.15 & 56.00 & 55.99 & 54.89 & 54.89 & 79.7 \\
SIFT & 8 & 2.04 & 1.82 & 1.56 & 1.67 & 1.56 & 1.80 & 1.80 & 97.3 \\
GloVe & 8 & 1.51 & 1.45 & 1.32 & 1.37 & 1.32 & 1.51 & 1.51 & 98.9 \\
Deep Image & 8 & 2.06 & 1.86 & 1.58 & 1.70 & 1.59 & 1.87 & 1.87 & 97.6 \\
\bottomrule
\end{tabular}
\end{adjustbox}
\end{table}

\paragraph{What changes the read count?}
At six bits the midpoint choice uses 7.46 reads on SIFT and 7.36 on Deep Image. Removing the perturbation from the first choice raises those counts to 29.71 and 23.78. Using perturbed endpoints instead gives 12.42 and 12.75. The screen, true weights and exact output are unchanged. Adding the same midpoint choice to the interval prefix has no effect on the mean at six bits. The saving comes from replacing the prefix with one predicted item.

\begin{figure}[htbp]
\centering
\includegraphics[width=.86\linewidth]{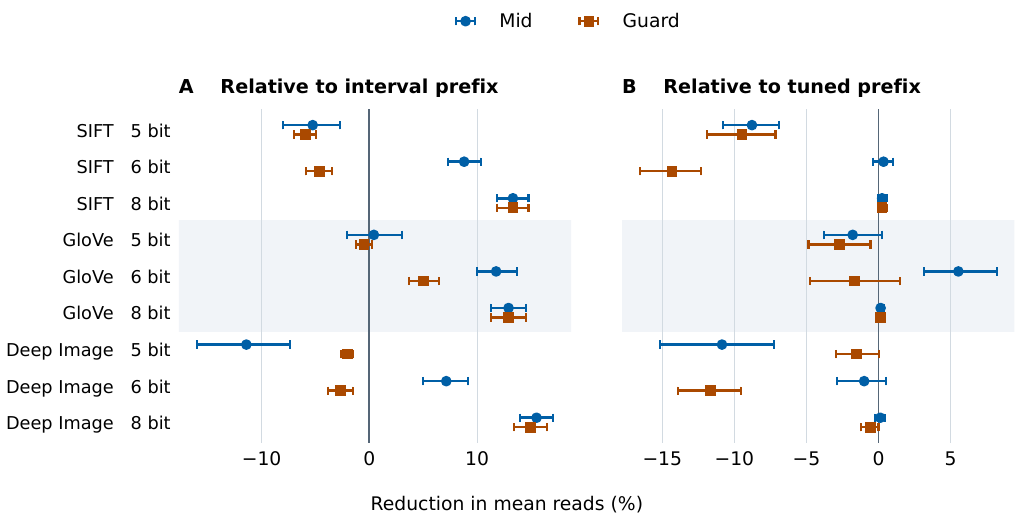}
\caption{Changes in mean reads across precisions for the midpoint and guarded policies. Positive values save reads. Bars give query-paired 95\% intervals. Panels use separate horizontal scales.}
\label{fig:ann}
\end{figure}

\paragraph{Where the prefix helps.}
On Deep Image the fraction of correct predictions falls from 88.7\% at six bits to 79.7\% at five. At five bits the guarded policy uses 55.99 reads, compared with 61.15 for Mid and 55.16 for Tuned. The six-bit ordering is different: Guard uses 8.13 and Mid 7.36. Relative to Tuned, Mid spends 8.78\% more on five-bit SIFT and 10.86\% more on five-bit Deep Image (Figure~\ref{fig:ann}). At eight bits all three tuned prefixes contain one item and Mid differs from Tuned by at most 0.004 reads on average. These are comparisons of mean read costs. Theorem~\ref{thm:mid} quantifies the protection required across \emph{all} completions.

\paragraph{Uniform versus individual bounds.}
Table~\ref{tab:lazy} shows that even with free top-$k$ identities and query-specific $k$, the uniform-tail rule requires at least 94 reads on average on each collection. The interval and tuned prefixes use the same individual bounds as Mid and give closer comparisons.

\begin{table}[htbp]
\centering
\caption{Mean number of nonempty batches. Tuned $k$ is the first-batch size chosen on the tuning split.}
\label{tab:waves}
\small
\begin{adjustbox}{max width=\linewidth}
\begin{tabular}{@{}lr rrrrrrr@{}}
\toprule
Index & Bits & Tuned $k$ & Min & Geom. & Prefix & Tuned & Mid & Guard\\
\midrule
SIFT & 6 & 2 & 1.86 & 1.45 & 1.38 & 1.72 & 1.86 & 1.45 \\
GloVe & 6 & 1 & 1.67 & 1.43 & 1.24 & 1.67 & 1.67 & 1.43 \\
Deep Image & 6 & 2 & 1.84 & 1.48 & 1.42 & 1.73 & 1.84 & 1.48 \\
SIFT & 5 & 4 & 1.97 & 1.57 & 1.60 & 1.89 & 1.97 & 1.57 \\
GloVe & 5 & 3 & 1.86 & 1.54 & 1.45 & 1.67 & 1.86 & 1.54 \\
Deep Image & 5 & 5 & 1.96 & 1.71 & 1.73 & 1.89 & 1.96 & 1.71 \\
SIFT & 8 & 1 & 1.37 & 1.37 & 1.10 & 1.37 & 1.37 & 1.35 \\
GloVe & 8 & 1 & 1.24 & 1.24 & 1.05 & 1.24 & 1.24 & 1.23 \\
Deep Image & 8 & 1 & 1.36 & 1.36 & 1.08 & 1.36 & 1.36 & 1.34 \\
\bottomrule
\end{tabular}
\end{adjustbox}
\end{table}

\begin{table}[!htbp]
\centering
\caption{Expected reads with a uniform tail bound. Free top-$k$ identities cost $k$ reads for scores, with $k=\lceil\sqrt n\rceil$ (Oracle) or chosen per query (Best). Certified includes the cost of finding the top $k=\lceil\sqrt n\rceil$ from the intervals.}
\label{tab:lazy}
\small
\begin{adjustbox}{max width=\linewidth}
\begin{tabular}{@{}lrrrrrr@{}}
\toprule
Index & $k$ & Oracle & Best & Certified, 5 bits & 6 bits & 8 bits\\
\midrule
SIFT & 1,000 & 1,088 & 639.53 & 37,999 & 9,435 & 1,856\\
GloVe & 1,088 & 1,088 & 94.10 & 24,901 & 5,627 & 1,652\\
Deep Image & 3,161 & 3,195 & 735.37 & 40,925 & 13,249 & 4,706\\
\bottomrule
\end{tabular}
\end{adjustbox}
\end{table}

\FloatBarrier

%% file: appendices/l-retrieval.tex
\section{Retrieval baselines and exact sampling}\label{app:legacy}

A retriever ranks documents by relevance or similarity. A sampler must give even a low-ranked item its prescribed probability. We ask two separate questions. How well does each system retrieve ten items on its own benchmark? How useful are its proposals for an exact draw when we hold the target distribution fixed?

\subsection{Nearest-neighbor retrieval}

\paragraph{Public operating points.}
On the single-query recall--throughput curves from ANN-Benchmarks, we select the highest observed throughput at recall at least $0.95$, without interpolation. We use the first plot on each page, with 757 points for \href{https://ann-benchmarks.com/sift-128-euclidean_10_euclidean.html}{SIFT} and 694 for \href{https://ann-benchmarks.com/glove-100-angular_10_angular.html}{GloVe}. QSG-NGT attains both points (Table~\ref{tab:legacy}).
The recorded parameters share the prefix $(100,64,120,96,100,60,300,400,0)$,
followed by $(1.0,2.000)$ for SIFT and $(1.04,3.000)$ for GloVe. For Deep Image, the \href{https://www.transwarp.cn/doc/hippo/1.1-CN/performance-analysis}{Hippo performance report, Table 120}, gives a three-node inner-product benchmark on 9.99 million vectors. We show the fastest listed $k=10$ configuration clearing the same recall threshold. The report does not specify vector normalization. The public numbers use their respective machines and protocols.

\begin{table}[htbp]
\centering
\caption{Public retrieval results. The first two rows summarize the ANN-Benchmarks plots captured in December 2026. The third gives a vendor result from the configurations in one report.}
\label{tab:legacy}
\small
\begin{adjustbox}{max width=\linewidth}
\begin{tabular}{@{}llrrl@{}}
\toprule
Index & Published system & Recall@10 (\%) & Queries/s & Protocol \\
\midrule
SIFT & QSG-NGT & 95.564 & 18,098 & Single query \\
GloVe & QSG-NGT & 95.057 & 3,984 & Single query \\
Deep Image & Hippo-IVFPQFS-refine & 97.998 & 14,500 & Three nodes \\
\bottomrule
\end{tabular}
\end{adjustbox}
\end{table}

\paragraph{Our runs.}
We build \href{https://research.google/blog/announcing-scann-efficient-vector-similarity-search/}{ScaNN}~1.4.2 \citep{scann} and \href{https://github.com/facebookresearch/faiss/wiki/Fast-accumulation-of-PQ-and-AQ-codes-(FastScan)}{Faiss}~1.16.1 \citep{faiss} indices. We also run the \href{https://github.com/WPJiang/HWTL_SDU-ANNS}{released QSG code} with the \href{https://github.com/erikbern/ann-benchmarks/tree/2e081ad32c1eccab72dcb739ad886c310b90f715/ann_benchmarks/algorithms/qsg_ngt}{ANN-Benchmarks a4 graph settings}, with eight threads for graph insertion. We set the subvector dimension to one as in a1, since it must divide both 128 and 100. The graph and search settings differ from the published operating points. During SIFT graph reconstruction, the builder flags 14,538 identifiers without a graph node. Each has a byte-identical counterpart among the unflagged rows. All million rows retain separate clocks in the exact sampling experiment. Each method searches one query at a time. On 64 calibration queries we choose the first of seven search settings in the supplied order attaining mean recall at least $0.95$, using the final setting if none qualifies. We keep the setting fixed on the other queries.

ScaNN uses two coordinates per block, 600 leaves for SIFT and 2,000 for each angular index. Its angular score quantizer uses threshold 0.2. Faiss uses 4,096 inverted lists, one four-bit code per four coordinates and exact reranking. The additional fixed Deep Image configuration uses 24 blocks, 50 probes and 10,000 reranking candidates. This implements the published parameter pattern in Faiss. Hippo's proprietary implementation and internal read count remain unknown.

\paragraph{Exact top ten.}
We remove the exponential perturbations and fetch the ten highest logit midpoints. For those items, replace both bounds by the measured values. Let $h$ be the tenth largest updated lower bound. At least ten items score at least $h$, so we can discard every item with upper bound below $h$. We acquire all remaining unread items and rank the union by exact score, breaking ties deterministically. At six bits this procedure reads 151.71, 34.30 and 158.21 vectors on SIFT, GloVe and Deep Image respectively. The implementation forms a double-precision matrix--vector product over the full resident array on every query. Its measured throughput includes this computation and in-memory gathers.

\begin{table}[htbp]
\centering
\caption{Local top-ten runs. Recall in percent uses the \href{https://github.com/erikbern/ann-benchmarks/blob/main/ann_benchmarks/plotting/metrics.py}{benchmark distance tolerance} $d_{10}+0.001$. Full refers to one pass over all 10,000 queries including calibration. Held uses the 256 disjoint evaluation queries and median time over three passes. QSG uses a separate AVX-512 Colab host. The other rows share a CPU runtime. Build time is excluded.}
\label{tab:native}
\small
\begin{adjustbox}{max width=\linewidth}
\begin{tabular}{@{}llrr rr@{}}
\toprule
& & \multicolumn{2}{c}{Full} & \multicolumn{2}{c}{Held}\\
\cmidrule(lr){3-4}\cmidrule(lr){5-6}
Index & System & Recall & Queries/s & Recall & Queries/s\\
\midrule
SIFT & ScaNN & 93.280 & 4763.2 & 93.12 & 4634.2 \\
 & Faiss FastScan & 95.029 & 1944.6 & 94.34 & 1979.4 \\
 & QSG & 95.597 & 22108.7 & 95.20 & 23102.7 \\
 & Certified ten & -- & -- & 100.00 & 7.91 \\
\midrule
GloVe & ScaNN & 94.682 & 2174.7 & 94.88 & 2235.9 \\
 & Faiss FastScan & 93.261 & 838.2 & 93.59 & 869.2 \\
 & QSG & 97.826 & 2668.1 & 97.54 & 2730.8 \\
 & Certified ten & -- & -- & 100.00 & 9.24 \\
\midrule
Deep Image & ScaNN & 98.051 & 1229.0 & 98.32 & 1213.0 \\
 & Faiss FastScan & 91.328 & 411.3 & 90.74 & 409.1 \\
 & Faiss 50/10k & 97.880 & 273.0 & 97.77 & 273.2 \\
 & Certified ten & -- & -- & 100.00 & 1.03 \\
\bottomrule
\end{tabular}
\end{adjustbox}
\end{table}

\subsection{Using an index to propose the first batch}

We replay exactly the six-bit races of Table~\ref{tab:ann}, including the full-read winner of every evaluation draw. A separate high-breadth search returns up to 256 candidates. The released QSG binding supplies ten valid identifiers per query, so we report a common ten-item comparison for all systems. ScaNN searches 100 leaves and reranks 600 items for SIFT, or 800 leaves and 1,000 items for the angular indices. Faiss probes 200 lists and reranks 2,000 items, except for the fixed Deep Image configuration above. QSG uses the parameter vector $(1,4,1.2,0,1,0)$ in the released interface.

For proposal list $P_k$ and independent exponentials $E_i$, define
\[
 C_k=P_k\cap\{i:A_i\le\min_j B_j\},\qquad
 c_k=\arg\min_{i\in C_k}\frac{E_i}{\sqrt{L_iU_i}} .
\]
If the intersection is empty we set $C_k=\{\arg\min_i A_i\}$. The first batch is either $C_k$ (All) or $\{c_k\}$ (One). For either batch $F$ we next read all still possible, unread items with $A_i\le\min_{j\in F} T_j$. Items eliminated before batch one cannot win. Every other unread item now has a lower bound above an observed time. The output therefore matches the full-race minimum. Unrestricted Mid applies the same rule with the entire index in place of $P_k$ and reads just the predicted winner first.

\begin{table}[htbp]
\centering
\caption{External reads per exact draw after receiving a proposal list for free. Each policy chooses $k$ on the 64 tuning queries to minimize reads over $\{1,10,64,256\}$ up to the available list size. One$_{10}$ fixes $k=10$ for every method. The last column gives $100(1-\text{Mid}/\text{One})$ with a query-paired 95\% interval from 10,000 resamples. Four races stay together in each resample.}
\label{tab:annprop}
\small
\setlength{\tabcolsep}{4pt}
\begin{adjustbox}{max width=\linewidth}
\begin{tabular}{@{}ll rrrrr rr@{}}
\toprule
Index & Proposer & One$_{10}$ & $k_{\rm All}$ & All & $k_{\rm One}$ & One & Mid & Saving (\%)\\
\midrule
SIFT & ScaNN & 18.93 & 10 & 20.96 & 256 & 10.28 & 7.46 & $27.41\ [23.12,31.73]$ \\
 & Faiss FastScan & 18.91 & 10 & 20.94 & 256 & 10.25 & 7.46 & $27.24\ [22.82,31.54]$ \\
 & QSG & 18.91 & 10 & 20.94 & 10 & 18.91 & 7.46 & $60.55\ [57.06,63.66]$ \\
\midrule
GloVe & ScaNN & 3.60 & 1 & 4.66 & 256 & 3.38 & 3.36 & $0.46\ [0.00,1.17]$ \\
 & Faiss FastScan & 3.77 & 1 & 4.82 & 256 & 3.60 & 3.36 & $6.67\ [3.78,9.80]$ \\
 & QSG & 3.66 & 10 & 6.03 & 10 & 3.66 & 3.36 & $8.19\ [4.38,12.58]$ \\
\midrule
Deep Image & ScaNN & 14.16 & 10 & 17.29 & 256 & 8.84 & 7.36 & $16.82\ [9.67,24.15]$ \\
 & Faiss FastScan & 15.32 & 10 & 18.35 & 256 & 10.49 & 7.36 & $29.89\ [21.23,38.07]$ \\
 & Faiss 50/10k & 14.99 & 10 & 18.06 & 256 & 9.43 & 7.36 & $22.03\ [13.75,30.25]$ \\
\bottomrule
\end{tabular}
\end{adjustbox}
\end{table}

\paragraph{Where shortlist quality matters.}
For the wider ScaNN run the top ten have mean recall of 100.0\%, 99.92\% and 100.0\% in table order. Their mean probability masses $\sum_{i\in P_{10}}p_i$ are 44.25\%, 95.39\% and 71.58\%. Restricting the draw itself to these lists would omit the remaining mass, even at perfect measured recall. The second batch keeps that mass in play. At the common cap of ten, One costs 18.91--18.93 reads for SIFT, 3.60--3.77 for GloVe and 14.16--15.32 for Deep Image. With 256 proposals GloVe's ScaNN list is particularly effective. The read saving against ScaNN One is 0.46\% with interval $[0.00,1.17]$.

\paragraph{Cost interpretation.}
The proposal comparison grants the indices their construction, traversal, internal full-precision reranking and resulting ordered identifiers at zero cost. It charges the sampler for each distinct full payload it requests after receiving these identifiers. This is an optimistic accounting for the proposers. The counts describe the two stated adaptations. A system can ignore the list and run unrestricted Mid, or use the tuned prefix in Table~\ref{tab:ann}. Neither the list construction nor the interval scan is free in a latency measurement.

\FloatBarrier
\subsection{Retrieval on the complete BEIR test splits}

We use 300 SciFact queries against 5,183 documents and 648 FiQA queries against 57,638 documents. Each run is scored on the same test relevance judgments with the logarithmic discount $1/\log_2(j+1)$ at ranks $j\le10$. The original BM25 \citep{bm25} and SPLADE++ EnsembleDistil \citep{splade} candidates come from \href{https://huggingface.co/datasets/castorini/rank_llm_data/tree/39db0a25a552dd2a12012df22029686bf7fdc050/retrieve_results}{Castorini's archived rankings}. We run E5-small-v2 with mean pooling and normalized inner products, and \href{https://huggingface.co/Linkup-Platform/linkup-sparseup-embed-v2}{SPARSEUP-v2} \citep{sparseup} with the official \href{https://huggingface.co/datasets/castorini/prebuilt-indexes-beir/tree/main/lucene-inverted/sparseup-v2}{impact indices} and the Pyserini query encoder. At three-decimal precision SPARSEUP-v2 ties SlideOn on SciFact and leads the six configurations on FiQA in the \href{https://castorini.github.io/pyserini/2cr/beir.html}{Pyserini BEIR comparison}. That table reports 0.750 and 0.510. Our measured differences from those values are below 0.002.

\begin{table}[htbp]
\centering
\caption{Native text retrieval quality and separate proposal experiments. Left, test nDCG@10. Right, mean reads to draw once from the \emph{same E5 distribution} with six-bit intervals. We use the One policy with a fixed cap of 10 or 100 and grant the proposer free identifiers. One SciFact BM25 list ends at 66. The E5 row grants the true E5 ranking. Prefix and Mid receive no list.}
\label{tab:beirnative}
\small
\begin{adjustbox}{max width=\linewidth}
\begin{tabular}{@{}lrr rrrr@{}}
\toprule
& \multicolumn{2}{c}{nDCG@10} & \multicolumn{2}{c}{SciFact reads} & \multicolumn{2}{c}{FiQA reads}\\
\cmidrule(lr){2-3}\cmidrule(lr){4-5}\cmidrule(lr){6-7}
System & SciFact & FiQA & 10 & 100 & 10 & 100 \\
\midrule
BM25 & 0.6789 & 0.2361 & 81.12 & 49.24 & 168.80 & 117.99 \\
SPLADE++ & 0.7036 & 0.3473 & 74.02 & 42.52 & 151.13 & 94.32 \\
SPARSEUP-v2 & 0.7500 & 0.5113 & 72.36 & 40.75 & 139.88 & 80.91 \\
E5-small-v2 & 0.6875 & 0.3747 & 51.05 & 29.43 & 104.49 & 54.92 \\
\midrule
Prefix & -- & -- & \multicolumn{2}{c}{19.01} & \multicolumn{2}{c}{20.17} \\
Mid & -- & -- & \multicolumn{2}{c}{17.32} & \multicolumn{2}{c}{18.36} \\
\bottomrule
\end{tabular}
\end{adjustbox}
\end{table}

SPARSEUP-v2 gains 0.0625 over E5 on SciFact and 0.1365 on FiQA in nDCG@10. The corresponding query-paired 95\% intervals are $[0.0334,0.0923]$ and $[0.1157,0.1575]$. Certifying the E5 top ten at six bits recovers the exhaustive E5 ranking at mean costs of 588.46 and 816.81 full vectors. The quality gap to SPARSEUP persists because the underlying scores differ.

For sampling we run four independent exponential races per test query with weights $\exp(100q^\top d_i)$, using the same draws for every policy. These 3,792 races use the full test sets and the coupling of Appendix~\ref{app:ann}. The marked-process experiment in Section~\ref{sec:measure} uses a different coupling and subset. SPARSEUP's top 100 costs 23.43 additional reads per draw on SciFact and 62.54 on FiQA relative to Mid, with paired intervals $[19.57,27.52]$ and $[57.91,67.33]$. Even granting the exact E5 top 100 leaves differences of 12.12 and 36.56 reads. These comparisons hold the scoring model fixed. We next change it.

\FloatBarrier
\subsection{Using SPARSEUP-v2 as the target}\label{app:sparseup}

We extract document impacts from the released Lucene postings and use Pyserini's query impacts with its term filter. We omit a document whose identifier equals the query identifier, as in the retrieval run. We recover the ordered top ten from the integer dot products, using document identifier order to break ties. The sampling experiment defines logits $s_i=\langle q,d_i\rangle/16^2$, undoing the scale of 16 on each side while retaining the integer rounding error, with $p_i\propto\exp(s_i)$. This choice defines a sampling task on the published scores. SPARSEUP's native task is ranking.

\paragraph{Bounds for positive integer impacts.}
Keep the sparse support and each document's maximum impact $M$. For a positive impact $x$ and $B=2^p$ bins, store $z=\lfloor(x-1)B/M\rfloor$. Then
\[
 1+\left\lceil z M/B\right\rceil\le x\le \left\lceil (z+1)M/B\right\rceil .
\]
Absent terms have value zero. The query impacts are nonnegative, so the inner products with these two endpoints bound the score. Mid uses the midpoint of the resulting logit interval. Bits here describe each positive impact. Term identifiers and the maximum are additional resident data.

\begin{table}[htbp]
\centering
\caption{SPARSEUP-v2 as the score function. Top ten is the mean number of full document vectors acquired to return the ordered ten with payloads. All other costs are for a single exact draw. Free 10 and Free 100 restrict the first Mid choice to the corresponding native list, with the global second batch. The final column gives the mean paired difference in reads and a query bootstrap interval.}
\label{tab:postings}
\small
\setlength{\tabcolsep}{4pt}
\begin{adjustbox}{max width=\linewidth}
\begin{tabular}{@{}lr rrrrr r@{}}
\toprule
Index & Bits & Top ten & Free 10 & Free 100 & Prefix & Mid & Prefix $-$ Mid (95\%)\\
\midrule
SciFact & 2 & 42.413 & 2.999 & 3.003 & 3.550 & 3.003 & $0.547\ [0.402,0.684]$ \\
 & 4 & 13.290 & 1.192 & 1.192 & 1.325 & 1.192 & $0.133\ [0.107,0.160]$ \\
 & 6 & 10.000 & 1.000 & 1.000 & 1.000 & 1.000 & $0.000\ [0.000,0.000]$ \\
\midrule
FiQA & 2 & 128.035 & 15.349 & 15.479 & 16.122 & 15.479 & $0.643\ [0.067,1.174]$ \\
 & 4 & 16.755 & 1.700 & 1.701 & 1.986 & 1.701 & $0.285\ [0.257,0.315]$ \\
 & 6 & 10.002 & 1.000 & 1.000 & 1.000 & 1.000 & $0.000\ [0.000,0.000]$ \\
\bottomrule
\end{tabular}
\end{adjustbox}
\end{table}

All three precisions recover the ordered SPARSEUP top ten on every test query. At four bits Mid saves 10.0\% and 14.4\% against Prefix, with the same mean costs as the free top-100 policy. At two bits the absolute cost rises more sharply on FiQA. The free top-ten list gives a small numerical advantage there, with a paired difference of $-0.130$ reads relative to Mid and interval $[-0.318,0.016]$. At six bits the maximum observed impact is 63 on SciFact and 62 on FiQA. Every occupied bin identifies its integer exactly, so one payload suffices for each draw. A tie at the tenth score can still trigger an additional fetch under the inclusive cutoff.

We use four independent races per query, coupling all policies and all three precisions within a race. The 11,376 evaluations therefore use 3,792 independent exponential vectors. Every selection matched the exhaustive winner. The text experiments use 10,000 paired resamples of test queries conditional on the released indices. Counting a full document once models an application that must also return that document's payload. A native impact index can compute rankings directly from its postings. The measured counts do not establish a reduction in Lucene's query time or total memory.